\documentclass[10pt]{article}

\usepackage{amsmath, amsthm, amsfonts, amscd}

\usepackage{mathabx} 
\usepackage{amssymb}
\usepackage{dsfont}
\usepackage{bbm}
\usepackage{mathtools}
\usepackage{mathrsfs}
\usepackage{comment}
\usepackage[font=footnotesize]{caption}
\usepackage{tabularx}

\usepackage[colorlinks=true,linkcolor=blue,citecolor=red]{hyperref}

\usepackage{graphicx}
\usepackage{multirow}
\usepackage{geometry}
\usepackage{float}
\usepackage{enumitem}
\setlist[enumerate]{itemsep=0pt}

\numberwithin{equation}{section}
\newtheorem{theorem}{Theorem}[section]

\newtheorem{lemma}[theorem]{Lemma}
\newtheorem{proposition}[theorem]{Proposition}

\newtheorem{corollary}[theorem]{Corollary}
\newtheorem{hypothesis}[theorem]{Hypothesis}
\newtheorem{remark}[theorem]{Remark}

\newcommand{\R}{\mathbb{R}}

\newcommand{\Z}{\mathbb{Z}}

\newcommand{\eps}{\varepsilon}
\newenvironment{Proof}[1][.]%
{\begin{trivlist}\item[]\textbf{Proof#1 }}%
{\hfill\qedsymbol\end{trivlist}}

\begin{document}
\begin{center}
{\fontsize{14}{14}\fontfamily{cmr}\fontseries{b}\selectfont{
Bifurcation from resonances toward defects in radial geometry\footnote[1]{
The authors gratefully acknowledge partial support through NSF grant DMS-2506837.
}}}\\[0.2in]
Yeuk Yin Lam and  Arnd Scheel\\[0.1in]
\textit{\footnotesize
School of Mathematics, University of Minnesota, Minneapolis, 206 Church St SE, MN 55414, USA
}
\end{center}

\begin{abstract}
\noindent
We demonstrate the emergence of elementary defects through codimension-two bifurcations in annuli and disks in two prototypical pattern-forming equations, the Allen-Cahn and the Swift-Hohenberg equation. We therefore identify parameter values that lead to eigenvalue resonances and the possibility of solutions with submaximal isotropy bifurcating from a trivial state, relying on somewhat subtle nodal properties of Bessel and Hankel functions. We find local branches of such mixed-mode solutions and investigate their limits as domain sizes tend to infinity numerically. Examples of defects that we connect to bifurcations in this fashion include $k$-end solutions in the Allen-Cahn equation and disclinations in the Swift-Hohenberg equation. 
\end{abstract}

\section{Introduction}

Defects are ubiquitous in nature, yet their fine properties are poorly understood. This work is motivated by point defects such as dislocations in electrohydrodynamic convection of nematic liquid crystals~\cite{Bodenschatz1988, Nasuno1989} and in smectic liquid crystals~\cite{Meyer1978},  or  disclinations in nematoid fluids and active nematics such as stem and fibroblast cells~\cite{Doostmohammadi2018,Duclos2017,Kemkemer2000,Sanchez2012,Saw2018}, in solids~\cite{Romanov2009}, and in block copolymers~\cite{Groschel2020}. The Swift-Hohenberg equation in the plane,
\begin{equation}\label{e:sh0}
    \partial_t u = -(\Delta +1)^2 u + \mu u - u^3,\qquad x\in\Omega\subset\mathbb{R}^2,
\end{equation}
provides a useful case study for pattern formation, used for instance to model intracellular dynamics and active nematic suspensions in~\cite{OzaHeidenreichDunkel2016} and topological defects in active liquid crystals in~\cite{OzaDunkel2016}. Existence of point defects in the Swift-Hohenberg equation~\eqref{e:sh0} with $\Omega=\mathbb{R}^2$ has not been established, and we refer to~\cite{LloydScheel2017,HaragasScheel2012, ScheelWu2014,HaragusScheel2012} for partial results and numerical approaches, to~\cite{Newell1996, Ercolani2012,Ercolani2018} for qualitative properties within phase modulation equations, to~\cite{GohScheel2018, Chen2021} for their role in growth processes, and to~\cite{Pismen2023} for a broad overview. A simpler example is the Allen-Cahn equation,
\begin{equation}\label{e:ac0}
\partial_t u = \Delta u + \mu u - u^3,\qquad x\in\Omega\subset\mathbb{R}^2,
\end{equation}
with simpler yet nontrivial sets of equilibria, including flat interfaces and interacting curved interfaces, such as  ``saddle'' and more general $k$-end solutions; see~\cite{Dang1992, Schatzman1995, Delpino2010}.

A detailed understanding of dynamics is often obtained through small-amplitude bifurcation analysis, describing for instance periodic or crystalline structures such as stripes and spots through Lyapunov-Schmidt or center-manifold reduction~\cite{Golubitsky1988, Hoyle2006}, and essentially one-dimensional defects using spatial dynamics~\cite{HaragusIooss2021, Scheel2003, SandstedeScheel2023}. While crystalline structures can be well understood through the action of the Euclidean symmetry~\cite{Buzano1983,Dionne1992,Dionne1997,Hoyle2006}, our study below relates more closely to the analysis of higher-codimension bifurcations, in particular the analysis of $O(2)$-equivariant mode interactions~\cite{Dangelmayr1986,Golubitsky1988}. 

\begin{figure}[H]
        \centering\includegraphics[scale=0.39]{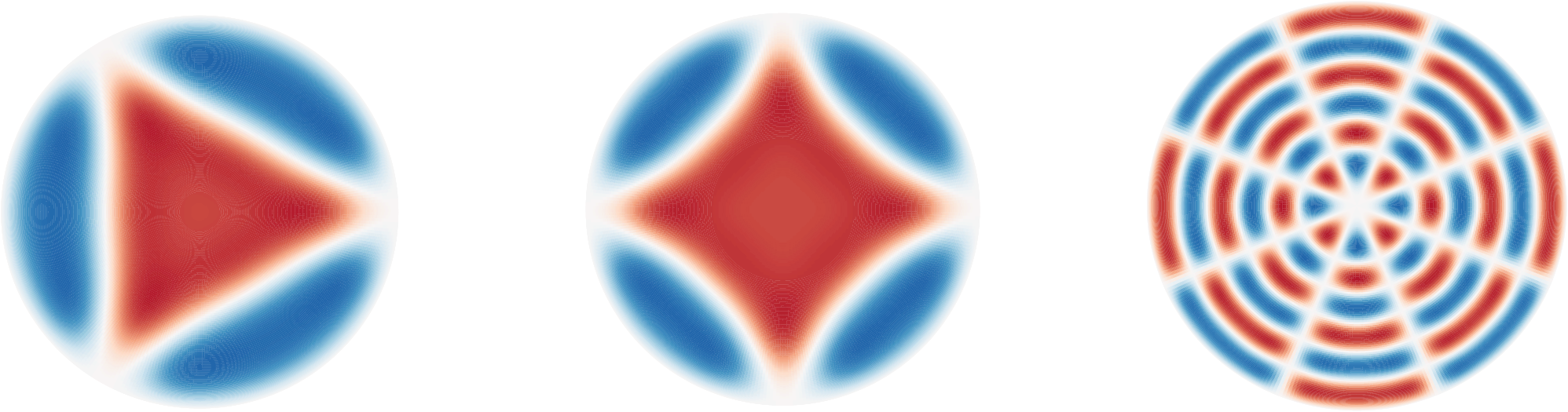}
        \caption{Equilibria to Swift-Hohenberg~\eqref{e:sh0} showing faceting patterns for large driving force $\mu_2$ obtained by continuing solutions bifurcating from linear resonances. Shown are a triangle (left; from the $({3, 0})$--$({0, 1})$ resonance, at $\mu_{1} = 6.003$, $\mu_{2} = 16.973$) and a square (center; from the $({4, 0})$--$({0, 1})$ resonance, at $\mu_{1} = 6.666$, $\mu_{2} = 14.334$). Also shown is a typical pattern arising at large aspect ratio from branches with maximal isotropy, here the $(4,0)$-mode at $\mu_{1} = 22.385$, $\mu_{2} = 0.802$.}
        \label{Polymers Snapshots}
    \end{figure}

We aim here at connecting such local bifurcation analysis in bounded domains with the presence of defects in large or infinite domains. Bifurcations from minimal codimension bifurcations in periodic geometry lead to simple crystalline patterns. Reflecting our interest in point defects, we study rotationally symmetric geometries. Here, bifurcations from minimal codimension bifurcation lead to patterns with the symmetry of eigenfunctions which enforce intricate, typically unstable anti-phase grain boundaries; see Figure~\ref{Polymers Snapshots}, right panel. We therefore focus on higher-codimension bifurcations, induced by eigenvalue resonances, which we show give rise to branches with submaximal isotropy. We demonstrate that these branches then develop into defects at large aspect ratio, far away from the bifurcation point. Our strategy is then summarized as:
\begin{enumerate}
    \item identify \emph{resonances}, that is, linear codimension-two bifurcation points found by varying aspect ratio and driving force;
    \item establish local bifurcation of mixed-mode branches with \emph{submaximal isotropy};
    \item study \emph{global branches} using numerical continuation;
    \item connect \emph{resonance types} and types of \emph{global defects}.
\end{enumerate}
We pursue this goal within the Swift-Hohenberg equation on a disk~\eqref{e:sh0}, and, as a simpler starting point, within the Allen-Cahn equation on an annulus~\eqref{e:ac0}.
In the remainder of this introduction, we set up our two example problems, show some prototypical examples from numerical continuation, and state informally our main theoretical results.

\medskip\textbf{Allen-Cahn on an Annulus.}
We consider the stationary Allen-Cahn equation on an annulus  $\Omega_{\mu_{1}} \subset \mathbb{R}^{2}$,
\begin{equation}\label{AC Starting Equation}
    \Delta u + \mu_{2}u - u^{3} = 0, \qquad x\in \Omega_{\mu_{1}}=\{x\in\R^2|0<R_{\text{in}}<|x|<R_{\text{out}} \}, \quad  \mu_{1}:=R_\text{out},\qquad u=0 \text{ on }\partial\Omega.
\end{equation}
The spectrum of the linearization is simply shifted by $\mu_2$, while $\mu_1$ potentially changes the distance between eigenvalues.  

\textit{Terminology: eigenmodes and resonances:} Eigenfunctions are of the form $v(r)e^{im\theta}$ in polar coordinates and we write $\lambda_{m, k}$ for the corresponding eigenvalue with $k$ zeros of $v(r)$ between $R_{\text{in}}$ and $R_{\text{out}}$. We refer to a $(m,k)$--$(m',k')$ resonance when $\lambda_{m,k}=\lambda_{m',k'}$.
We note that $(m,k)$--$(m',k')$ resonances with  $(m,k)\neq (m',k')$ cannot occur on a disk, which motivates our choice of an annulus. 
%

\begin{figure}[H]
        \centering\includegraphics[scale=0.16]{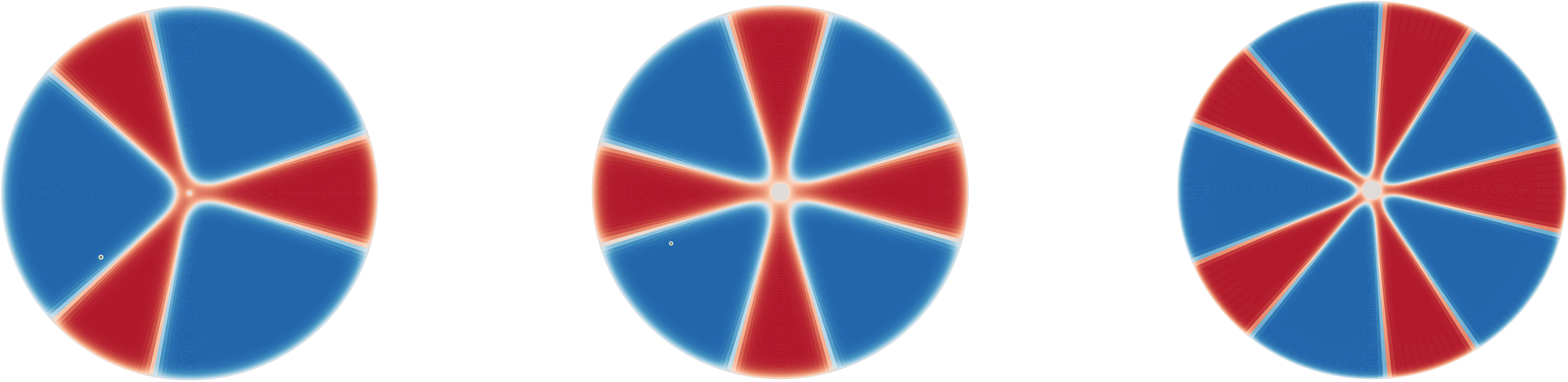}
        \caption{Equilibria to Allen-Cahn~\eqref{e:ac0} showing $k$-end patterns in large aspect ratio $\mu_{1}$ obtained by continuing solutions bifurcating from linear resonances. Shown are a 3-end pattern (left; from the $(3, 0)$--$(0, 1)$ resonance, at $\mu_{1} = 120.894$, $\mu_{2} = 0.0823$, with $R_{\text{in}} = 1.0$); a 4-end pattern (center; from the $(4, 0)$--$(0, 1)$ resonance, at $\mu_{1} = 91.941$, $\mu_{2} = 0.130$, with $R_{\text{in}} = 4.0$); a 5-end pattern (right; from the $(5, 0)$--$(0, 1)$ resonance, at $\mu_{1} = 88.070$, $\mu_{2} = 0.504$, with $R_{\text{in}} = 4.0$) obtained by continuation.}
        \label{K End Single Snapshots}
    \end{figure}

Figure~\ref{K End Single Snapshots} illustrates how mixed-mode branches bifurcating  from  eigenvalue resonances can give rise to interesting stationary patterns at the example of an $(m,0)$--$(0,1)$-resonance, where $\lambda_{m,0}=\lambda_{0,1}$ with $m=3,4,5$. The patterns observed for large outer radius $\mu_1$ resemble $k$-end solutions asymptotic to $2k$ planar almost radial interfaces at large $|x|$; see \S\ref{s:4.1} for details.     

\medskip\textbf{Swift-Hohenberg on an Annulus or a Disk.}
Building on the linear analysis in the Allen-Cahn equation, we turn to the  Swift-Hohenberg equation on an annulus
\begin{equation}\label{SH Equation}
    -(\Delta+1)^{2} u + \mu_{2}u - u^{3} = 0, \quad x\in \Omega_{\mu_{1}}=\{x\in\R^2|0<R_{\text{in}}<|x|<R_{\text{out}} \}, \quad  \mu_{1}:=R_\text{out},\quad u=\Delta u=0 \text{ on }\partial\Omega.
\end{equation}
We will in fact mostly focus on the disk $\Omega=\{x|\,|x|<R_\mathrm{out}\}$, formally setting $R_\mathrm{in}=0$ and omitting the boundary condition at the origin. 

\begin{figure}[H]
        \centering\includegraphics[scale=0.23]{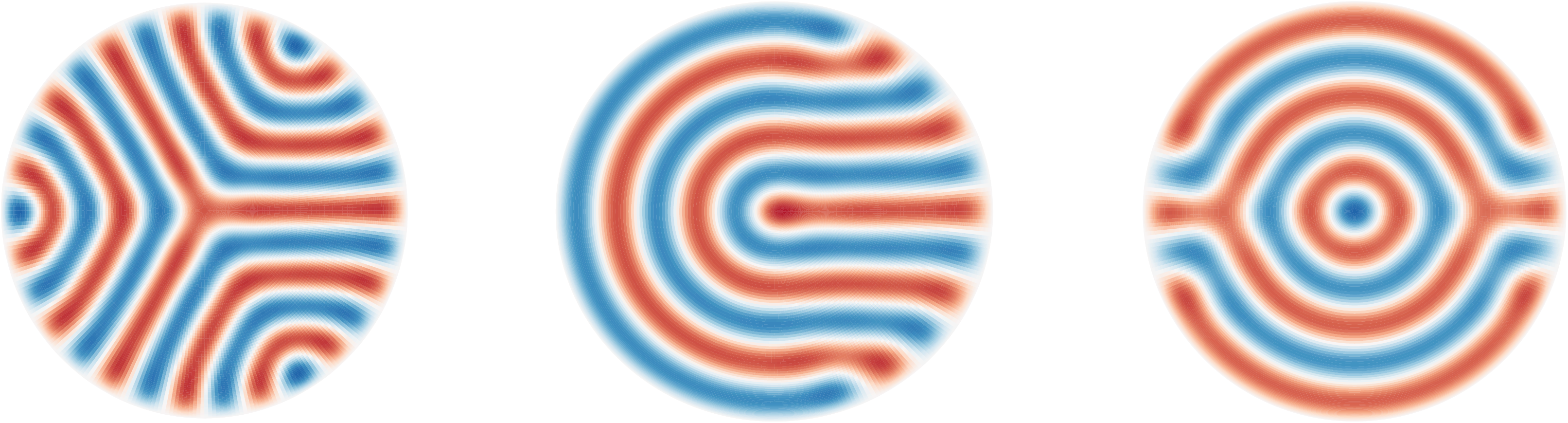}
        \caption{Equilibria to Swift-Hohenberg~\eqref{e:sh0} showing defects in large aspect ratio $\mu_{1}$ obtained by continuing solutions bifurcating from linear resonances. Shown are a concave disclination (left; from the $(6, 0)$--$(3, 1)$ resonance, at $\mu_{1} = 18.704$, $\mu_{2} = 0.998$); a convex disclination (center; from the $(6, 0)$--$(1, 2)$ resonance, at $\mu_{1} = 17.368$, $\mu_{2} = 0.664$); a target with a pair of disclinations on the sides (right; from the $(4, 0)$--$(2, 1)$ resonance, at $\mu_{1} = 17.681$, $\mu_{2} = 1.116$) obtained by continuation.}
        \label{Defects Snapshots}
    \end{figure}

Again, mixed-mode solutions bifurcating  from  eigenvalue resonances can give rise to interesting stationary patterns in large domains as we illustrate in Figures~\ref{Defects Snapshots} and~\ref{Polymers Snapshots}. The examples in Figure~\ref{Defects Snapshots} illustrate the emergence of \emph{topological defects} from resonant bifurcations, starting at a $(6,0)$--$(3,1)$ resonance for a concave disclination at large aspect ratio, a $(6,0)$--$(1,2)$ resonance for a convex disclination, and a $(4,0)$--$(2,1)$ resonance for a target pattern with a pair of concave disclinations.

    This suggests that mixed-mode solutions bifurcating from the trivial solution can be a possible origin of defect formation. In fact, the bifurcations listed here occur as primary bifurcation, that is, they bifurcate from a stable equilibrium, and we suspect that the patterns plotted are in fact stable. 
    

If we, instead of continuing in the outer radius, continue in the linear driving parameter $\mu_2$, we observe \emph{faceting}, the formation of sharp interfaces. Resonances of type $(3,0)$--$(0,1)$ and $(4,0)$--$(0,1)$ lead to the formation of triangles and squares touching the boundary of the disk, resembling for instance  the Triangle Y3 saddle pattern seen in solution landscapes of the confined diblock copolymer and homopolymer of the extended Ohta–Kawasaki model in~\cite{Xu2021}.
    
\medskip\textbf{Theoretical Results.}
Our main theoretical results can be summarized as follows:
\begin{enumerate}
    \item Theorem~\ref{Existence of Resonances AC} gives a general sufficient condition in terms of zeros of Bessel functions for the existence of resonances in terms of azimuthal and radial modes for eigenvalues of the Allen-Cahn linear operator, and Proposition~\ref{Criteria for Existence of Resonances AC} provides specific sufficient criteria. These results extend to Type I resonances for the Swift-Hohenberg linear operator on an annulus; see~\eqref{Type I Resonance} for characterizations of resonances in Swift-Hohenberg.
    \item {Corollary~\ref{Nonexistence of Resonances AC 2} shows the condition in Theorem~\ref{Existence of Resonances AC} is also necessary, and Corollary~\ref{Nonexistence of Resonances AC} identifies specific azimuthal and radial modes of eigenvalues that cannot be in resonance in the Allen-Cahn linear operator.}
    \item Theorem~\ref{Full Existence} establishes the local existence of mixed-mode branches emerging from the trivial solution for the full nonlinear equations. This result extends to Swift-Hohenberg on both an annulus and a disk.
    \item Theorem~\ref{Type II Existence, SH} demonstrates the existence of Type II resonances~\eqref{Type II Resonance} for arbitrary azimuthal and radial modes; see again~\eqref{Type I Resonance} for definitions. 
    \item Proposition~\ref{Most Unstable Resonance, SH} identifies resonances at the top of the spectrum for the Swift-Hohenberg linear operator on a disk.
\end{enumerate}

\medskip\textbf{Outline.}
We analyze the Allen-Cahn equation in \S\ref{s:2} first identifying eigenvalue resonances of the linear operator and then  using Lyapunov-Schmidt reduction to derive amplitude equations for coexisting modes and find symmetry-breaking mixed-mode solutions.
We pursue an analogous program for the Swift-Hohenberg equation in \S\ref{s:3}. In \S\ref{s:4}, we present numerical results for both Allen-Cahn and Swift-Hohenberg, showing in particular global continuation results. 
We present proofs of our main results and auxiliary lemmas in \S\ref{s:5} and \S\ref{s:6}, and conclude with a summary and a discussion of open questions.

\medskip\textbf{AI use.} 
The code was generated with AI assistance (GPT 5.6 Sol) and extensively reviewed by the authors. AI tools (GPT 6.2 Sol) were also used to identify relevant references, theorems, and potentially useful mathematical tools. All other aspects of the research and the writing of the manuscript were carried out by the authors.

\section{Resonances in the Allen-Cahn equation}\label{s:2}
We study the eigenvalue problem of the linearization of~\eqref{AC Starting Equation} at  $u = 0$,
\begin{equation}\label{e:eigac}
    \Delta u + \mu_{2} u = \lambda u,\quad x\in \Omega_{\mu_{1}} := \{x:\,R_{\text{in}}< |x| <R_{\text{out}}\}, \ \mu_1:=R_\mathrm{out}, \qquad \text{and } \ u=0,\quad x\in\partial\Omega_{\mu_{1}}.
\end{equation}
Throughout this section, we will denote $\lambda_{m, k}$ as the eigenvalue corresponding to the eigenfunction with $2m$ azimuthal nodes and $k$ radial nodes between $R_{\text{in}}$ and $R_{\text{out}}$.
\subsection{Linear Analysis}\label{s:2.1}
Using polar coordinates, we set $u = u_{m}(r)e^{im\theta}$ in~\eqref{e:eigac} and find
\begin{equation}\label{Untransformed Radial Equation}
u_{m,rr} + \frac{1}{r}u_{m,r} - \frac{m^{2}}{r^{2}}u_m + \mu_{2}u_m = \lambda_{m, k} u_m.
\end{equation}
With $\omega = \sqrt{\mu_{2} - \lambda_{m, k}}$, rescaling $\sigma = \omega r$, and in the sequel dropping the subscript $m$, this simplifies to
\begin{equation}\label{Transformed Bessel Equation}
    \sigma^{2}u_{\sigma\sigma} + \sigma u_{\sigma} + (\sigma^{2} - m^{2})u = 0.
\end{equation}
The general solution to this equation is
$
    u(\sigma) = AJ_{m}(\sigma) + BY_{m}(\sigma)
$
where $J_{m}$, $Y_{m}$ denote Bessel functions of the first and second kinds of order $m$, respectively, and the boundary conditions become
\begin{equation*}
    \begin{bmatrix}
        J_{m}(\omega R_{\text{in}}) & Y_{m}(\omega R_{\text{in}})\\
        J_{m}(\omega R_{\text{out}}) & Y_{m}(\omega R_{\text{out}})
    \end{bmatrix}\begin{bmatrix}
        A\\
        B
    \end{bmatrix} = \begin{bmatrix}
        0\\
        0
    \end{bmatrix}.
\end{equation*}
Introducing the aspect ratio $\rho := \frac{R_{\text{out}}}{R_{\text{in}}}$ , and writing $ S := \omega R_{\text{in}}$, we can rewrite the boundary conditions as
\begin{equation}\label{b.c. matrix equation}
    \begin{bmatrix}
        J_{m}(S) & Y_{m}(S)\\
        J_{m}(\rho S) & Y_{m}(\rho S)
    \end{bmatrix}\begin{bmatrix}
        A\\
        B
    \end{bmatrix} = \begin{bmatrix}
        0\\
        0
    \end{bmatrix},
\end{equation}
with a nontrivial solution $(A,B)$ when $(\rho, S)$ satisfy
\begin{equation}\label{Wronskian}
    W_{m}(\rho, S) := J_{m}(S)Y_{m}(\rho S) - Y_{m}(S)J_{m}(\rho S) = 0.
\end{equation}
To find $R_{\text{out}}$ where an eigenvalue degeneracy $\lambda_{m_{1}, k_{1}-1} = \lambda_{m_{2}, k_{2}-1} = \lambda^{*}$ occurs, both modes must share the same frequency parameter $\omega^* = \sqrt{\mu_{2} - \lambda^*}$. For a given fixed inner radius $R_{\text{in}}$, this forces both modes to share the exact same non-dimensional frequency $S^{*} = \omega^{*}R_{\text{in}}$. Searching for such a degeneracy is equivalent to looking for $(\rho^{*}, S^{*})$ such that
\begin{equation}\label{AC Bessel System}
        W_{m_{1}}(\rho^{*}, S^{*}) = 0 \quad \text{and }\quad 
        W_{m_{2}}(\rho^{*}, S^{*}) = 0.
\end{equation}
For a fixed mode index $m$ and radial node index $k$, the relation $W_{m}(\rho, S) = 0$ implicitly defines $S$ as a single-variable function of the domain ratio, $S = S_{m, k}(\rho)$ (representing the $k$-th positive root branch). Thus, solving the $2 \times 2$ system~\eqref{AC Bessel System} reduces to finding a geometric aspect ratio $\rho^{*}$ where two distinct root curves intersect:
\begin{equation*}
    S_{m_{1}, k_{1}}(\rho^{*}) = S_{m_{2}, k_{2}}(\rho^{*}).
\end{equation*}
\begin{remark}\label{Preliminary Observations}
    We immediately observe that
    \begin{enumerate}
        \item if $m_{1} = m_{2}$, then $S_{m_{1}, k_{1}}(\rho) < S_{m_{2}, k_{2}}(\rho)$ for all $k_{1} < k_{2}$, since by Sturm-Liouville, for a fixed $m$, the eigenvalues $\beta_{m, k} := \mu_{2} - \lambda_{m, k}$ of the Dirichlet radial operator $-\frac{d^{2}}{dr^{2}} - \frac{1}{r}\frac{d}{dr} + \frac{m^{2}}{r^{2}}$ on $r \in [R_{\text{in}}, R_{\text{out}}]$ are strictly ordered: $\beta_{m, 0} < \beta_{m, 1} < ...$;
        \item if $k_{1} = k_{2}$, then $S_{m_{1}, k_{1}}(\rho) < S_{m_{2}, k_{2}}(\rho)$ for all $m_{1} < m_{2}$, since for a fixed $k$, the Dirichlet radial operator corresponding to $m$ has quadratic form $Q_{m}[u] = \int_{R_{\text{in}}}^{R_{\text{out}}}(|u'|^{2} + \frac{m^{2}}{r^{2}}|u|^{2})r\, dr$, and so $Q_{m_{2}}[u] - Q_{m_{1}}[u] = (m_{2}^{2} - m_{1}^{2})\int_{R_{\text{in}}}^{R_{\text{out}}}\frac{|u|^{2}}{r}\, dr > \frac{m_{2}^{2} - m_{1}^{2}}{R_{\text{out}}^{2}}\int_{R_{\text{in}}}^{R_{\text{out}}}|u|^{2}r\, dr$ for every $u \neq 0$, and thus $\beta_{m_{1}, k} < \beta_{m_{2}, k}$ by the min-max principle.
    \end{enumerate}
\end{remark}
Our {main result} provides conditions for the presence of resonances.  We write
\begin{equation*}
    G_{m_{1}, m_{2}}^{k_{1}, k_{2}}(\rho) := S_{m_{2}, k_{2}}(\rho) - S_{m_{1}, k_{1}}(\rho).
\end{equation*}
Then, $G_{m_{1}, m_{2}}^{k_{1}, k_{2}}(\rho) = 0$ for some $\rho \in (1, \infty)$ is equivalent to a $(m_{1}, k_{1}-1)$--$(m_{2}, k_{2}-1)$ resonance at some $R_{\text{out}}$.\\
In what follows, we denote by $j_{m, k}$ the $k$-th zero of Bessel function of the first kind of order $m$.

\begin{theorem}[Existence and Uniqueness of Resonances]\label{Existence of Resonances AC}
Whenever $1 \le k_{1} < k_{2}$ and $j_{m_{2}, k_{2}} < j_{m_{1}, k_{1}}$, there exists a $\rho^{*} \in (1, \infty)$ such that $S_{m_{1}, k_{1}}(\rho^{*}) = S_{m_{2}, k_{2}}(\rho^{*})$. In addition, any two eigenvalues with distinct angular node numbers can coincide at most once, and every such coincidence is transverse. In particular, $\lambda_{m_{1}, k_{1}-1}$ and $\lambda_{m_{2}, k_{2}-1}$ are resonant at a unique $R_{\text{out}}^{*}$, and $\lambda_{m_{1}, k_{1} - 1}'(R_{\text{out}}^{*}) < \lambda_{m_{2}, k_{2} - 1}'(R_{\text{out}}^{*})$ for $m_{1} > m_{2}$.
\end{theorem}
\noindent The  proof of Theorem~\ref{Existence of Resonances AC} relies on homotopies in $\rho$. We first show that $\lim_{\rho \rightarrow \infty}\rho S_{m, k}(\rho) = j_{m, k}$ in Lemma~\ref{Theorem 2.2, large asymptotics} and that $S_{m, k}(\rho) = \frac{k \pi}{\rho - 1} + O(\rho - 1)$ as $\rho \rightarrow 1^{+}$ in Lemma~\ref{Theorem 2.2, small asymptotics}. Since $S_{m, k}(\rho)$ are continuous, Lemma~\ref{Theorem 2.2, continuity}, we then conclude the proof using the Bessel modulus and phase functions. {Note that $k_{1} < k_{2}$ and $j_{m_{2}, k_{2}} < j_{m_{1}, k_{1}}$ imply $m_{1} > m_{2}$, since $j_{m_{2}, k_{2}} > j_{m_{1}, k_{1}}$ for every $k_{1} < k_{2}$ and $m_{1} \le m_{2}$ by~\cite[\S 15.22]{Watson1944}.}
As a consequence of Theorem~\ref{Existence of Resonances AC} and its associated lemmas, Corollary~\ref{Nonexistence of Resonances AC 2} shows the necessity of the condition in Theorem~\ref{Existence of Resonances AC}, and Corollary~\ref{Nonexistence of Resonances AC} excludes specific resonant eigenvalues.
\begin{corollary}[Nonexistence of Resonances]\label{Nonexistence of Resonances AC 2}
Whenever $1 \le k_{1} < k_{2}$ and $j_{m_{1}, k_{1}} < j_{m_{2}, k_{2}}$, there does not exist $R_{\text{out}} > R_{\text{in}}$ such that $\lambda_{m_{1}, k_{1}}$ and $\lambda_{m_{2}, k_{2}}$ are resonant. In particular, $\lambda_{m_{1}, k_{1}-1}(R_{\text{out}}) > \lambda_{m_{2}, k_{2}-1}(R_{\text{out}})$ for all $R_{\text{out}} > R_{\text{in}}$.
\end{corollary}
\begin{proof}
Assume for contradiction that $j_{m_{1}, k_{1}} < j_{m_{2}, k_{2}}$ and there exists some $R_{\text{out}}^{*}$ such that $\lambda_{m_{1}, k_{1}-1}(R_{\text{out}}^{*}) = \lambda_{m_{2}, k_{2}-1}(R_{\text{out}}^{*})$, where Remark~\ref{Preliminary Observations}(i) forces $m_{1} \neq m_{2}$. Let $D(R_{\text{out}}) := \lambda_{m_{1}, k_{1}-1}(R_{\text{out}}) - \lambda_{m_{2}, k_{2}-1}(R_{\text{out}})$. Lemma~\ref{Theorem 2.2, small asymptotics} and~\ref{Theorem 2.2, large asymptotics} imply that $D(R_{\text{out}}) > 0$ for all $R_{\text{out}}$ sufficiently close to $R_{\text{in}}$ and all sufficiently large $R_{\text{out}}$. However, since $D(R_{\text{out}}^{*}) = 0$, transversality of resonance from Theorem~\ref{Existence of Resonances AC} implies $D'(R_{\text{out}}^{*}) \neq 0$, so $D$ becomes negative at one side of $R_{\text{out}}^{*}$. Since $D > 0$ at both endpoints, continuity of $D$ by Lemma~\ref{Theorem 2.2, continuity} forces another zero, contradicting the uniqueness of resonance. The last statement follows from $D(R_{\text{out}}) > 0$ for all $R_{\text{out}} > R_{\text{in}}$.
\end{proof}
\begin{corollary}\label{Nonexistence of Resonances AC}
If $k_{1} < k_{2}$, then $\lambda_{m_{1}, k_{1}-1}$ and $\lambda_{m_{2}, k_{2} - 1}$ are never resonant for all $m_{1} \le m_{2} + 2(k_{2} - k_{1})$.
\end{corollary}
\begin{proof}
    The statement follows immediately from Corollary~\ref{Nonexistence of Resonances AC 2}, since $j_{m_{1}, k_{1}} < j_{m_{2}, k_{1}+1}$ for all $m_{1} \le m_{2} + 2$ by~\cite[\S 15.22]{Watson1944}.
\end{proof}
\noindent {For a standalone proof of the corollary without invoking Theorem~\ref{Existence of Resonances AC}, see \S\ref{s:A.1}.}
\begin{remark}
    Together, Theorem~\ref{Existence of Resonances AC}, Corollary~\ref{Nonexistence of Resonances AC 2}, and Remark~\ref{Preliminary Observations} fully describe the existence and uniqueness of resonances: For $(m_{1}, k_{1}) \neq (m_{2}, k_{2})$ with $1 \le k_{1} \le k_{2}$ w.l.o.g., $\lambda_{m_{1}, k_{1}-1}$ and $\lambda_{m_{2}, k_{2}-1}$ are resonant at a unique $R_{\text{out}}^{*}$ if and only if $k_{1} < k_{2}$ and $j_{m_{2}, k_{2}} < j_{m_{1}, k_{1}}$.
\end{remark}
We complement Theorem~\ref{Existence of Resonances AC}  using 
properties of zeroes of Bessel functions for more explicit sufficient conditions for resonances. 
\begin{proposition}[Sufficient Criteria for Existence of Resonances]\label{Criteria for Existence of Resonances AC}
For $1 \le k_{1} < k_{2}$ and $0 \le m_{2} < m_{1}$, where $m_{1}, m_{2}, k_{1}, k_{2} \in \mathbb{N}_{0}$, we have $j_{m_{1}, k_{1}} > j_{m_{2}, k_{2}}$
\begin{enumerate}
    \item for any $m_{2} \ge 0$, $m_{1} \ge m_{2} + 3$, $k_{1} = k_{2} - 1$, and $k_{2} \ge 2$ large enough with $j_{m_{2}, k_{2}} > 2\sqrt{(m_{2}+1)(m_{2}+2)}$;
    \item for any $1 \le k_{1} < k_{2}$, $m_{2} \ge 1$, and $m_{1} > m_{2} + \frac{2\sqrt{2}\pi}{\sqrt{\frac{15}{m_{2}+2} + \frac{1}{m_{2}}}}$;
    \item for any $1 \le k_{1} < k_{2}$, $m_{2} = 0$, and $m_{1} \ge (k_{2} - k_{1})\pi$.
\end{enumerate}
\end{proposition}
{We prove the proposition in \S\ref{s:5.2} as a consequence of Lemma~\ref{Proposition 3, Lemma 1}.}
\subsection{Nonlinear Bifurcation Analysis}\label{s:2.2}

We formulate nonlinear bifurcation results under the following assumptions. Assume therefore that we are in the setting of Theorem~\ref{Existence of Resonances AC}, for instance in one of the cases made specific in Proposition~\ref{Criteria for Existence of Resonances AC}. We then assume in addition the following.
\begin{hypothesis}[Nondegenerate mode-interaction]\label{h:nlac}
We assume  
\begin{enumerate}
    \item $\ker(\mathcal{L}(\mu_{1}^{*}, \mu_{2}^{*})) = \text{Span}\{u_{1}(r)e^{im_{1}\varphi}, u_{2}(r)e^{im_{2}\varphi}, c.c.\}$, that is, precisely two eigenvalues are resonant at critical parameters $\mu_{1}^{*}, \mu_{2}^{*}$, where $\mathcal{L}(\mu_{1}, \mu_{2}) := \Delta + \mu_{2}$ on $\Omega_{\mu_{1}}$;
    \item a weak spatial resonance, that is, with $m_1>m_2$, \label{No Strong Spatial Resonance} $m_{1} \neq 3m_{2}$;
    \item noncritical competition\label{Noncritical Competition}: $\alpha_{40}\alpha_{04} \neq 4\alpha_{22}^{2}$ when $m_{2} \neq 0$, and $\alpha_{40}\alpha_{04} \neq 6\alpha_{22}^{2}$ when $m_{2} = 0$; see~\eqref{Def of alpha_ij} for the definition of $\alpha_{ij}$.
\end{enumerate}
\end{hypothesis}
Except for the condition on a weak resonance (which amounts to an initial choice), Hypothesis~\ref{h:nlac} formulates open conditions that we found to hold in the numerical examples considered in \S\ref{s:4}. We now proceed with a Lyapunov-Schmidt bifurcation analysis. 



\medskip\textbf{Amplitude equations.}
We first define a change of variables
\begin{equation*}
    \rho := r - R_{\text{in}} \in [0, \mu_{1} - R_{\text{in}}], \qquad \gamma := \mu_{1} - R_{\text{in}}, \qquad \sigma := \rho/\gamma \in [0, 1]
\end{equation*}
so that in the new variable $\sigma$, the equation for equilibria is posed on the fixed domain $\widehat{\Omega} := (0, 1) \times S^{1}$,
\begin{equation}\label{normalized PDE}
  F(u; \gamma, \mu_{2}) = \frac{1}{\gamma^{2}}u_{\sigma\sigma} + \frac{1}{\gamma}\frac{1}{\gamma \cdot \sigma + R_{\text{in}}}u_{\sigma} + \frac{1}{(\gamma \cdot \sigma + R_{\text{in}})^{2}}u_{\varphi\varphi} + \mu_{2}u - u^{3} = 0,
\end{equation}
mapping $H^2\cap$ b.c. smoothly into  $L^2$. 
We write $\widehat{\mathcal{L}}(\gamma, \mu_{2}) := \frac{1}{\gamma^{2}}\partial_{\sigma\sigma} + \frac{1}{\gamma}\frac{1}{\gamma \cdot \sigma + R_{\text{in}}}\partial_{\sigma} + \frac{1}{(\gamma \cdot \sigma + R_{\text{in}})^{2}}\partial_{\varphi\varphi} + \mu_{2}$ for the linearization at the origin. 
From Hypothesis~\ref{h:nlac}(i), we have a resonance $\widehat{\lambda}_{1} = \widehat{\lambda}_{2}$, where $\widehat{\lambda}_{j} := \widehat{\lambda}_{m_{j}, k_{j}-1}$, $j = 1, 2$, at $\gamma^{*} = \mu_{1}^{*} - R_{\text{in}}$, and
\begin{equation*}
   K := \ker(\widehat{\mathcal{L}}(\gamma^{*}, \mu_{2}^{*})) = \text{Span}\{\widehat{u}_{1}(\sigma)e^{im_{1}\varphi}, \widehat{u}_{2}(\sigma)e^{im_{2}\varphi}, c.c.\}.
\end{equation*}
Here, if $u_{j}(r)e^{im_{j}\varphi}$, $j = 1, 2$, denote the  eigenfunctions on $(R_{\text{in}}, \mu_{1}^{*}) \times S^{1}$ corresponding to the  eigenvalues $\lambda_{j}(\mu_{1}^{*}, \mu_{2}^{*}) = \widehat{\lambda}_{j}(\gamma^{*}, \mu_{2}^{*})$, then
\begin{equation*}
    \widehat{u}_{j}(\sigma) := u_{j}(R^{*}(\sigma)), \qquad R^{*}(\sigma) := R_{\text{in}} + \gamma^{*}\sigma
\end{equation*}
and elements in the kernel are normalized as
\begin{equation*}
    \|\widehat{u}_{j}(\sigma)e^{\pm im_{j}\varphi}\|_{L^{2}(\widehat{\Omega}, \gamma^{*}R^{*}(\sigma)\, d\sigma\, d\varphi)} = 1, \quad j = 1, 2.
\end{equation*}
In the Lyapunov-Schmidt setting, we write $u$ as
\begin{equation*}
    u = A_{1}\widehat{u}_{1}(\sigma)e^{im_{1}\varphi} + A_{2}\widehat{u}_{2}(\sigma)e^{im_{2}\varphi} + \overline{A_{1}}\widehat{u}_{1}(\sigma)e^{-im_{1}\varphi} + \overline{A_{2}}\widehat{u}_{2}(\sigma)e^{-im_{2}\varphi} + \mathrm{h.o.t.}
\end{equation*}
Setting $\gamma = \gamma^{*} + \delta_{1}$ and $\mu_{2} = \mu_{2}^{*} + \delta_{2}$, the Lyapunov-Schmidt reduced  equations for $A_{1}$ and $A_{2}$ are given by
\begin{align*}
    0 & = \int_{\sigma = 0}^{1}\int_{\varphi = 0}^{2\pi}F(u; \gamma, \mu_{2})\widehat{u}_{1}(\sigma)e^{-im_{1}\varphi}\gamma^{*}R^{*}(\sigma)\, d\varphi\, d\sigma\\
    0 & = \int_{\sigma = 0}^{1}\int_{\varphi = 0}^{2\pi}F(u; \gamma, \mu_{2})\widehat{u}_{2}(\sigma)e^{-im_{2}\varphi}\gamma^{*}R^{*}(\sigma)\, d\varphi\, d\sigma
\end{align*}
which, solving for the component of $u$ in the complement of the kernel, gives us at leading order, using Hypothesis~\ref{h:nlac}(ii), when $m_{2} \neq 0$,
\begin{equation}\label{Cubic Amp Equations, m_2 nonzero}
    \begin{cases}
        0 = A_{1}(\delta_{2} + \nu_{1}\delta_{1} - 3\alpha_{40}|A_{1}|^{2} - 6\alpha_{22}|A_{2}|^{2})+ \mathcal{R}_1 \\
        0 = A_{2}(\delta_{2} + \nu_{2}\delta_{1} - 3\alpha_{04}|A_{2}|^{2} - 6\alpha_{22}|A_{1}|^{2})+ \mathcal{R}_2
    \end{cases},
\end{equation}
with 
\begin{equation}\label{e:hot}
\mathcal{R}_j= O\left((\delta_1^2+\delta_2^2)(|A_1|+|A_2|)+(|\delta_1|+|\delta_2|)(|A_1|^3+|A_2|^3)+|A_1|^5+|A_2|^5\right), \quad j=1,2,
\end{equation}
and 
\begin{equation}\label{Def of alpha_ij}
    \alpha_{ij} = 2\pi\gamma^{*}\int_{\sigma}\widehat{u}_{1}(\sigma)^{i}\widehat{u}_{2}(\sigma)^{j}R^{*}(\sigma)\, d\sigma=  2\pi\int_{r}u_{1}(r)^{i}u_{2}(r)^{j}r\, dr,
\end{equation}
where the second expression reverted to the unscaled domain through $dr = \gamma^{*}d\sigma$.
Also, $\nu_{j} = \frac{\partial\widehat{\lambda}_{j}}{\partial \gamma}(\gamma^{*}, \mu_{2}^{*}) = \frac{\partial\lambda_{j}}{\partial\mu_{1}}(\mu_{1}^{*}, \mu_{2}^{*}) = 2\pi \mu_{1}^{*}(u_{j}'(\mu_{1}^{*}))^{2}$ through the Hadamard variational formula; see \S\ref{s:5.3} for details. In particular, by Theorem~\ref{Existence of Resonances AC}, since $m_{1} > m_{2}$ by Hypothesis \ref{h:nlac}(ii), we have that $\nu_{1} < \nu_{2}$.\\
For the case $m_{2} = 0$, we choose $A_{2} \in \mathbb{R}$ and parameterize the kernel via
\begin{equation*}
    u = A_{1}\widehat{u}_{1}(\sigma)e^{im_{1}\varphi} + \sqrt{2}A_{2}\widehat{u}_{2}(\sigma) + \overline{A_{1}}\widehat{u}_{1}(\sigma)e^{-im_{1}\varphi}.
\end{equation*}
Following the strategy above, we find that 
%
\begin{equation}\label{Cubic Amp Equations, m_2 zero}
    \begin{cases}
        0 = A_{1}(\delta_{2} + \nu_{1}\delta_{1} - 3\alpha_{40}|A_{1}|^{2} - 6\alpha_{22}|A_{2}|^{2})+\mathcal{R}_1\\
        0 = A_{2}(\delta_{2} + \nu_{2}\delta_{1} - 3\tilde{\alpha}_{04}|A_{2}|^{2} - 6\alpha_{22}|A_{1}|^{2})+\mathcal{R}_2
    \end{cases},
\end{equation}
where $\tilde{\alpha}_{04} := \frac{2}{3}\alpha_{04}$, with higher-order terms as in~\eqref{e:hot}.

\medskip\textbf{Symmetries, pure, and mixed-mode equilibria.} Symmetries of the original equation are induced by the action of spatial reflections $\kappa$ and rotations by angles $\psi$, and reflections $\tau$ in the range $u\mapsto -u$. These symmetries act on the kernel, giving us an equivariance of the reduced equation with respect to $\Gamma=O(2)\times \Z_2$, generated by 
\begin{equation*}
    T_{\psi}(A_{1}, A_{2}) = (e^{im_{1}\psi}A_{1}, e^{im_{2}\psi}A_{2}), \qquad \kappa(A_{1}, A_{2}) = (\overline{A_{1}}, \overline{A_{2}}), \qquad \tau(A_{1}, A_{2}) = (-A_{1}, -A_{2}).
\end{equation*}
A general classification of isotropy subgroups and bifurcation diagrams was carried out in the literature~\cite{Dangelmayr1986}. Our focus here is on a simple class of solutions which arise naturally in the leading-order, cubic part of the reduced equation~\eqref{Cubic Amp Equations, m_2 nonzero}:
\begin{align}
    \text{Pure mode-$j$ equilibria:\qquad}& A_1,A_2\in\R,\quad A_1A_2=0, \quad  A_j>0;\\
     \text{Mixed mode equilibria:\qquad}& A_1,A_2\in\R,\quad A_1A_2\neq 0;
\end{align}

Note that the subspace $A_1,A_2\in\R$ is simply the fixed-point subspace of the spatial reflection $\kappa$ and thus invariant under $F$, and we may therefore restrict to this subspace in our search for solutions and will indeed do so in the subsequent discussion. We may further assume that one of the amplitudes is positive after possibly applying $\tau$. 
Note, however, that pure modes are not forced by symmetry, that is, the subspace $A_1=0$ is not necessarily a fixed-point subspace: a rotation by $2\pi/m_2$ fixes $A_2$ but does not force $A_1=0$ when $m_1$ is an odd multiple of $m_2$. Indeed, the equation may in this case exhibit higher-order terms of the form $A_2^{m_1/m_2}$ within $\mathcal{R}_1$. 

\medskip\textbf{Isotropy subgroups of pure and mixed-mode equilibria.}
Now, for a solution $u$ with amplitudes $(A_1,A_2)$, its isotropy subgroup is defined as $\Sigma_{u} = \{g \in \Gamma: gA = A\}$. 
Let us set
\begin{equation}\label{e:s1s2}
    d = \text{gcd}(m_{1}, m_{2}), \qquad m_{1} = ds_{1}, \qquad m_{2} = ds_{2}, \qquad \text{gcd}(s_{1}, s_{2}) = 1.
\end{equation}
Restricting to $\text{Fix}_{K}(\langle\kappa\rangle) = \{(A_{1}, A_{2}) \in \mathbb{R}^{2}\}$, we quickly find  that the isotropy of a pure-mode $j$ equilibrium is  $\Sigma_{j} = \langle \kappa, \tau T_{\pi/m_{j}} \rangle$.
If $m_{2} = 0$, $\Sigma_{2} = O(2) \times \{+1\}$. In particular, for pure-mode patterns with azimuthal mode $m\neq 0$, the regions in the domain where $u>0$ and where $u<0$ are conjugate by a rotation. This is not true for  mixed mode patterns, where a short calculation demonstrates that its isotropy subgroup is
\begin{equation*}
    \Sigma_{12} = \Sigma_{1} \cap \Sigma_{2} = \begin{cases}
        \langle \kappa, \tau T_{\pi/d} \rangle & \text{if $s_{1}, s_{2}$ both odd}\\
        \langle \kappa, T_{2\pi/d} \rangle & \text{otherwise}
    \end{cases}.
\end{equation*}
Indeed, for a mixed mode equilibrium with $A_{1}, A_{2} \neq 0$, we need to find all $\tau \in \{+1, -1\}$ and $\psi$ such that
\begin{equation*}
    \tau e^{im_{1}\psi}=1, \qquad \tau e^{im_2\psi}=1.
\end{equation*}
If $\tau = +1$, $e^{im_{1}\psi} = e^{im_{2}\psi} = 1$ implies $m_{1}\psi, m_{2}\psi \in 2\pi\mathbb Z$, so the smallest positive common rotation is $\psi=\frac{2\pi}{d}$, and all common ordinary rotations are generated by $T_{2\pi/d}$.\\
On the other hand, if $\tau = -1$, $e^{im_{1}\psi} = e^{im_{2}\psi} = -1$ implies $m_{j}\psi=(2\ell_{j}+1)\pi$, $l_{j} \in \mathbb{Z}$. Eliminating $\psi$, we obtain
\begin{equation}\label{isotropy condition}
    s_{2}(2\ell_{1}+1)=s_{1}(2\ell_{2}+1).
\end{equation}
Since the factors $2\ell_{j} + 1$ are odd and $s_{1}, s_{2}$ are coprime,~\eqref{isotropy condition} is possible exactly when both $s_{1}$ and $s_{2}$ are odd by choosing $\psi = \frac{\pi}{d}$, so $\tau T_{\pi/d}$ fixes both modes. If one of $s_{1}, s_{2}$ is even and the other is odd,~\eqref{isotropy condition} would equate an odd number with an even number, which is impossible. Also, since $s_{1}, s_{2}$ are coprime, they cannot be both even.
Since $m_{1} \neq m_{2}$ which implies $\Sigma_{1} \neq \Sigma_{2}$ by Hypothesis~\ref{h:nlac}(ii), $\Sigma_{12} \subsetneq \Sigma_{1}$ when $s_{1}, s_{2}$ are both odd and $s_{2} = 1$, and $\Sigma_{12} \subsetneq \Sigma_{1}, \Sigma_{2}$ otherwise. In other words, mixed mode equilibria retain only the symmetries common to both pure modes, so they have a smaller isotropy subgroup.

The isotropy calculation above concerns the symmetry inherited from~\eqref{AC Starting Equation}. This should be distinguished from an additional \emph{leading-order} symmetry of the cubic order Lyapunov–Schmidt equations, which allows for two separate phase rotations $A_j\mapsto e^{i \psi_j}A_j$. Including the $\mathcal{R}_j$, resonant terms break this continuous phase degeneracy and select discrete phase relations between the two critical modes; see Remark~\ref{r:symbreak}.

Lastly, we briefly comment on equilibria with different signs of amplitudes. Pure-mode $j$ equilibria with opposite signs are conjugate by the reflection symmetry $\tau$ and by a rotation of $\pi/m_j$. Of the four mixed-mode equilibria $(\pm A_{1},\pm A_{2})$, two pairs are simply conjugate by $\tau$. These two pairs are not necessarily conjugate by symmetry as we shall find now. 
When $m_{2} = 0$, we see that $T_{\pi/m_{1}}(A_{1}, A_{2}) = (-A_{1}, A_{2})$. When $m_{2} \neq 0$, finding $\psi$ such that $T_{\psi}(A_{1}, A_{2}) = (-A_{1}, A_{2})$ or $T_{\psi}(A_{1}, A_{2}) = (A_{1}, -A_{2})$ is equivalent to solving for $\psi$ such that $e^{im_{1}\psi} = -1$, $e^{im_{2}\psi} = 1$ or $e^{im_{1}\psi} = 1$, $e^{im_{2}\psi} = -1$. The former set of conditions is equivalent to finding $\ell_{1}, \ell_{2} \in \mathbb{Z}$ such that $m_{1}\psi = (2\ell_{1} + 1)\pi$, $m_{2}\psi = 2\ell_{2}\pi$, possible if and only if $2\ell_{2}s_{1} = (2\ell_{1} + 1)s_{2}$. Similarly, the latter set of conditions is possible if and only if $2\ell_{1}s_{2} = (2\ell_{2} + 1)s_{1}$ for some $\ell_{1}, \ell_{2} \in \mathbb{Z}$.\\
This implies that, if $s_{1}$ and $s_{2}$ are both odd, then such $\psi$ is impossible. If one of $s_{1}$ and $s_{2}$ is odd and the other is even, then $T_{\pi/d}(A_{1}, A_{2}) = (A_{1}, -A_{2})$ when $s_{1}$ is even and $T_{\pi/d}(A_{1}, A_{2}) = (-A_{1}, A_{2})$ when $s_{1}$ is odd.

In other words, precisely if $\frac{m_{j}}{\text{gcd}(m_{1}, m_{2})}$, $j = 1, 2$ are both odd, then $(A_{1}, A_{2})$ and $(-A_{1}, A_{2})$ are not conjugate by symmetry and the bifurcation branches may exhibit globally different behavior. 

\medskip\textbf{Solving the reduced equations.}
%
Finding equilibria in~\eqref{Cubic Amp Equations, m_2 nonzero} is somewhat routine. We first consider the leading-order equation, ignoring the $\mathcal{R}_j$, and then discuss robustness with respect to these error terms. We set $\chi_{j} = \delta_{2} + \nu_{j}\delta_{1}$, $j = 1, 2$. When $A_{1}, A_{2} \neq 0$, we calculate that
\begin{equation*}
    \begin{bmatrix}
        3\alpha_{40} & 6\alpha_{22}\\
        6\alpha_{22} & 3\alpha_{04}
    \end{bmatrix}\begin{bmatrix}
        A_{1}^{2}\\
        A_{2}^{2}
    \end{bmatrix} = \begin{bmatrix}
        \chi_{1}\\
        \chi_{2}
    \end{bmatrix} \qquad \Longrightarrow \qquad \begin{bmatrix}
        A_{1}^{2}\\
        A_{2}^{2}
    \end{bmatrix} = \frac{1}{3(\alpha_{40}\alpha_{04} - 4\alpha_{22}^{2})}\begin{bmatrix}
        \alpha_{04}\chi_{1} - 2\alpha_{22}\chi_{2}\\
        \alpha_{40}\chi_{2} - 2\alpha_{22}\chi_{1}
    \end{bmatrix}.
\end{equation*}
This readily yields the following proposition.
\begin{proposition}[Equilibria at Cubic Order]\label{Cubic Existence}
    Assume Hypothesis~\ref{h:nlac}, so that in particular $\alpha_{40}\alpha_{04} - 4\alpha_{22}^{2}\neq 0$. Then    
    at  cubic order, in addition to the trivial equilibrium $A_1=A_2=0$, we have:
\begin{enumerate}
    \item no other equilibria when $\chi_{1}, \chi_{2} < 0$;
    \item only the pure-mode 1 equilibrium  $(|A_{1}|, |A_{2}|) = (\sqrt{\frac{\chi_{1}}{3\alpha_{40}}}, 0)$ when $\chi_{1} > 0$ and $\chi_{2} < 0$;
    \item only the pure-mode 2 equilibrium $(|A_{1}|, |A_{2}|) = (0, \sqrt{\frac{\chi_{2}}{3\alpha_{04}}})$ when $\chi_{2} > 0$ and $\chi_{1} < 0$;
    \item both pure-mode equilibria  if $\chi_{1}, \chi_{2} > 0$, and in addition a mixed-mode equilibrium
    \begin{equation*}
        (|A_{1}|, |A_{2}|) = \bigg(\sqrt{\frac{\alpha_{04}\chi_{1} - 2\alpha_{22}\chi_{2}}{3(\alpha_{40}\alpha_{04} - 4\alpha_{22}^{2})}}, \sqrt{\frac{\alpha_{40}\chi_{2} - 2\alpha_{22}\chi_{1}}{3(\alpha_{40}\alpha_{04} - 4\alpha_{22}^{2})}}\bigg)
    \end{equation*}
     if and only if
\[     \frac{2\alpha_{22}}{\alpha_{40}} < \frac{\chi_{2}}{\chi_{1}} < \frac{\alpha_{04}}{2\alpha_{22}} \text{ when } \alpha_{04}\alpha_{40} > 4\alpha_{22}^{2}, \qquad\text{ and }   \quad     \frac{\alpha_{04}}{2\alpha_{22}} < \frac{\chi_{2}}{\chi_{1}} < \frac{2\alpha_{22}}{\alpha_{40}} \text{ when } \alpha_{04}\alpha_{40} < 4\alpha_{22}^{2}.
\]
\end{enumerate}
\end{proposition}
\begin{remark}\label{Existence Cones}
    Proposition~\ref{Cubic Existence} can be readily translated into $\delta$-parameter space $(\delta_1,\delta_2)\in\R^2$ subsituting $\chi_j=\delta_2+\nu_j\delta_1$. We refer to the induced regions in $\delta$-parameter space as $\mathcal{C}_j$ for existence of pure mode $j$ equilibria and $\mathcal{C}_{12}$ for mixed-mode equilibria.  This shows that there always exists an open parameter region such that mixed-mode equilibria bifurcate. 
\end{remark}
A simple scaling and an Implicit Function Theorem argument demonstrate that the solutions found in Proposition~\ref{Cubic Existence} yield solution branches for the full equation including higher-order corrections $\mathcal{R}_j$. We state here the existence of a mixed-mode branch; similar statements hold for pure-mode equilibria. 
\begin{theorem}[Existence of Local Bifurcation Branches]\label{Full Existence}
For the full nonlinear equations in $\text{Fix}_{K}(\langle \kappa \rangle)$
\begin{equation*}
    \begin{cases}
        0 = A_{1}(\chi_{1} - 3\alpha_{40}|A_{1}|^{2} - 6\alpha_{22}|A_{2}|^{2}) + \mathcal{R}_{1}(A_{1}, A_{2}, \delta_{1}, \delta_{2})\\
        0 = A_{2}(\chi_{2} - 3\alpha_{04}|A_{2}|^{2} - 6\alpha_{22}|A_{1}|^{2}) + \mathcal{R}_{2}(A_{1}, A_{2}, \delta_{1}, \delta_{2})
    \end{cases},
\end{equation*}
let $d = (d_{1}, d_{2}) \in \mathcal{C}_{12}$ be a parameter direction in the cone of mixed-mode existence at leading order with associated mixed-mode solutions $(a_{1}, a_{2})(\chi_1,\chi_2)$. Then, there exists $\eps_{0} > 0$ and a smooth branch of nontrivial mixed-mode solutions
\begin{equation*}
    (A_{1}(\eps), A_{2}(\eps))= \eps(a_{1},a_{2}) + O(\eps^{3}),
\end{equation*}
for $0 < \eps < \eps_{0}$ and $(\mu_{1}, \mu_{2}) = (\mu_{1}^{*}, \mu_{2}^{*}) + \eps^2(d_{1}, d_{2})$. 
\end{theorem}
\begin{proof}
Scaling $A_j=\eps a_j$, we find that error terms $\mathcal{R}_j=O(\eps^5)$ are of higher order. At $\eps=0$ we find mixed-mode equilibria with invertible linearization, that hence persist for positive $\eps$. We omit the straightforward but somewhat lengthy details. 
\end{proof}

\begin{remark}[Breaking the leading order symmetry]\label{r:symbreak}
    The cubic amplitude equations possess a continuous symmetry, allowing to rotate $A_1$ and $A_2$ separately in the complex plane. Higher-order terms will in general select  the mixed phase $\phi := s_{2}\theta_{1} - s_{1}\theta_{2}$; see also~\cite{Dangelmayr1986}. Our statements eliminate this additional symmetry by restricting to reflection symmetric solutions. 
    
    General terms in the amplitude equations have the form $A_{1}^{p_{1}}\overline{A_{1}}^{q_{1}}A_{2}^{p_{2}}\overline{A_{2}}^{q_{2}}$, with
\begin{equation*}
    \begin{cases}
        (p_{1} - q_{1}-1)m_{1} + (p_{2} - q_{2})m_{2} = 0 & \text{in the $A_{1}$ equation}\\
        (p_{1} - q_{1})m_{1} + (p_{2} - q_{2}-1)m_{2} = 0 & \text{in the $A_{2}$ equation}
    \end{cases}.
\end{equation*}
Further, since $F$ is odd in $u$, only odd-order terms occur. Using notation from~\eqref{e:s1s2}, we find quickly that 
at order $2n+1$,
\begin{equation}\label{q1 + q2 equation}q_{1} + q_{2} = n + \frac{\ell(s_{1} - s_{2})}{2}.
\end{equation}
The symmetry-breaking terms in the $A_1$-equation correspond to nonzero integers $\ell$ satisfying $\ell(s_{1}-s_{2})\in 2\mathbb Z$ and $|1+\ell s_{2}|+|\ell|s_{1}\le 2n+1$.
The $A_{2}$ equation yields similar conditions $p_{1} - q_{1} = -\ell s_{2}$, $p_{2} - q_{2} = 1 + \ell s_{1}$, and $q_{1} + q_{2} = n - \frac{\ell(s_{1} - s_{2})}{2}$, without further restrictions on  the set of admissible $\ell$.


    
As an example, in the case $(s_{1}, s_{2}) = (5, 1)$, $\ell = -1$, we find  $q_{1} = q_{2} = 0$, and $p_{1} = 0,\ p_{2} = 5$, thus predicting a term  $A_{2}^{5}$ in the $A_{1}$ equation, and similarly a term $A_{1}\overline{A_{2}}^{4}$ in the $A_{2}$ equation. Assuming at least one of the coefficients in front of these terms is nonzero, the imaginary parts of the resulting amplitude equations at quintic order give us
\begin{equation*}
    \sin(\theta_{1} - 5\theta_{2}) = 0 \Longrightarrow \phi = \theta_{1} - 5\theta_{2} \in \{0, \pi\} \mod 2\pi,
\end{equation*}
which are in fact the two real phase choices in $\operatorname{Fix}_{K}(\kappa)$. As a second example, consider $(s_{1}, s_{2}) = (2, 1)$, $\ell = -2$, so  $p_{1} = 0$, $q_{1} = 1$, $p_{2} = 4$, $q_{2} = 0$. Thus, we predict a term $\overline{A_{1}}A_{2}^{4}$ term in the $A_{1}$ equation, and similarly a term $A_{1}^{2}\overline{A_{2}}^{3}$ in the $A_{2}$ equation. Assuming at least one of the coefficients in front of these terms is nonzero, the imaginary parts of the resulting amplitude equations at quintic order give us
\begin{equation*}
    \sin(2\theta_{1} - 4\theta_{2}) = 0 \Longrightarrow \phi = \theta_{1} - 2 \theta_{2} \in \{0, \frac{\pi}{2}, \pi, \frac{3\pi}{2}\} \mod 2\pi.
\end{equation*}
The symmetry $\rho: u \mapsto -u$ sends $(\theta_{1},\theta_{2}) \mapsto (\theta_{1}+\pi,\theta_{2}+\pi)$, and therefore $\phi \mapsto \phi-\pi$. Thus, $0$ and $\pi$ represent the same phase class up to the $\mathbb{Z}_{2}$-symmetry, and likewise $\frac{\pi}{2}$ and $\frac{3\pi}{2}$. Hence, there are two distinct phase classes, represented by $\phi=0$ and $\phi=\frac{\pi}{2}$, corresponding to the mixed-mode branches in $\operatorname{Fix}_{K}(\kappa)$ and $\operatorname{Fix}_{K}(\rho\kappa)$, respectively.
\end{remark}
\section{Resonances in the Swift-Hohenberg equation}\label{s:3}
We now study the Swift-Hohenberg equation relying on the tools developed in the previous section for the Allen-Cahn equation. The  analysis of the linear operator 
\begin{equation}\label{SH Eigenvalue Problem}
    -(\Delta + 1)^{2}u + \mu_{2}u = \lambda u, \quad x\in \Omega_{\mu_{1}} := \{x:\,R_{\text{in}}< |x| <R_{\text{out}}\}, \ \mu_1:=R_\mathrm{out}, \qquad \text{and } \  u = \Delta u = 0, \quad x\in\partial\Omega_{\mu_{1}},
\end{equation}
is greatly simplified by the following observation. 
\begin{proposition}[Decomposition of the Fourth-Order Problem into Second-Order Problems]\label{Decomposition}
Let $A := -\Delta_{D}$ be the Dirichlet Laplacian on $\Omega$ with $D(A) = H^{2}(\Omega) \cap H_{0}^{1}(\Omega)$, and define $\mathcal{L} := -(\Delta + 1)^{2} + \mu_{2}I$ with $D(\mathcal{L}) = D(A^{2}) = \{u \in H^{4}(\Omega): u = 0, \ \Delta u = 0 \ \text{on $\partial \Omega$}\}$. For $\lambda \le \mu_{2}$, letting $\xi_{\pm} = 1 \pm \sqrt{\mu_{2} - \lambda}$, we have that $\lambda \in \sigma_{p}(\mathcal{L})$ if and only if at least one of $\xi_{+}$ or $\xi_{-}$ is an eigenvalue of $-\Delta_{D}$.
\end{proposition}
{We prove the proposition in \S\ref{s:5.7}.}
\subsection{Resonances in the linear operator}\label{s:3.1}
We start mimicking the Allen-Cahn analysis on an annulus before studying the linearization on a disk. 

\medskip\textbf{Swift-Hohenberg on an annulus.}
Based on Proposition~\ref{Decomposition}, we find eigenvalues through
\begin{equation*}
    \lambda_{m, k} = \mu_{2} - (1-\xi_{m, k})^{2} \Longleftrightarrow \xi_{m, k} = 1 \pm \sqrt{\mu_{2} - \lambda_{m, k}},
\end{equation*}
where $\xi_{m, k}$ is the eigenvalue corresponding to the Dirichlet Laplacian eigenfunction with $2m$ azimuthal nodes and $k$ radial nodes between $R_{\text{in}}$ and $R_{\text{out}}$.\\
By~\cite[Prop. 3.2.2]{Levitin2023},  $\xi_{m, k}(R_{\text{out}})$ is strictly decreasing in $R_{\text{out}}$. We show below in Lemma~\ref{Theorem 2.2, continuity} that $\lambda_{m, k}$ is continuous in $\rho$, and in Lemmas~\ref{Theorem 2.2, large asymptotics} and~\ref{Theorem 2.2, small asymptotics}, respectively,  that
\begin{equation*}
    \lim_{R_{\text{out}} \rightarrow R_{\text{in}}}\xi_{m, k}(R_{\text{out}}) = +\infty, \qquad \lim_{R_{\text{out}} \rightarrow +\infty}\xi_{m, k}(R_{\text{out}}) = 0.
\end{equation*}
Hence, for each $(m, k)$, there exists $R_{\text{in}} < R_{\text{out}}^{m, k} < +\infty$ such that
\begin{itemize}
    \item $\xi_{m, k}(R_{\text{out}}^{m, k}) = 1$, $\xi_{m, k}(R_{\text{out}}) = 1 + \sqrt{\mu_{2} - \lambda_{m, k}} > 1$ for $R_{\text{out}} < R_{\text{out}}^{m, k}$, and $\xi_{m, k}(R_{\text{out}}) = 1 - \sqrt{\mu_{2} - \lambda_{m, k}} < 1$ for $R_{\text{out}} > R_{\text{out}}^{m, k}$;
    \item $\lambda_{m, k}(R_{\text{out}}) = \mu_{2} - (1-\xi_{m, k}(R_{\text{out}}))^{2}$ is strictly increasing for $R_{\text{out}} < R_{\text{out}}^{m, k}$ and strictly decreasing for $R_{\text{out}} > R_{\text{out}}^{m, k}$, with
    \begin{equation*}
        \lim_{R_{\text{out}} \rightarrow R_{\text{in}}}\lambda_{m, k} = -\infty, \quad \lim_{R_{\text{out}} \rightarrow R_{\text{out}}^{m, k}}\lambda_{m, k} = \mu_{2}, \quad \lim_{R_{\text{out}} \rightarrow +\infty}\lambda_{m, k} = \mu_{2} - 1.
    \end{equation*}
\end{itemize}
From \S\ref{s:2.1}, recall that $S_{m, k}(\rho) = \sqrt{\xi_{m, k-1}(\rho)}R_{\text{in}}$ where $\rho = \frac{R_{\text{out}}}{R_{\text{in}}}$ and the relation~\eqref{Wronskian}. An eigenvalue degeneracy $\lambda_{m_{1}, k_{1}-1} = \lambda_{m_{2}, k_{2}-1} = \lambda^{*}$ happens at $\rho^{*}$ if either of the two possibilities occurs:
\begin{enumerate}
    \item (\textit{Type I Resonance}) $\xi_{m_{1}, k_{1} - 1} = 1 \pm \sqrt{\mu_{2} - \lambda_{m_{1}, k_{1}-1}}$ and $\xi_{m_{2}, k_{2} - 1} = 1 \pm \sqrt{\mu_{2} - \lambda_{m_{2}, k_{2}-1}}$, which means the two distinct root curves intersect:
    \begin{equation}\label{Type I Resonance}
        S_{m_{1}, k_{1}}(\rho^{*}) = S_{m_{2}, k_{2}}(\rho^{*}).
    \end{equation}
    In other words, a Type I resonance takes place when both eigenvalues are on their $+$ branch or when both are on their $-$ branch.
    \item (\textit{Type II Resonance}) $\xi_{m_{1}, k_{1} - 1} = 1 \pm \sqrt{\mu_{2} - \lambda_{m_{1}, k_{1}-1}}$ and $\xi_{m_{2}, k_{2} - 1} = 1 \mp \sqrt{\mu_{2} - \lambda_{m_{2}, k_{2}-1}}$, which means the two distinct root curves satisfy:
    \begin{equation}\label{Type II Resonance}
        \xi_{m_{1}, k_{1} - 1} + \xi_{m_{2}, k_{2} - 1} = 2 \Longleftrightarrow S_{m_{1}, k_{1}}(\rho^{*})^{2} + S_{m_{2}, k_{2}}(\rho^{*})^{2} = 2R_{\text{in}}^{2}.
    \end{equation}
    In other words, a Type II resonance takes place when one eigenvalue is on its $+$ branch, while the other is on its $-$ branch. If $S_{m_{1}, k_{1}}(\rho^{*}) > S_{m_{2}, k_{2}}(\rho^{*})$, then $\lambda_{m_{1}, k_{1}-1}(\rho^{*})$ is on its $+$ branch while $\lambda_{m_{2}, k_{2}-1}(\rho^{*})$ is on its $-$ branch, and vice versa.
\end{enumerate}
The existence, uniqueness, transversality, and some sufficient criteria on Type I resonances follow exactly as discussed in Theorem~\ref{Existence of Resonances AC} and Proposition~\ref{Criteria for Existence of Resonances AC} in \S\ref{s:2.1}.
On the other hand, the main result on Type II resonances is the following {theorem, whose proof is included in \S\ref{s:5.8} as a consequence of Lemmas~\ref{Theorem 2.2, large asymptotics},~\ref{Theorem 2.2, small asymptotics}, and~\ref{Theorem 2.2, continuity}}.
\begin{theorem}[Existence of Type II Resonances]\label{Type II Existence, SH}
    For any fixed pairs $(m_{1}, k_{1}) \neq (m_{2}, k_{2})$, there exists a unique $R_{\text{out}}^{*}$ such that $\lambda_{m_{1}, k_{1} - 1}(R_{\text{out}}^{*}) = \lambda_{m_{2}, k_{2} - 1}(R_{\text{out}}^{*})$ as a Type II resonance.
\end{theorem}
\medskip\textbf{Swift-Hohenberg on a disk.}
On a disk, the eigenvalue problem of the linearization around the trivial solution $u = 0$ is
\begin{equation*}
    -(\Delta + 1)^{2}u + \mu_{2}u = \lambda u, \quad x \in \Omega_{\mu_{1}} := \{x: |x| < R_{\text{out}} = \mu_{1}\}, \qquad u = \Delta u = 0, \quad x\in\partial\Omega_{\mu_{1}}.
\end{equation*}
Since the eigenvalues of $-\Delta_{D}$ on a disk with radius $R_{\text{out}}$ are $\xi_{m, k-1} = \frac{j_{m, k}^{2}}{R_{\text{out}}^{2}}$, by Proposition~\ref{Decomposition}, we obtain that $\lambda_{m_{1}, k_{1} - 1} = \lambda_{m_{2}, k_{2} - 1}$ for $(m_{1}, k_{1}) \neq (m_{2}, k_{2})$ if and only if
\begin{equation*}
    \mu_{2} - \bigg(\frac{j_{m_{1}, k_{1}}^{2}}{(R_{\text{out}}^{*})^{2}} - 1\bigg)^{2} = \mu_{2} - \bigg(\frac{j_{m_{2}, k_{2}}^{2}}{(R_{\text{out}}^{*})^{2}} - 1\bigg)^{2},\qquad  \text{ or, equivalently, }\qquad 
R_{\text{out}}^{*} = \sqrt{\frac{j_{m_{1}, k_{1}}^{2} + j_{m_{2}, k_{2}}^{2}}{2}},
\end{equation*}
where we used that $(m_{1}, k_{1}) \neq (m_{2}, k_{2}) $ implies $j_{m_{1}, k_{1}} \neq j_{m_{2}, k_{2}}$ by Bourget's theorem; see~\cite[$\mathsection 15.28$]{Watson1944}. Note that this further implies that Type I resonances are impossible, since for any $R_{\text{out}}$,
\begin{equation*}
    \xi_{m_{1}, k_{1}-1} = \frac{j_{m_{1}, k_{1}}^{2}}{R_{\text{out}}^{2}} \neq \frac{j_{m_{2}, k_{2}}^{2}}{R_{\text{out}}^{2}} = \xi_{m_{2}, k_{2}-1},
\end{equation*}
a fact that also explains why eigenvalue resonances are impossible for Allen-Cahn on a disk. For  Type II resonances, when $j_{m_{1}, k_{1}} > j_{m_{2}, k_{2}}$, $\lambda_{m_{1}, k_{1}-1}$ is on the $+$ branch and $\lambda_{m_{2}, k_{2}-1}$ is on the $-$ branch since $\xi_{m_{1}, k_{1}-1}(R_{\text{out}}^{*}) > 1$ and $\xi_{m_{2}, k_{2}-1}(R_{\text{out}}^{*}) < 1$, and vice versa.\\
We have the following result that further specifies  when  resonant eigenvalues are maximal in the spectrum.
\begin{proposition}[Resonant eigenvalues at the top of the spectrum]\label{Most Unstable Resonance, SH}
    When $\lambda_{m_{1}, k_{1}-1}(R_{\text{out}}^{*}) = \lambda_{m_{2}, k_{2}-1}(R_{\text{out}}^{*})$ at $R_{\text{out}}^{*} = \sqrt{\frac{j_{m_{1}, k_{1}}^{2} + j_{m_{2}, k_{2}}^{2}}{2}}$, they are at the top of the spectrum if and only if there does not exist any $j_{m, k} \in (\min\{j_{m_{1}, k_{1}}, j_{m_{2}, k_{2}}\}, \max\{j_{m_{1}, k_{1}}, j_{m_{2}, k_{2}}\})$.
\end{proposition}
{We prove the proposition in \S\ref{s:5.9}.}
\subsection{Nonlinear Analysis}\label{s:3.2}
Under the same Hypothesis~\ref{h:nlac} as in \S\ref{s:2.2}, pulling back the equation onto a normalized domain $\hat{\Omega} = (0, 1) \times S^{1}$ gives
\begin{equation*}
    F(u, \gamma, \mu_{2}) := \mathcal{L}(\gamma, \mu_{2})u - u^{3} = 0, \qquad \mathcal{L}(\gamma, \mu_{2}) := -(\frac{1}{\gamma^{2}}\partial_{\sigma\sigma} + \frac{1}{\gamma}\frac{1}{\gamma \cdot \sigma + R_{\text{in}}}\partial_{\sigma} + \frac{1}{(\gamma \cdot \sigma + R_{\text{in}})^{2}}\partial_{\varphi\varphi} + 1)^{2} + \mu_{2}.
\end{equation*}
Suppose we find $\lambda_{m_{1}, k_{1}-1} = \lambda_{m_{2}, k_{2}-1}$ at $\gamma^{*} = \mu_{1}^{*} - R_{\text{in}}$, such that
\begin{equation*}
    \mathcal{L}(\gamma^{*}, \mu_{2}^{*})u = 0 \Rightarrow \ker(\mathcal{L}(\gamma^{*}, \mu_{2}^{*})) = \{u_{1}(\sigma)e^{im_{1}\varphi}, u_{2}(\sigma)e^{im_{2}\varphi}, c.c.\},
\end{equation*}
where we used Hypothesis~\ref{h:nlac}(i), and the elements in the kernel are normalized.
Letting $\gamma = \gamma^{*} + \delta_{1}$, $\mu_{2} = \mu_{2}^{*} + \delta_{2}$, and writing the solution as
\begin{equation*}
    u = A_{1}u_{1}(\sigma)e^{im_{1}\varphi} + A_{2}u_{2}(\sigma)e^{im_{2}\varphi} + \overline{A_{1}}u_{1}(\sigma)e^{-im_{1}\varphi} + \overline{A_{2}}u_{2}(\sigma)e^{-im_{2}\varphi} + \mathrm{h.o.t.},
\end{equation*}
we arrive at similar equations at cubic order~\eqref{Cubic Amp Equations, m_2 nonzero} as in \S\ref{s:2.2} when $m_{2} \neq 0$,
\begin{equation}\label{Cubic Amp Equations, SH, m_2 nonzero}
    \begin{cases}
        0 = A_{1}(\delta_{2} + \nu_{1}\delta_{1} - 3\alpha_{40}|A_{1}|^{2} - 6\alpha_{22}|A_{2}|^{2})\\
        0 = A_{2}(\delta_{2} + \nu_{2}\delta_{1} - 3\alpha_{04}|A_{2}|^{2} - 6\alpha_{22}|A_{1}|^{2})
    \end{cases},
\end{equation}
and, when $m_{2} = 0$ and thus $A_{2}$ is  real,
\begin{equation*}
    \begin{cases}
        0 = A_{1}(\delta_{2} + \nu_{1}\delta_{1} - 3\alpha_{40}|A_{1}|^{2} - 3\alpha_{22}|A_{2}|^{2})\\
        0 = A_{2}(\delta_{2} + \nu_{2}\delta_{1} - \alpha_{04}|A_{2}|^{2} - 6\alpha_{22}|A_{1}|^{2})
    \end{cases},
\end{equation*}
with
\begin{equation*}
    \alpha_{ij} = 2\pi\gamma^{*}\int_{\sigma}u_{1}(\sigma)^{i}u_{2}(\sigma)^{j}(R_{\text{in}} + \gamma^{*}\sigma)\, d\sigma.
\end{equation*}
Using the relationship $\lambda_{m, k} = \mu_{2} - (1-\xi_{m, k})^{2}$, we readily calculate, with $\tilde{u}_{j}(R_{\text{in}} + \gamma^{*}\sigma) := u_{j}(\sigma)$,
\begin{equation*}
    \nu_{j} = \frac{\partial\lambda_{m_{j}, k_{j}}}{\partial \mu_{1}} = \frac{\partial \lambda_{m_{j}, k_{j}}}{\partial \xi_{m_{j}, k_{j}}}\frac{\partial \xi_{m_{j}, k_{j}}}{\partial \mu_{1}} = -2(\xi_{m_{j}, k_{j}} - 1) \cdot (-2\pi\mu_{1}^{*}\tilde{u}_{j}'(\mu_{1}^{*})^{2}) = -4\pi \mu_{1}^{*}(1- \xi_{m_{j}, k_{j}})\tilde{u}_{j}'(\mu_{1}^{*})^{2}.
\end{equation*}
We also provide a calculation of $\nu_{j}$ through the Hadamard variational formula in~\S\ref{s:7.4}. Note that for Type I resonances, $\text{sign}(\nu_{1}) = \text{sign}(\nu_{2})$, while for Type II resonances, $\text{sign}(\nu_{1}) = -\text{sign}(\nu_{2})$.\\
The existence results for mixed-mode and pure-mode solutions are exactly the same as in Proposition~\ref{Cubic Existence} and Theorem~\ref{Full Existence} in \S\ref{s:2.2}. It is worth noting  that if $\delta_{2} = 0$, then, for Type II resonances, there does not exist any $\delta_{1}$ such that a mixed mode equilibrium exists for the cubic amplitude equations, since $(\delta_{1}, 0) \notin \mathcal{C}_{12}$ for all $\delta_{1} \in \mathbb{R}$ when $\text{sign}(\nu_{1}) \neq \text{sign}(\nu_{2})$.
\section{Numerical continuation and the global fate of mixed-mode equilibria}\label{s:4}
We present results on numerical continuation that illustrate the fate of solutions as we continue to large outer radii or strong driving. Code is available at \url{https://github.com/roylam1997/Resonances-to-Defects}.

\subsection{Numerical continuation setup}\label{s:4.1}
We solve the Allen-Cahn and Swift-Hohenberg equations on the rescaled domain with Dirichlet boundary conditions using a bordered formulation. 

\medskip\textbf{Bordered formulation with phase condition.}
We add a phase condition that fixes the angular rotation and compensate for the constraint by allowing for a steady rigid rotation at frequency $\omega$ of the solution, which is easily seen to vanish theoretically and does vanish numerically. This gives the system
\begin{align*}
    0& =  U_{\sigma\sigma} + \frac{1}{\sigma + \frac{R_{\text{in}}}{\gamma}}U_{\sigma} + \frac{1}{(\sigma + \frac{R_{\text{in}}}{\gamma})^{2}}U_{\phi\phi} + \mu_{2}\gamma^{2}U - \gamma^{2}U^{3} + \omega \gamma^{2} U_{\phi} = 0, \quad \sigma\in(0,1), \phi\in \R/(2\pi\Z),\\
    0&=U, \quad \sigma\in\{0,1\},\\
    0 & = \int_{\sigma = 0}^{1}\int_{\phi = 0}^{2\pi}(U - U_{\text{ref}})\partial_{\phi}U_{\text{ref}}\, \gamma(\gamma \sigma + R_{\text{in}})\, d\phi\, d\sigma.
\end{align*}
%
%
%
%
Thus, continuing in the radius $\mu_{1}$ now is accomplished by continuing in  $\gamma$.
For continuation in the parameter direction $(d_{1}, d_{2})$, we have $(\mu_{1}, \mu_{2}) = (\mu_{1}^{*}, \mu_{2}^{*}) + c(d_{1}, d_{2})$, and thus $c = \frac{\gamma - (\mu_{1}^{*} - R_{\text{in}})}{d_{1}}$, so that  we can regard $\mu_{2}$ as a function of $\gamma$,
\begin{equation*}
    \mu_{2}(\gamma) = \mu_{2}^{*} + \frac{d_{2}}{d_{1}}(\gamma - (\mu_{1}^{*} - R_{\text{in}})).
\end{equation*}
When $d_{1} = 0$, which corresponds to continuation in $\mu_{2}$ only, $\gamma$ is held fixed and $\mu_{2}$ itself is used as the continuation parameter. The setup for continuation in the Swift-Hohenberg equation is equivalent, replacing simply the principal differential operator.

\medskip\textbf{Discretization.} For the Allen-Cahn equation, we discretize radially in $\sigma$ by Chebyshev collocation and angularly in $\varphi$ by Fourier modes on a uniform angular grid. The nonlinear terms are evaluated pointwise on the radial-angular grid, while angular derivatives are handled spectrally through FFTs and radial derivatives through Chebyshev differentiation matrices. {We keep spatial resolution fixed at 101 radial modes and 270 angular modes.
}


For the Swift-Hohenberg equation on a disk, we use Fourier modes in the angular variable and, for each angular mode $m$, a truncated basis of radial Dirichlet Bessel eigenfunctions. These functions are sampled on a fixed radial grid in $\sigma$ and a uniform angular grid. The nonlinear terms are evaluated pointwise on the radial-angular grid, and the resulting residual is projected onto the retained radial spaces by discrete least squares. The grid remains fixed throughout each continuation run, while the number of retained radial basis functions may increase adaptively. We assess the unresolved radial leakage by measuring the maximum interior-grid magnitude of the residual component discarded by this projection. When this quantity exceeds the prescribed threshold, we enrich selected radial spaces and repeat the continuation step. We use 121 radial collocation points and 320 angular grid points, except for the faceting experiments, which use 161 radial collocation points and 360 angular points. We include details on the implementation in this case in~\S\ref{s:A.5}.

\medskip\textbf{Secant continuation implementation.}
We follow solution branches using secant-based pseudo-arclength continuation. At each continuation step, the  Newton iteration is based on GMRES to solve the linearized bordered system. We terminate continuation when Newton iterations fail or, in case of the Swift-Hohenberg equation, residual leakage exceeds a threshold.

\subsection{Allen-Cahn: Numerical results}
We show the global bifurcation diagram, $\|u\|_\infty$ versus the continuation parameter, and representative snapshots for the $({3, 0})$--$({0, 1})$, $({4, 0})$--$({0, 1})$, and $({5, 0})$--$({0, 1})$ mixed-mode branches. All three branches appear to converge towards $k$-end solutions as the outer radius tends to infinity. {We numerically identified the resonance at the origin proven to exist in Theorem~\ref{Existence of Resonances AC} for fixed $R_\mathrm{in}$, varying $\mu_1$ and $\mu_2$. Using the eigenfunctions, we then computed the reduced coefficients $\alpha_{ij}$ in~\eqref{Cubic Amp Equations, m_2 zero}, which gives the expansion for the mixed-mode branch in Theorem~\ref{Full Existence}. Using this expansion as an initial guess for our Newton continuation, we then continued in the direction specified in Table~\ref{tab:AC K End Branches}, where the initial direction lies in $\mathcal{C}_{12}$ as in Remark~\ref{Existence Cones}.}
\begin{figure}[H]
    \centering\includegraphics[width=\textwidth,height=4.5cm]{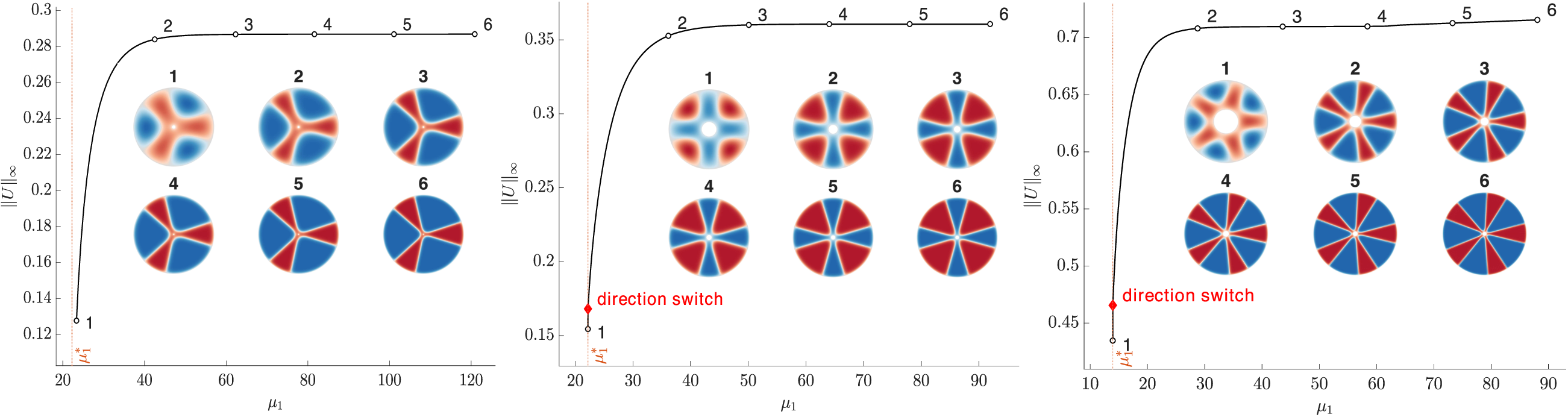}
    \caption{Global continuation to large domains of resonant branches in the Allen-Cahn equation. Left: branch originating from a $(3, 0)$--$(0, 1)$ resonance. Center: branch from the $(4, 0)$--$(0, 1)$ resonance. Right: branch from the $(5, 0)$--$(0, 1)$ resonance; see Table~\ref{tab:AC K End Branches} for parameter details.}
    \label{K End Continuation}
\end{figure}

\begin{table}[ht]
    \centering
    \begin{tabularx}{\textwidth}{c c c c X}
        \hline
        Branch
        & $R_{\mathrm{in}}$
        & Critical Param. $(\mu_{1}^{*}, \mu_{2}^{*})$
        & Initial direction
        & Switched direction to $(1, 0)$?\\
        \hline
        $({3,0})$--$({0,1})$
        & $1.0$
        & $(22.246, 0.08225)$
        & $(1, 0)$
        & No switch needed.\\
        $({4, 0})$--$({0, 1})$
        & $4.0$
        & $(22.187, 0.117)$
        & $(1,1)$
        & Yes, at $(\mu_{1},\mu_{2})=(22.200, 0.130)$.\\
        $({5, 0})$--$({0, 1})$
        & $4.0$
        & $(13.893, 0.399)$
        & $(1, 2)$
        & Yes, at $(\mu_{1},\mu_{2})=(13.945, 0.504)$.\\
        \hline
    \end{tabularx}
    \caption{Continuation parameters for resonant branches shown in Figure~\ref{K End Continuation}.}
    \label{tab:AC K End Branches}
\end{table}

First, note that the isotropy subgroups for the three branches are $\langle \kappa, T_{2\pi/3} \rangle$, $\langle \kappa, T_{2\pi/4} \rangle$, and $\langle \kappa, T_{2\pi/5} \rangle$, respectively, as described in \S\ref{s:2.2}. Interestingly, as we continue to larger $\mu_{1}$, the phase boundaries straighten, and the angle between the $x$-axis and the first nodal line counterclockwise at radius $\frac{1}{2}(R_{\text{in}} + \mu_{1})$ appears to approach a fixed value. The solution then appears to converge locally uniformly to a $k$-end solution with straight interfaces far away from the inner radius and more complex effects of curvature and interaction between interfaces near the inner radius; see~\cite{Pacard2003, delPino2013} for constructions of such ``$k$-end'' solutions in the plane $x\in\R^2$. 

\subsection{Swift-Hohenberg: Numerical results}\label{s:4.2}
We show how branches from local resonances continue to defect patterns for large parameter values in the Swift-Hohenberg equation. Our examples include the basic point defects, concave and convex disclinations, as well as target patterns with disclinations. Throughout we show solutions branches with $\|u\|_{L^2}$ plotted versus the continuation parameter. 

In addition, all resonant eigenvalue pairs for Swift-Hohenberg on a disk shown above, with the exception of  our very last example, the $(4,0)$--$(0,1)$ resonance, are at the top of the spectrum, Type-II resonances as described in~\eqref{Type II Resonance}.

\medskip\textbf{Concave disclinations.}
We continued solutions from the $({6, 0})$--$({3, 1})$ and the $({3, 0})$--$({0, 1})$ mixed-mode branches in the outer radius after an initial continuation towards larger amplitude. Both branches, while undergoing small switchback saddle-node bifurcations, appear to approach concave disclinations in large domains. 
\begin{figure}[H]
    \centering\includegraphics[width=13cm,height=11cm]{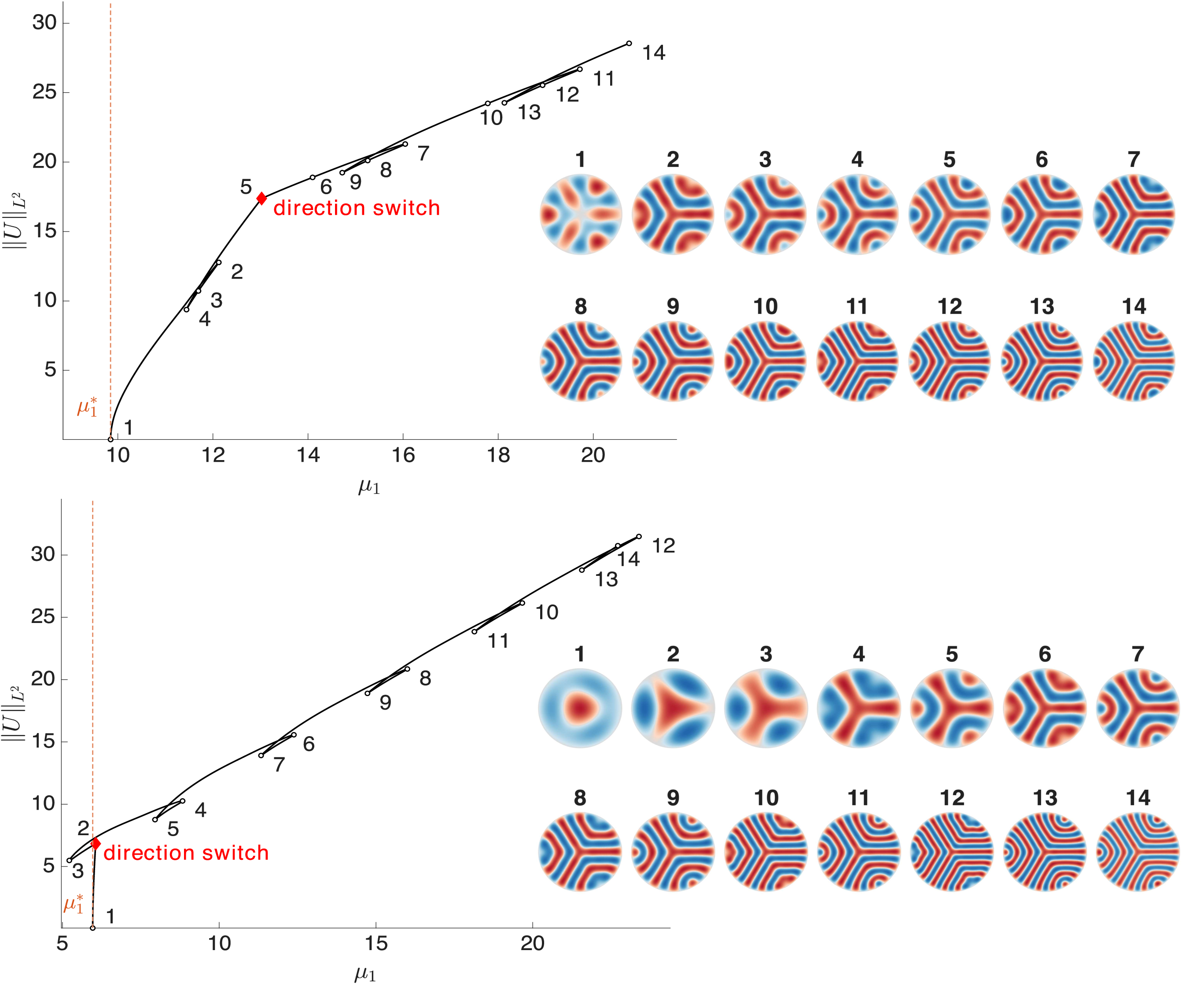}
    \caption{Global continuation to large domains of resonant branches in the Swift-Hohenberg equation. Top: branch originating from the $(6, 0)$--$(3, 1)$ resonance. Bottom: branch originating from the  $(3, 0)$-$(0, 1)$ resonance; see Table~\ref{tab:SH Concave Disclination Branches} for details on parameters.}
    \label{Concave Disclination Continuation}
\end{figure}
\begin{table}[ht]
    \centering
    \begin{tabularx}{\textwidth}{c c c c X}
        \hline
        Branch
        & Critical Parameters
        & Initial direction
        & Switched direction at:\\
        \hline
        $({6, 0})$--$({3, 1})$
        & $(\mu_{1}^{*}, \mu_{2}^{*}) = (9.849, 3.160 \times 10^{-4})$
        & $(1, 0.314)$
        & $(\mu_{1},\mu_{2})=(13.026, 0.998)$.\\
        $({3, 0})$--$({0, 1})$
        & $(\mu_{1}^{*}, \mu_{2}^{*}) = (5.966, 2.068 \times 10^{-2})$
        & $(1, 10)$
        & $(\mu_{1},\mu_{2})=(6.060, 0.965)$.\\
        \hline
    \end{tabularx}
    \caption{Continuation parameters for the concave disclination branches shown in Figure~\ref{Concave Disclination Continuation}.}
    \label{tab:SH Concave Disclination Branches}
\end{table}

In both cases, we see branches approach a concave disclination at the center of the disk for large domains. The switchbacks along the branch coincide with adding new ripples at the boundary of the domain. This behavior, reminiscent of snaking, is predicted in simple scenarios in~\cite[\S2.6]{morrisseyscheel}. The isotropy subgroups for both branches are $\langle \kappa, T_{2\pi/3} \rangle$.

\medskip\textbf{Convex disclinations.} Continuing solution branches from $({6, 0})$--$(1, 2)$ and $(7, 0)$--$({4, 1})$ mixed-mode branches towards large domain sizes, we see that in both cases branches approach convex disclinations. 
\begin{figure}[H]
    \centering\includegraphics[width=13cm,height=11cm]{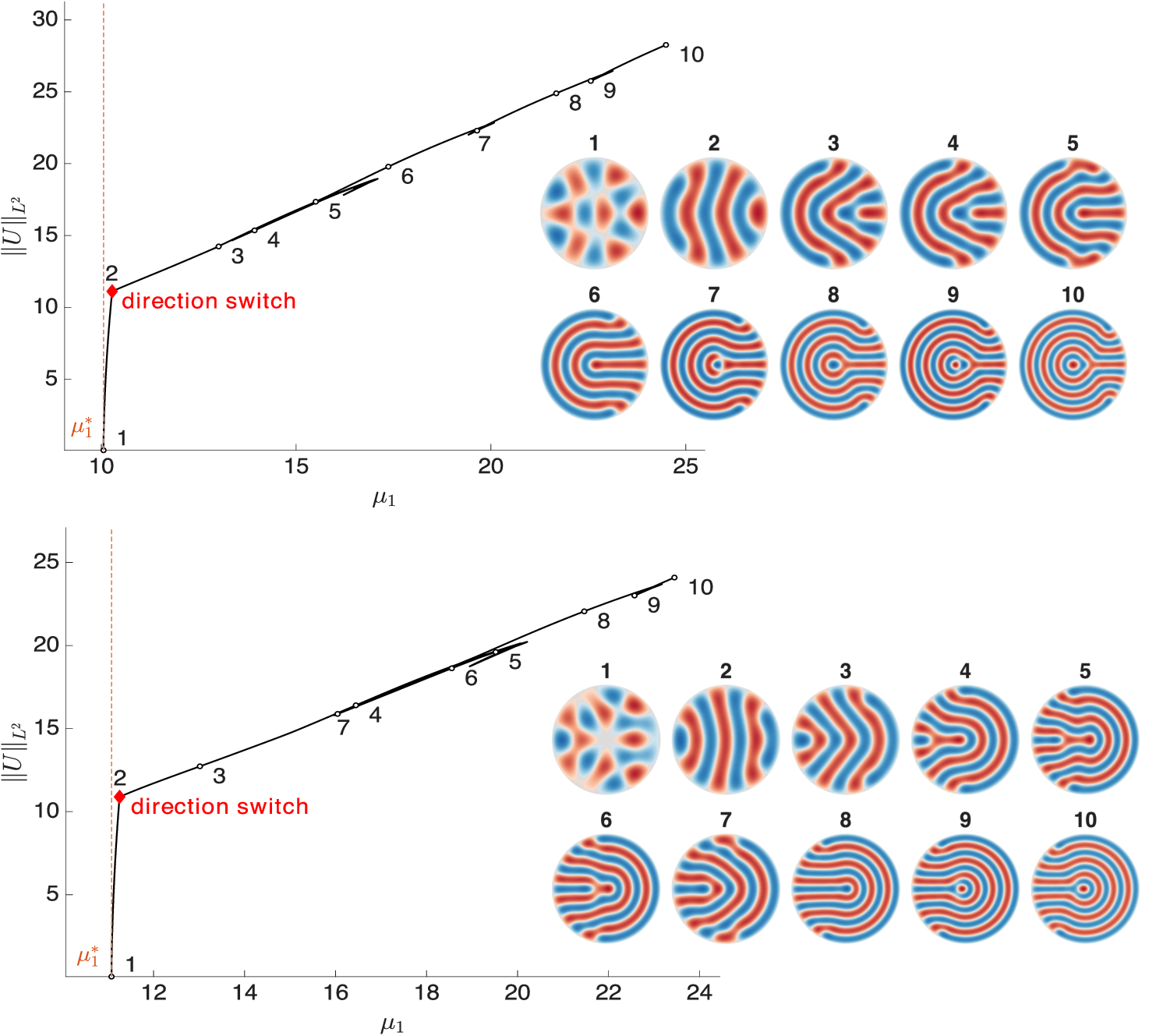}
    \caption{Global continuation to large domains of resonant branches in the Swift-Hohenberg equation. Top: Branch originating from the  $(6, 0)$--$(1, 2)$ resonance. Bottom: Branch originating from the  $(7, 0)$--$(4, 1)$ resonance; see Table~\ref{tab:SH Convex Disclination Branches} for parameter details.}
    \label{Convex Disclination Continuation}
\end{figure}
\begin{table}[ht]
    \centering
    \begin{tabularx}{\textwidth}{c c c c X}
        \hline
        Branch
        & Critical Parameters
        & Initial direction
        & Switched direction to $(1, 0)$ at:\\
        \hline
        $({6, 0})$--$({1, 2})$
        & $(\mu_{1}^{*}, \mu_{2}^{*}) = (10.055, 5.571 \times 10^{-4})$
        & $(1, 3)$
        & $(\mu_{1},\mu_{2})=(10.277, 0.664)$.\\

        $({7, 0})$--$(4, 1)$
        & $(\mu_{1}^{*}, \mu_{2}^{*}) = (11.076, 3.825 \times 10^{-6})$
        & $(1, 3)$
        & $(\mu_{1},\mu_{2})=(11.253, 0.534)$.\\
        \hline
    \end{tabularx}
    \caption{Continuation parameters for the convex disclination branches in Figure~\ref{Convex Disclination Continuation}.}
    \label{tab:SH Convex Disclination Branches}
\end{table}

Similar to the previous case where convergence to concave disclinations was observed, we observe switchback folds before approaching  a convex disclination configuaration (around snapshot 6 for the $({6, 0})$--$({1, 2})$ branch, around snapshot 8 for the $({7, 0})$--$({4, 1})$ branch). After a convex disclination pattern is formed, a nucleation process takes place at the center rather than at the boundary. As a result, a target-like pattern with a disclination at one of its edges emerges. The isotropy subgroups for both branches are spanned by the vertical reflection, only $\langle \kappa \rangle$.

\medskip\textbf{Disclination and target pattern.}
Next, we show solution branches emanating from the $({4, 0})$--$({2, 1})$ mixed-mode branch. For large domain sizes, solutions form a target pattern with two disclinations near the edge of the disk.
\begin{figure}[H]
    \centering\includegraphics[width=12.5cm,height=5.5cm]{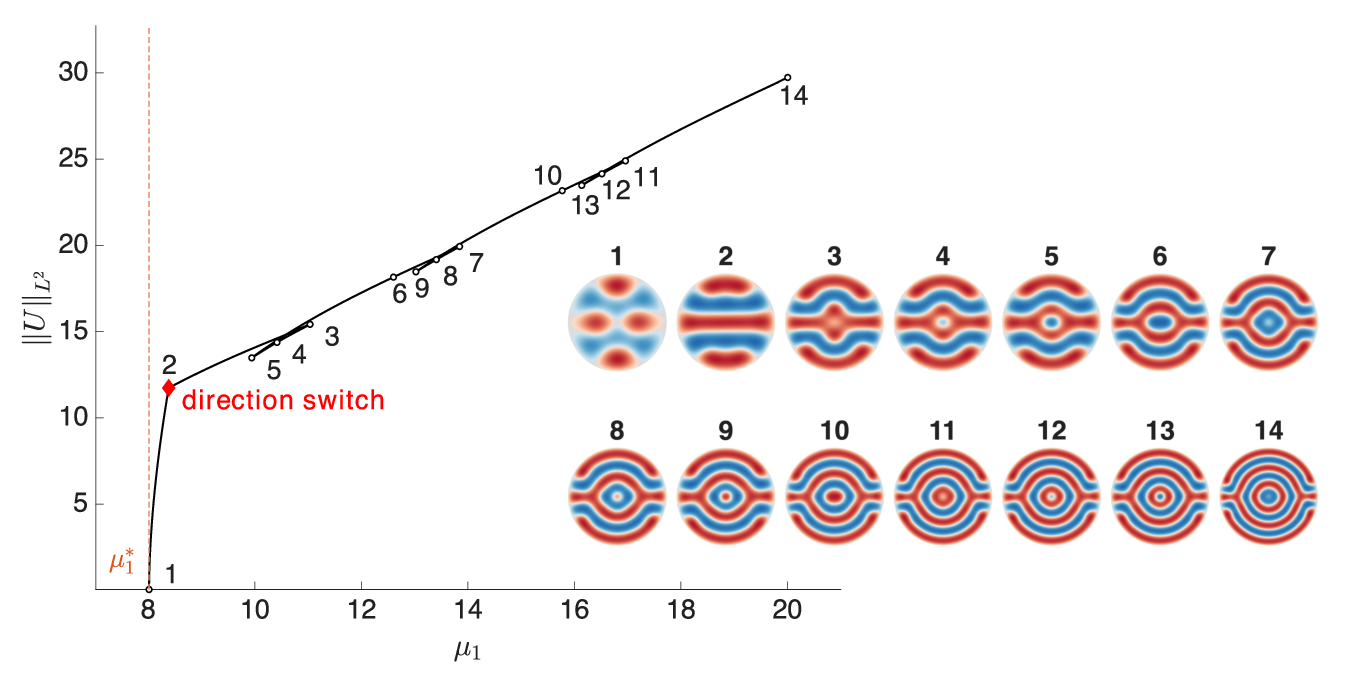}
    \caption{Global continuation to large domains of resonant branches in the Swift-Hohenberg equation in the case of the mixed-mode branch at the $(4, 0)$--$(2, 1)$ resonance. Shown is the branch which nucleates additional oscillations near the center in repeated switchbacks, evolving towards a target pattern with disclinations near the outer edge; see text for details on parameters.}
    \label{Dislocation Continuation}
\end{figure}

We continue from  $(\mu_{1}^{*}, \mu_{2}^{*}) = (8.014, 0.01607 )$  first in the direction $(d_{1}, d_{2}) = (1, 3) \in \mathcal{C}_{12}$. We switch at $(\mu_{1}, \mu_{2}) = (8.382, 1.116)$ (snapshot 2), to $(d_{1}, d_{2}) = (1, 0)$. The continuation goes through many folds, throughout which a nucleation process happens at the center: new stripes continuously form (snapshots 3, 7, and 11) and create a target-like pattern at the center with a disclination at its left and right edges. The isotropy subgroup for the branch is generated by $\langle \kappa, T_{2\pi/2} \rangle$.\\

\medskip\textbf{Faceting.} Our last examples demonstrate the fate of branches at large driving parameter. We show mixed-mode solution branches emanating from the $(3,0)$--$(0, 1)$ and from  the $(4, 0)$--$(0, 1)$ resonance. Branches develop sharp interface forming almost regular polygonal shapes with slightly bent edges.
\begin{figure}[H]
    \centering\includegraphics[width=12.2cm,height=9.7cm]{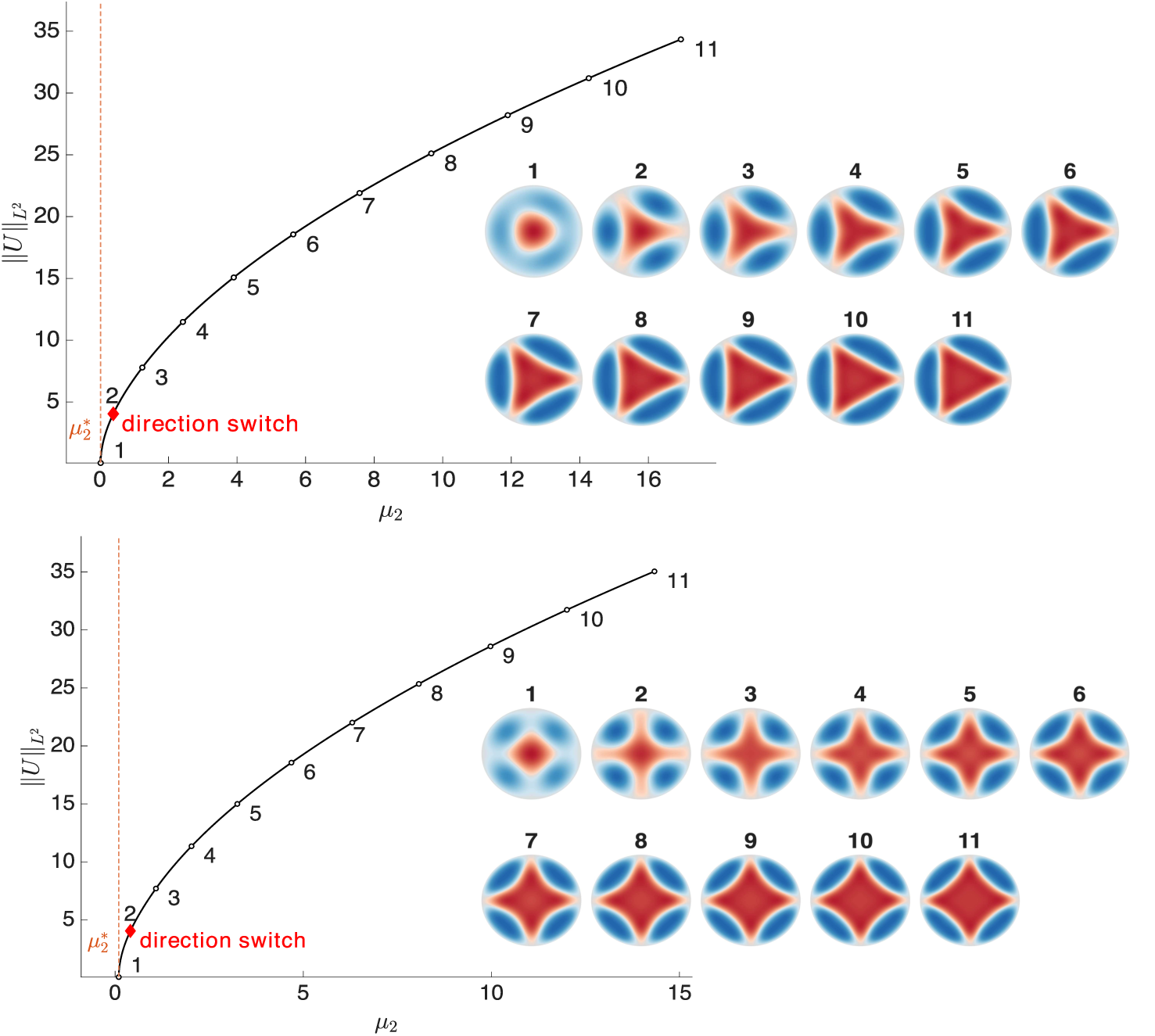}
    \caption{Global continuation to large driving force of resonant branches in the Swift-Hohenberg equation. Top: mixed-mode branch from the $({3, 0})$--$({0, 1})$ resonance. Bottom: mixed-mode branch from the $({4, 0})$--$({0, 1})$ resonance; see Table~\ref{tab:SH Faceting Branches} for details on parameters.}
    \label{Faceting Continuation}
\end{figure}
\begin{table}[ht]
    \centering
    \begin{tabularx}{\textwidth}{c c c c X}
        \hline
        Branch
        & Critical Parameters
        & Initial direction
        & Switched direction to $(0, 1)$ at:\\
        \hline
        $({3, 0})$--$({0, 1})$
        & $(\mu_{1}^{*}, \mu_{2}^{*}) = (5.966, 2.068 \times 10^{-2})$
        & $(1, 10)$
        & $(\mu_{1},\mu_{2})=(6.003, 0.390)$.\\

        $(4, 0)$--$({0, 1})$
        & $(\mu_{1}^{*}, \mu_{2}^{*}) = (6.635, 9.480 \times 10^{-2})$
        & $(1, 10)$
        & $(\mu_{1},\mu_{2})=(6.666, 0.405)$.\\
        \hline
    \end{tabularx}
    \caption{Continuation parameters for the faceting branches.}
    \label{tab:SH Faceting Branches}
\end{table}
In the case of $ ({3, 0})$--$({0, 1})$, we observe that as we switch to the pure driving force direction at snapshot 2 and continue to larger $\mu_{2}$, the pattern slowly develops a triangle shape. In the case of $({4, 0})$--$({0, 1})$, as we switch directions at snapshot 2 and continue to larger $\mu_{2}$, the pattern slowly develops a square shape with slightly bent edges. The isotropy subgroup for the  branches is generated by $\langle \kappa, T_{2\pi/3} \rangle$ and $\langle \kappa, T_{2\pi/4} \rangle$, respectively.\\

For all these results, one can clearly choose different initial directions $(d_{1}, d_{2}) \in \mathcal{C}_{12}$ and switch the continuation direction at different values of $\mu_1$. We saw mostly similar resulting bifurcation diagrams and patterns for different choices of initial direction or switching point. It would nevertheless be interesting to quantify the effect of those choices.

\section{Proofs of spectral properties in the Allen-Cahn case}\label{s:5}
\subsection{Proof of Theorem~\ref{Existence of Resonances AC}}\label{s:5.1}
Before proving the theorem, we state a few key lemmas. The lemmas appear to be known (see, for example,~\cite[Thm 6.1]{Abatangelo2021},~\cite[p374]{Abramowitz1964}, and~\cite{Kong1996}). We give alternate proofs in the appendix, \S\ref{s:A.2} and \S\ref{s:A.3}, to keep this exposition self-contained.
\begin{lemma}\label{Theorem 2.2, large asymptotics}
    \begin{equation*}
        \lim_{\rho \rightarrow \infty}\rho S_{m, k}(\rho) = j_{m, k}.
    \end{equation*}
    As a consequence, if $j_{m_{2}, k_{2}} < j_{m_{1}, k_{1}}$, there exists some $\rho \in (1, \infty)$ such that $G_{m_{1}, m_{2}}^{k_{1}, k_{2}}(\rho) < 0$.
\end{lemma}
\begin{lemma}\label{Theorem 2.2, small asymptotics}
    As $\rho \rightarrow 1^{+}$,
    \begin{equation*}
        S_{m, k}(\rho) = \frac{k\pi}{\rho - 1} + O(\rho - 1).
    \end{equation*}
\end{lemma}
The following lemma is an immediate consequence of the fact that the annulus with outer radius as a parameter is a continuous deformation in the sense of \cite[\S7]{Courant1989} of the annulus with fixed outer radius so that eigenvalues are continuous.
\begin{lemma}\label{Theorem 2.2, continuity}
    $\lambda_{m, k-1}$ is a continuous function in $R_{\text{out}}$. As a consequence, $S_{m, k}(\rho) = \sqrt{\mu_{2} - \lambda_{m, k-1}(\rho)}R_{\text{in}}$ is continuous in $\rho$.
\end{lemma}

\begin{Proof}[ of Theorem~\ref{Existence of Resonances AC}.]
By Lemma~\ref{Theorem 2.2, continuity}, $G_{m_{1}, m_{2}}^{k_{1}, k_{2}}(\rho)$ is continuous in $\rho$. Then, since $G_{m_{1}, m_{2}}^{k_{1}, k_{2}}(\rho) = \frac{(k_{2} - k_{1})\pi}{\rho - 1} + O(\rho - 1) > 0$ as $\rho\to 1^+$ by Lemma~\ref{Theorem 2.2, small asymptotics}, and
    since there exists some $\rho \in (1, \infty)$ such that $G_{m_{1}, m_{2}}^{k_{1}, k_{2}}(\rho) < 0$ if $j_{m_{2}, k_{2}} < j_{m_{1}, k_{1}}$ by Lemma~\ref{Theorem 2.2, large asymptotics}, we can conclude
the existence of resonances from the intermediate value theorem.

To show transverse crossing at resonance, recall from~\cite{Filonov2026} the Bessel modulus function $M_{m}$ and the continuous phase function $\theta_{m}$, where
\begin{equation*}
    J_{m}(x) + iY_{m}(x) = M_{m}(x)e^{i\theta_{m}(x)}, \qquad M_{m}(x) > 0, \qquad \lim_{x \rightarrow 0^{+}}\theta_{m}(x) = -\frac{\pi}{2}.
\end{equation*}
Suppose  without loss of generality that $m_{1} > m_{2}$. Using the phase function $\theta_{m}$ and denoting $\omega_{m, k} = \sqrt{\mu_{2} - \lambda_{m, k-1}}$, we rewrite~\eqref{Wronskian} as
\begin{equation*}
    \theta_{m}(\omega_{m, k} R_{\text{out}}) - \theta_{m}(\omega_{m, k}R_{\text{in}}) = k\pi. 
\end{equation*}
Differentiating with respect to $R_{\text{out}}$, we obtain
\begin{equation*}
    \theta_{m}'(\omega_{m, k} R_{\text{out}}) \cdot (\omega_{m, k} + \frac{d\omega_{m, k}}{dR_{\text{out}}}R_{\text{out}}) - \theta_{m}'(\omega_{m, k} R_{\text{in}}) \cdot \frac{d\omega_{m, k}}{dR_{\text{out}}}R_{\text{in}} = 0,
\end{equation*}
so that
\begin{equation*}
    \frac{d\omega_{m, k}}{dR_{\text{out}}} = \frac{-\omega_{m, k}\theta_{m}'(\omega_{m, k}R_{\text{out}})}{\theta_{m}'(\omega_{m, k}R_{\text{out}})R_{\text{out}} - \theta_{m}'(\omega_{m, k}R_{\text{in}})R_{\text{in}}}.
\end{equation*}
By~\cite[10.18.8]{NIST:DLMF}, $\theta_{m}'(x) = \frac{2}{\pi x M_{m}(x)^{2}}$, so
\begin{equation}\label{speed of crossing}
    \frac{d\omega_{m, k}^{2}}{dR_{\text{out}}} = 2\omega_{m, k} \cdot \frac{d\omega_{m, k}}{dR_{\text{out}}} = \frac{-2\omega_{m, k}^{2}}{R_{\text{out}} - \frac{\theta_{m}'(\omega_{m, k}R_{\text{in}})}{\theta_{m}'(\omega_{m, k}R_{\text{out}})}R_{\text{in}}} = \frac{-2\omega_{m, k}^{2}}{R_{\text{out}}(1 - \frac{M_{m}(\omega_{m, k}R_{\text{out}})^{2}}{M_{m}(\omega_{m, k}R_{\text{in}})^{2}})}.
\end{equation}
Next, we show that for any fixed $0 < x < y$, the function $m \mapsto \frac{M_{m}(y)^{2}}{M_{m}(x)^{2}}$ is strictly decreasing on $[0, \infty)$.
By Nicholson's formula~\cite{WeissteinNicholsonsFormula},
\begin{equation}\label{Nicholson's formula}
    M_{m}(z)^{2} = \frac{8}{\pi^{2}}\int_{0}^{\infty}K_{0}(2z\sinh(t))\cosh(2mt)\, dt,
\end{equation}
where $K_{0}$ is the modified Bessel function of the second kind of the zeroth order.
Let us define
\begin{equation*}
    H(t) := \frac{K_{0}(2y\sinh(t))}{K_{0}(2x\sinh(t))}, \qquad w_{m}(t) := K_{0}(2x\sinh(t))\cosh(2mt).
\end{equation*}
First, note that letting $q(z) := -\frac{zK_{0}'(z)}{K_{0}(z)} = \frac{zK_{1}(z)}{K_{0}(z)}$, we have
\begin{align*}
    q'(z) & = \frac{K_{1}(z)}{K_{0}(z)} + z\frac{K_{1}'(z)}{K_{0}(z)} - z\frac{K_{1}(z)K_{0}'(z)}{K_{0}(z)^{2}}\\
    & = \frac{K_{1}(z)}{K_{0}(z)} + z\frac{-K_{0}(z) - K_{1}(z)/z}{K_{0}(z)} + z\frac{K_{1}(z)^{2}}{K_{0}(z)^{2}}\\
    & = z\bigg[\frac{K_{1}(z)^{2}}{K_{0}(z)^{2}} - 1\bigg] = \frac{q(z)^{2} - z^{2}}{z}.
\end{align*}
Also, from the integral representation of $K_{m}(z)$ for $\text{Re}(z) > 0$,
\begin{equation*}
    K_{m}(z) = \int_{0}^{\infty}e^{-z\cosh(v)}\cosh(mv)\, dv,
\end{equation*}
we have $K_{0}(z) < K_{1}(z)$ for all real $z > 0$, so we see that $q(z) > z$ and $q'(z) > 0$ for all real $z > 0$.\\
Thus, for $c = y/x$, for all $z > 0$,
\begin{equation*}
    \frac{d}{dz}\log(\frac{K_{0}(cz)}{K_{0}(z)}) = \frac{K_{0}(z)}{K_{0}(cz)} \cdot \frac{cK_{0}'(cz)K_{0}(z) - K_{0}(cz)K_{0}'(z)}{K_{0}(z)^{2}} = \frac{q(z) - q(cz)}{z} < 0,
\end{equation*}
and taking $z = 2x\sinh(t)$ shows that $H(t)$ is strictly decreasing.
In addition, with $G(t) := \frac{w_{m_{1}}(t)}{w_{m_{2}}(t)}$, we claim that
\begin{equation}\label{integral inequality}
    \frac{\int_{0}^{\infty}H(t)G(t)w_{m_{2}}(t)\, dt}{\int_{0}^{\infty}G(t)w_{m_{2}}(t)\, dt} < \frac{\int_{0}^{\infty}H(t)w_{m_{2}}(t)\, dt}{\int_{0}^{\infty}w_{m_{2}}(t)\, dt},
\end{equation}
which is equivalent to showing, since all integrals are positive, that
\begin{equation*}
    D := \bigg(\int_{0}^{\infty}H(t)G(t)w_{m_{2}}(t)\, dt\bigg) \cdot \bigg(\int_{0}^{\infty}w_{m_{2}}(t)\, dt\bigg) - \bigg(\int_{0}^{\infty}H(t)w_{m_{2}}(t)\, dt\bigg) \cdot \bigg(\int_{0}^{\infty}G(t)w_{m_{2}}(t)\, dt\bigg) < 0.
\end{equation*}
We notice that we can rewrite the integral as
\begin{equation*}
    D = \frac{1}{2}\int_{0}^{\infty}\int_{0}^{\infty}[H(t) - H(s)][G(t) - G(s)]w_{m_{2}}(t)w_{m_{2}}(s)\, dt\, ds.
\end{equation*}
Now, whenever $t > s$, $H(t) - H(s) < 0$ and $G(t) - G(s) > 0$, where the earlier follows from the fact that $H$ is strictly decreasing, and the latter follows from
\begin{equation*}
    \frac{G'(t)}{G(t)} = \frac{d}{dt}\log G(t) = \frac{d}{dt}(\log\cosh(2m_{1}t) - \log\cosh(2m_{2}t)) = 2m_{1}\tanh(2m_{1}t) - 2m_{2}\tanh(2m_{2}t),
\end{equation*}
where the function $h(m) = 2m\tanh(2mt)$ is strictly increasing on $[0, \infty)$ for each fixed $t > 0$ since $h'(m) = 2\tanh(2mt) + \frac{4mt}{\cosh^{2}(2mt)} > 0$ for $m > 0$, so $G'(t) > 0$ for every $t > 0$.
Similarly, for every $t < s$, $H(t) - H(s) > 0$ and $G(t) - G(s) < 0$, which means that for every $t \neq s$, $[H(t) - H(s)][G(t) - G(s)] < 0$.
Since $w_{m_{2}}(t)w_{m_{2}}(s) > 0$ for every $t, s$ and $[H(t) - H(s)][G(t) - G(s)] < 0$ for every $t \neq s$, we have that $D < 0$, which is~\eqref{integral inequality}.
Then, recalling~\eqref{Nicholson's formula}, we notice that~\eqref{integral inequality} is exactly
\begin{equation}\label{Bessel modulus inequality}
    \frac{M_{m_{1}}(y)^{2}}{M_{m_{1}}(x)^{2}} < \frac{M_{m_{2}}(y)^{2}}{M_{m_{2}}(x)^{2}}, \qquad 0 < x < y.
\end{equation}
Now, at any $R_{\text{out}}^{*}$ where $\omega_{m_{1}, k_{1}}(R_{\text{out}}^{*}) = \omega_{m_{2}, k_{2}}(R_{\text{out}}^{*})$, since $K_{0}$ is strictly decreasing,~\eqref{Nicholson's formula} implies $M_{m}(z)^{2}$ is strictly decreasing, so combined with~\eqref{Bessel modulus inequality}, we see that
\begin{equation*}
    0 < \frac{M_{m_{1}}(\omega_{m_{1}, k_{1}}(R_{\text{out}}^{*})R_{\text{out}}^{*})^{2}}{M_{m_{1}}(\omega_{m_{1}, k_{1}}(R_{\text{out}}^{*})R_{\text{in}})^{2}} < \frac{M_{m_{2}}(\omega_{m_{2}, k_{2}}(R_{\text{out}}^{*})R_{\text{out}}^{*})^{2}}{M_{m_{2}}(\omega_{m_{2}, k_{2}}(R_{\text{out}}^{*})R_{\text{in}})^{2}} < 1.
\end{equation*}
Plugging this into~\eqref{speed of crossing}, we obtain
\begin{equation*}
    \frac{d\omega_{m_{2}, k_{2}}^{2}}{dR_{\text{out}}}(R_{\text{out}}^{*}) < \frac{d\omega_{m_{1}, k_{1}}^{2}}{dR_{\text{out}}}(R_{\text{out}}^{*}) < 0.
\end{equation*}
In other words, $\lambda_{m_{1}, k_{1}-1}'(R_{\text{out}}^{*}) < \lambda_{m_{2}, k_{2}-1}'(R_{\text{out}}^{*})$ for $m_{1} > m_{2}$.\\
Finally, to see uniqueness of $R_{\text{out}}^{*}$ for each pair, we define
\begin{equation*}
    F(R_{\text{out}}) := \lambda_{m_{2}, k_{2}-1}(R_{\text{out}}) - \lambda_{m_{1}, k_{1}-1}(R_{\text{out}}),
\end{equation*}
where by our proof above, for every $R_{\text{out}}^{*}$ at which $\lambda_{m_{1}, k_{1}-1}$ and $\lambda_{m_{2}, k_{2}-1}$ are resonant,
\begin{equation}\label{derivative of difference of resonant eigenvalues}
    F'(R_{\text{out}}^{*}) = \lambda_{m_{2}, k_{2}-1}'(R_{\text{out}}^{*}) - \lambda_{m_{1}, k_{1}-1}'(R_{\text{out}}^{*}) > 0.
\end{equation}
Arguing by contradiction, suppose that there exists two zeros $R_{2} > R_{1} > R_{\text{in}}$ of $F$.
Since $F'(R_{1}) > 0$ and $F'(R_{2}) > 0$, there exists $r_{1}, r_{2} \in (R_{1}, R_{2})$, $r_{1} < r_{2}$ sufficiently close to $R_{1}$ and $R_{2}$, respectively, such that $F(r_{1}) > 0$ and $F(r_{2}) < 0$.
By the intermediate value theorem, $F$ has a zero in $(r_{1}, r_{2})$, and let $r^{*} \in (r_{1}, r_{2})$ be its first zero after $r_{1}$.\\
Then, $F(r^{*}) = 0$, $F(R_{\text{out}}) > 0$ for $r_{1} \le R_{\text{out}} < r^{*}$, so
\begin{equation*}
    F'(r^{*}) = \lim_{h \downarrow 0}\frac{F(r^{*}) - F(r^{*} - h)}{h} \le 0,
\end{equation*}
which contradicts~\eqref{derivative of difference of resonant eigenvalues}. This concludes the proof of Theorem~\ref{Existence of Resonances AC}.
\end{Proof}
\subsection{Proof of Proposition~\ref{Criteria for Existence of Resonances AC}}\label{s:5.2}
\begin{lemma}\label{Proposition 3, Lemma 1}
    For any $m > \frac{1}{2}$,
    \begin{equation*}
        j_{m, 2} - j_{m, 1} < \frac{\pi}{\sqrt{1-\frac{m^{2} - 1/4}{j_{m, 1}^{2}}}}.
    \end{equation*}
\end{lemma}
\begin{Proof}
Consider the Bessel equation
\begin{equation}\label{Lemma 6.5 Bessel Equation}
    y''(x) + Q_{m}(x)y(x) = 0, \quad Q_{m}(x) = 1 - \frac{m^{2} - 1/4}{x^{2}}.
\end{equation}
For any $m > \frac{1}{2}$, we note that $Q_{m}$ is strictly increasing in $\forall x > 0$: $\frac{dQ_{m}}{dx} = \frac{2(m^{2}-\frac{1}{4})}{x^{3}} > 0$.
This means that $Q_{m}(x) > Q_{m}(j_{m, 1})$ for any $x > j_{m, 1}$.
Also, by~\cite[Thm 1.1]{Palmai2011}, we have that $m < j_{m, 1}$, so $Q_{m}(x) > 0$ for all $x \ge j_{m, 1}$.
We then compare~\eqref{Lemma 6.5 Bessel Equation} with 
\begin{equation}\label{Sturm Equation}
    u''(x) + Q_{m}(j_{m, 1})u(x) = 0,
\end{equation}
where $u(x) = \sin(\sqrt{Q_{m}(j_{m, 1})}(x - j_{m, 1}))$ solves~\eqref{Sturm Equation} with $u(j_{m, 1}) = u(j_{m, 1} + \frac{\pi}{\sqrt{Q_{m}(j_{m, 1})}}) = 0$.
By the Sturm Comparison Theorem~\cite[Thm 1.1]{Swanson1968}, since $Q_{m}(x) > Q_{m}(j_{m, 1})$ for $x \in (j_{m, 1}, j_{m, 1} + \frac{\pi}{\sqrt{Q_{m}(j_{m, 1})}})$, we obtain that $j_{m, 2} - j_{m, 1} < \frac{\pi}{\sqrt{Q_{m}(j_{m, 1})}}$.
\end{Proof}
\medskip\textbf{Proof of Proposition~\ref{Criteria for Existence of Resonances AC}.}
By~\cite[Thm 5]{Hill2026}, for any $m_{2} \ge 0$, $k_{2} \ge 2$ large enough such that $j_{m_{2}, k_{2}} > 2\sqrt{(m_{2}+1)(m_{2}+2)}$, and any $m_{1} \ge m_{2} + 3$, $k_{1} = k_{2} - 1$, we have that $j_{m_{1}, k_{1}} > j_{m_{2}, k_{2}}$. Next, by~\cite[Lemma 1.1]{Elbert1983}, for any fixed $k \ge 1$ and $m_{1} > m_{2}$ where $j_{m_{2}, k} \ge m_{2} + \frac{1}{4}$, we have $j_{m_{1}, k} - j_{m_{2}, k} > m_{1} - m_{2}$,  which means that 
    \begin{equation*}
        j_{m_{1}, k_{1}} - j_{m_{2}, k_{2}} = j_{m_{1}, k_{1}} - j_{m_{2}, k_{1}} + j_{m_{2}, k_{1}} - j_{m_{2}, k_{2}} >  m_{1} - m_{2} + (j_{m_{2}, k_{1}} - j_{m_{2}, k_{2}}).
    \end{equation*}
    Therefore, a sufficient condition for $j_{m_{2}, k_{2}} < j_{m_{1}, k_{1}}$ is $m_{1} - m_{2} > j_{m_{2}, k_{2}} - j_{m_{2}, k_{1}}$ with $j_{m_{2}, k_{1}} > m_{2} + \frac{1}{4}$, where the first condition can be satisfied by $m_{1} - m_{2} > j_{m_{2}, 2} - j_{m_{2}, 1}$ whenever $m_{2} > \frac{1}{2}$ by~\cite{Lorch1964}.
    Further, by~\cite[p486]{Watson1944}, for all $m \ge 1$, $j_{m, 1} > \sqrt{m(m+2)} > m + \frac{1}{4}$, and then by Lemma~\ref{Proposition 3, Lemma 1},
    \begin{equation*}
        j_{m, 2} - j_{m, 1} < \frac{\pi}{\sqrt{1-\frac{m^{2} - 1/4}{j_{m, 1}^{2}}}} < \frac{\pi}{\sqrt{1-\frac{m^{2}-1/4}{m(m+2)}}} = \frac{\pi}{\sqrt{\frac{2}{m+2} + \frac{1}{8m} - \frac{1}{8(m+2)}}} = \frac{2\sqrt{2}\pi}{\sqrt{\frac{15}{m+2} + \frac{1}{m}}}.
    \end{equation*}
    Combining everything, we obtain the sufficient conditions
    \begin{equation*}
        m_{1} > m_{2} + \frac{2\sqrt{2}\pi}{\sqrt{\frac{15}{m_{2}+2} + \frac{1}{m_{2}}}}, \quad m_{2} \ge 1.
    \end{equation*}
    and any $1 \le k_{1} < k_{2}$ suffice.
    
    When $m_{2} = 0$, since $j_{0, k} > 0 + \frac{1}{4} = \frac{1}{4}$ for all $k \ge 1$, the sufficient condition $m_{1} - m_{2} > j_{m_{2}, k_{2}} - j_{m_{2}, k_{1}}$ from (ii) gives us $m_{1} > j_{0, k_{2}} - j_{0, k_{1}}$. By~\cite[Thm 4]{Metcalf1966}, for any $k \ge 1$, $j_{0, k+1} - j_{0, k} < \pi$, so a sufficient condition for $j_{0, k_{2}} < j_{m_{1}, k_{1}}$ is $m_{1} \ge (k_{2} - k_{1})\pi$.
\qed
\subsection{Crossing of eigenvalues: expressions for $\nu_{j}$ in the Allen-Cahn  setting}
\label{s:5.3}
Denote $\mathcal{L}(\mu_{1}, \mu_{2}) := \partial_{rr} + \frac{1}{r}\partial_{r} + \frac{1}{r^{2}}\partial_{\varphi\varphi} + \mu_{2}$, $K = \text{Span}\{\beta_{1}, \beta_{2}\}$, $\beta_{j} = u_{j}(r)e^{im_{j}\varphi}$, and $P_{K}: L^{2}(\Omega_{\mu_{1}}) \rightarrow K$ as the projection onto $K$.\\
Since $\beta_{j}$ spans a critical eigendirection of $\mathcal{L}(\mu_{1}^{*}, \mu_{2}^{*})$ with $\lambda_{j}(\mu_{1}^{*}, \mu_{2}^{*}) = 0$, writing $z = A_{1}\beta_{1} + A_{2}\beta_{2}$, we have
\begin{equation*}
     P_{K}\mathcal{L}(\mu_{1}^{*} + \delta_{1}, \mu_{2}^{*} + \delta_{2})z = \sum_{j=1}^{2}(\nu_{j}\delta_{1} + \delta_{2})A_{j}\beta_{j} + O(|\delta|^{2}|A|), \qquad \text{where $\nu_{j} = \frac{\partial \lambda_{j}}{\partial \mu_{1}}\bigg\rvert_{(\mu_{1}^{*}, \mu_{2}^{*})}$.}
 \end{equation*}
By the Hadamard variational formula (see~\cite[Eqns.~(3) and (49)]{Grinfeld2010}), in our annular setup,
\begin{equation*}
    \nu_{j} = \int_{\partial \Omega_{\text{out}}}\bigg(\frac{\partial u_{j}}{\partial \mathbf{n}}\bigg)^{2}(\mathbf{v} \cdot \mathbf{n})\, dS,
\end{equation*}
where $\mathbf{n} = \mathbf{e}_{r} = (\cos\phi, \sin\phi)$ and $dS = \sqrt{dr^{2} + r^{2}d\phi^{2}} = \sqrt{0^{2} + (\mu_{1}^{*})^{2}d\phi^{2}} = \mu_{1}^{*}d\phi$.\\
At the outer boundary $\partial \Omega_{\text{out}}$ where $r = \mu_{1}^{*}$, we have $\frac{\partial \tilde{u}_{j}}{\partial \mathbf{n}} = \frac{\partial \tilde{u}_{j}}{\partial r}\rvert_{r = \mu_{1}^{*}}$, where there is no tangential component due to the Dirichlet boundary condition.\\
On the other hand,
\begin{equation*}
    \mathbf{v} = \frac{\partial}{\partial \delta_{1}}((\mu_{1}^{*} + \delta_{1})\cos\phi, (\mu_{1}^{*} + \delta_{1})\sin\phi) = (\cos\phi, \sin\phi) = \mathbf{e}_{r},
\end{equation*}
which means $\mathbf{v} \cdot \mathbf{n} = 1$.\\
Thus, we are able to compute
\begin{equation*}
    \nu_{j} = \int_{\partial \Omega_{\text{out}}}\bigg(\frac{\partial u_{j}}{\partial \mathbf{n}}\bigg)^{2}(\mathbf{v} \cdot \mathbf{n})\, dS = \int_{\phi = 0}^{2\pi}\bigg(\frac{\partial u_{j}}{\partial r}\bigg\rvert_{r = \mu_{1}^{*}}\bigg)^{2}\mu_{1}^{*}\, d\phi = 2\pi \mu_{1}^{*}(u_{j}'(\mu_{1}^{*}))^{2}.
\end{equation*}

\section{Proofs of spectral properties of the Swift-Hohenberg linearization}\label{s:6}
\subsection{Proof of Proposition~\ref{Decomposition}}\label{s:5.7}
We first note that~\eqref{SH Eigenvalue Problem} is (formally) equivalent to
\begin{equation*}\label{factored SH}
    -(\Delta + 1 + \sqrt{\mu_{2} - \lambda})(\Delta + 1 - \sqrt{\mu_{2} - \lambda})u = 0.
\end{equation*}
\textbf{Forward direction: ``$\Rightarrow$''.}
Suppose $u \in D(\mathcal{L}) = D(A^{2})$ satisfies~\eqref{factored SH}.\\
Since $-\Delta_{D}$ is self-adjoint with a complete orthonormal basis of eigenfunctions $\{\phi_{j}\}_{j=1}^{\infty}$ corresponding to eigenvalues $\{\xi_{j}\}_{j=1}^{\infty}$, we can write $u = \sum_{j=1}^{\infty}a_{j}\phi_{j}$. Since $u \in D(A^{2})$, the expansion may be acted upon termwise by the quadratic polynomial in $A$, with convergence in $L^{2}(\Omega)$, and
\begin{equation*}
    (\Delta + 1 + \sqrt{\mu_{2} - \lambda})(\Delta + 1 - \sqrt{\mu_{2} - \lambda})u 
    = \sum_{j=1}^{\infty}a_{j}[(1-\xi_{j})^{2} - (\mu_{2}-\lambda)]\phi_{j},
\end{equation*}
so that by orthonormality of $\phi_{j}$, whenever $a_{j} \neq 0$,
\begin{equation*}
    (1-\xi_{j})^{2} - (\mu_{2}-\lambda) = 0 \Longrightarrow \xi_{j} = 1 \pm\sqrt{\mu_{2} - \lambda}.
\end{equation*}
Since $u \neq 0$, there exists at least one $j$ such that $a_{j} \neq 0$, so at least one of $\xi_{+}=1+\sqrt{\mu_2-\lambda}, \xi_{-}=1-\sqrt{\mu_2-\lambda}$ is an eigenvalue of $-\Delta_D$.\\
\textbf{Backward direction: ``$\Leftarrow$''.}
Conversely, suppose that $-\Delta u = \xi u$, $u \not \equiv 0$, $u \rvert_{\partial \Omega} = 0$, where $\xi = 1 \pm \sqrt{\mu_{2} - \lambda}$.\\
Since Dirichlet eigenfunctions are smooth on a smooth domain $\Omega$, we have $u \in H^{4}(\Omega)$, and
\begin{equation*}
    (\Delta + 1 + \sqrt{\mu_{2} - \lambda})u = 0 \ \text{or} \ (\Delta + 1 - \sqrt{\mu_{2} - \lambda})u = 0 \Longrightarrow -(\Delta + 1 + \sqrt{\mu_{2} - \lambda})(\Delta + 1 - \sqrt{\mu_{2} - \lambda})u = 0.
\end{equation*}
Also, on $\partial \Omega$, $\Delta u = -\xi u = 0$, implying that $u \in D(\mathcal{L})$.
Since $u \neq 0$, this shows that $u \in D(\mathcal L)$ is a nontrivial solution of $(\mathcal L - \lambda I)u=0$, so $\lambda \in \sigma_{p}(\mathcal{L})$.\qed
\subsection{Proof of Theorem~\ref{Type II Existence, SH}}\label{s:5.8}
Define $G_{m_{1}, m_{2}}^{k_{1}, k_{2}}(\rho) = S_{m_{1}, k_{1}}(\rho)^{2} + S_{m_{2}, k_{2}}(\rho)^{2} - 2R_{\text{in}}^{2}$.
By Lemma~\ref{Theorem 2.2, large asymptotics}, as $\rho \rightarrow \infty$, 
\[
S_{m_{j}, k_{j}}(\rho)^{2} \sim \frac{j_{m_{j}, k_{j}}^{2}}{\rho^{2}} \text{ for } j = 1, 2, \quad \text{ which gives us }\quad \lim_{\rho \rightarrow \infty}G_{m_{1}, m_{2}}^{k_{1}, k_{2}}(\rho) = -2R_{\text{in}}^{2}
.\]
Further, by Lemma~\ref{Theorem 2.2, small asymptotics}, as $\rho \rightarrow 1$, $S_{m_{j}, k_{j}}(\rho) = \frac{k_{j}\pi}{\rho - 1} + O(\rho - 1)$, so $\lim_{\rho \rightarrow 1^{+}}G_{m_{1}, m_{2}}^{k_{1}, k_{2}}(\rho) = +\infty$.
Since $G_{m_{1}, m_{2}}^{k_{1}, k_{2}}(\rho)$ is a continuous function of $\rho$ by Lemma~\ref{Theorem 2.2, continuity}, by the intermediate value theorem, there exists some $\rho^{*} \in (1, \infty)$ such that $G_{m_{1}, m_{2}}^{k_{1}, k_{2}}(\rho^{*}) = 0$.
Uniqueness of $\rho^{*}$ follows from the fact that $S_{m_{j}, k_{j}}(\rho) = \sqrt{\xi_{m_{j}, k_{j}-1}}R_{\text{in}}$ are strictly decreasing, as the $\xi_{m_{j}, k_{j}-1}$ are strictly decreasing by~\cite[Prop. 3.2.2]{Levitin2023}, so $G_{m_{1}, m_{2}}^{k_{1}, k_{2}}(\rho)$ is also strictly decreasing.\qed

\subsection{Proof of Proposition~\ref{Most Unstable Resonance, SH}}\label{s:5.9}
Without loss of generality, we assume $j_{m_{1}, k_{1}} > j_{m_{2}, k_{2}}$, so that at $R_{\text{out}}$ where the resonance takes place, $\frac{j_{m_{2}, k_{2}}^{2}}{R_{\text{out}}^{2}} - 1 < 0 < \frac{j_{m_{1}, k_{1}}^{2}}{R_{\text{out}}^{2}} - 1$.\\
\textbf{Forward direction: ``$\Rightarrow$''.}
Suppose $\lambda_{m_{1}, k_{1} - 1} = \lambda_{m_{2}, k_{2} - 1}$ are at the top of the spectrum. Then, for any $(m, k) \neq (m_{j}, k_{j})$, $j = 1, 2$,
\begin{align*}
    \mu_{2} - \bigg(\frac{j_{m, k}^{2}}{R_{\text{out}}^{2}} - 1\bigg)^{2} < \mu_{2} - \bigg(\frac{j_{m_{j}, k_{j}}^{2}}{R_{\text{out}}^{2}} - 1\bigg)^{2} & \Longrightarrow \bigg(\frac{j_{m_{j}, k_{j}}^{2}}{R_{\text{out}}^{2}} - 1\bigg)^{2} < \bigg(\frac{j_{m, k}^{2}}{R_{\text{out}}^{2}} - 1\bigg)^{2}\\
    & \Longrightarrow \frac{j_{m_{1}, k_{1}}^{2}}{R_{\text{out}}^{2}} - 1 < \bigg|\frac{j_{m, k}^{2}}{R_{\text{out}}^{2}} - 1\bigg|, \quad 1 - \frac{j_{m_{2}, k_{2}}^{2}}{R_{\text{out}}^{2}} < \bigg|\frac{j_{m, k}^{2}}{R_{\text{out}}^{2}} - 1\bigg|.
\end{align*}
If $\frac{j_{m, k}^{2}}{R_{\text{out}}^{2}} - 1 \ge 0$, then $j_{m, k} > j_{m_{1}, k_{1}} > j_{m_{2}, k_{2}}$ from the first inequality. 
If on the other hand  $\frac{j_{m, k}^{2}}{R_{\text{out}}^{2}} - 1 \le 0$, then $j_{m, k} < j_{m_{2}, k_{2}} < j_{m_{1}, k_{1}}$ from the second inequality.\\
\textbf{Backward direction: ``$\Leftarrow$''.}
Suppose there exists no $j_{m, k} \in (\min\{j_{m_{1}, k_{1}}, j_{m_{2}, k_{2}}\}, \max\{j_{m_{1}, k_{1}}, j_{m_{2}, k_{2}}\})$.
Then, for any $(m, k)$, if $j_{m, k} > j_{m_{1}, k_{1}}$, then $0 < \frac{j_{m_{1}, k_{1}}^{2}}{R_{\text{out}}^{2}} - 1 < \frac{j_{m, k}^{2}}{R_{\text{out}}^{2}} - 1$ implies $\lambda_{m, k} < \lambda_{m_{1}, k_{1}}$, and if $j_{m, k} < j_{m_{2}, k_{2}}$, then $\frac{j_{m, k}^{2}}{R_{\text{out}}^{2}} - 1 < \frac{j_{m_{2}, k_{2}}^{2}}{R_{\text{out}}^{2}} - 1 < 0$ implies $\lambda_{m, k} < \lambda_{m_{2}, k_{2}}$.\qed
\subsection{Calculating crossing speeds in the Swift-Hohenberg equation}\label{s:7.4}
We derive the Hadamard formula for $\mathcal{L} = -(\Delta + 1)^{2}$ on the annulus with b.c. $u = 0$ and $\Delta u = 0$.
Denote $\Omega_{t}$ the perturbed domain under a velocity field $\mathbf{v}$, such that the boundary points move according to $x(t) = x_0 + t\mathbf{v}(x_0)$. $\Omega_{0}$ is then the annulus with inner radius $R_{\text{in}}$ and outer radius $\mu_{1}^{*}$, the unperturbed domain.
Define $A := \Delta + 1$, so $u = 0$, $Au = 0$ on $\partial \Omega_{t}$.\\
Since $\mathcal{L}$ is self-adjoint, we can write $\lambda(t) = \int_{\Omega_t} u(t) \mathcal{L} u(t) \, dx = -\int_{\Omega_t} u(t) A^2 u(t) \, dx$.
Then, using the Reynolds transport theorem to differentiate this with respect to $t$ at $t = 0$,
\begin{equation*}
    \dot{\lambda} = -\int_{\Omega_0} \left( \dot{u} A^2 u + u \frac{\partial(A^2 u)}{\partial t} \right) dx - \int_{\partial\Omega_0} u (A^2 u) (\mathbf{v} \cdot \mathbf{n}) \, dS.
\end{equation*}
Since $u = 0$ on $\partial\Omega_0$ and $\frac{\partial}{\partial t} A = A \frac{\partial}{\partial t}$, we have
\begin{equation}\label{lambda dot}
    \dot{\lambda} = -\int_{\Omega_0} \dot{u} A^2 u \, dx - \int_{\Omega_0} u A^2 \dot{u} \, dx.
\end{equation}
Then, by Green's second identity,
\begin{align*}
    -\int_{\Omega_0} u A(A\dot{u}) \, dx & = -\int_{\Omega_0} (Au)(A\dot{u}) \, dx - \int_{\partial\Omega_0} \left( u \frac{\partial (A\dot{u})}{\partial \mathbf{n}} - (A\dot{u})\frac{\partial u}{\partial \mathbf{n}} \right) dS\\
    & = -\int_{\Omega_0} (Au)(A\dot{u}) \, dx + \int_{\partial\Omega_0} (A\dot{u})\frac{\partial u}{\partial \mathbf{n}} \, dS \ \text{(since $u = 0$ on $\partial\Omega_0$)}.
\end{align*}
Applying Green's second identity a second time to the first term, we find
\begin{align*}
    -\int_{\Omega_0} (Au)(A\dot{u}) \, dx & = -\int_{\Omega_0} (A^2 u)\dot{u} \, dx - \int_{\partial\Omega_0} \left( (Au)\frac{\partial \dot{u}}{\partial \mathbf{n}} - \dot{u}\frac{\partial (Au)}{\partial \mathbf{n}} \right) dS\\
    & = -\int_{\Omega_0} (A^2 u)\dot{u} \, dx + \int_{\partial\Omega_0} \dot{u}\frac{\partial (Au)}{\partial \mathbf{n}} \, dS \ \text{(since $Au = 0$ on $\partial \Omega_{0}$)}.
\end{align*}
Substituting these back into~\eqref{lambda dot} gives:
\begin{equation*}
    \dot{\lambda} = -2\int_{\Omega_0} \dot{u} A^2 u \, dx + \int_{\partial\Omega_0} (A\dot{u})\frac{\partial u}{\partial \mathbf{n}} \, dS + \int_{\partial\Omega_0} \dot{u}\frac{\partial (Au)}{\partial \mathbf{n}} \, dS.
\end{equation*}
Since $-A^2 u = \lambda u$, the first term becomes $2\lambda \int_{\Omega_0} \dot{u} u \, dx$, which vanishes identically due to the normalization constraint $\frac{d}{dt}\int u^2 = 0 \Longrightarrow \int \dot{u}u = 0$, so we are left with the boundary integrals
\begin{equation*}
    \dot{\lambda} = \int_{\partial\Omega_0} \left[ (A\dot{u})\frac{\partial u}{\partial \mathbf{n}} + \dot{u}\frac{\partial (Au)}{\partial \mathbf{n}} \right] dS.
\end{equation*}
For any point $x(t) \in \partial \Omega_{t}$, since $u(t, x(t)) = 0$, the total derivative gives us
\begin{equation*}
    0 = \frac{d}{dt}u(t, x(t)) = \partial_{t}u(t, x(t)) + \nabla u(t, x(t)) \cdot \dot{x}(t) = \dot{u} + \nabla u \cdot \mathbf{v},
\end{equation*}
so  that $\dot{u} = -\nabla u \cdot \mathbf{v} = -\frac{\partial u}{\partial \mathbf{n}}(\mathbf{v} \cdot \mathbf{n})$, where the last equality follows from $\nabla u = \frac{\partial u}{\partial \mathbf{n}}\mathbf{n}$, since $u\rvert_{\partial \Omega_{t}} = 0$ implies the tangential derivative of $u$ along the boundary is zero. Similarly, since $Au\rvert_{\partial \Omega_{t}} = 0$, $A\dot{u} = -\frac{\partial (Au)}{\partial \mathbf{n}}(\mathbf{v} \cdot \mathbf{n})$.\\
Substituting these two boundary constraints into the formula for $\dot{\lambda}$,
\begin{equation*}
    \dot{\lambda} = \int_{\partial\Omega_0} \left[ \left(-\frac{\partial (Au)}{\partial \mathbf{n}}(\mathbf{v} \cdot \mathbf{n})\right)\frac{\partial u}{\partial \mathbf{n}} + \left(-\frac{\partial u}{\partial \mathbf{n}}(\mathbf{v} \cdot \mathbf{n})\right)\frac{\partial (Au)}{\partial \mathbf{n}} \right] dS = -2 \int_{\partial\Omega_0} \frac{\partial u}{\partial \mathbf{n}} \cdot \frac{\partial (Au)}{\partial \mathbf{n}} (\mathbf{v} \cdot \mathbf{n}) \, dS.
\end{equation*}
Now, for $u = u_{j}(r)e^{im_{j}\varphi}$, we have
\begin{equation*}
    \Delta u = (u_{j}'' + \frac{1}{r}u_{j}' - \frac{m_{j}^{2}}{r^{2}}u_{j})e^{im_{j}\varphi}.
\end{equation*}
On $\partial \Omega_{0}$, $u = 0, \ \Delta u = 0$, so $u_{j}'' = -\frac{1}{r}u_{j}'$, and
\begin{equation*}
    \frac{\partial \Delta u}{\partial \mathbf{n}} = \frac{\partial \Delta u}{\partial r} = (u_{j}''' + \frac{1}{r}u_{j}'' - \frac{1}{r^{2}}u_{j}' - \frac{m_{j}^{2}}{r^{2}}u_{j}' + 2\frac{m_{j}^{2}}{r^{3}}u_{j})e^{im_{j}\varphi} = (u_{j}''' - \frac{m_{j}^{2} + 2}{r^{2}}u_{j}')e^{im_{j}\varphi},
\end{equation*}
which is
\begin{equation*}
    \frac{\partial A u}{\partial \mathbf{n}} = \bigg(u_{j}''' + (1 - \frac{m_{j}^{2} + 2}{r^{2}})u_{j}'\bigg)e^{im_{j}\varphi}.
\end{equation*}
This finally gives us
\begin{equation*}
    \nu_{j} = -4\pi \mu_{1}^{*}u_{j}'(\mu_{1}^{*})\bigg(u_{j}'''(\mu_{1}^{*}) + \bigg(1 - \frac{m_{j}^{2} + 2}{(\mu_{1}^{*})^{2}}\bigg)u_{j}'(\mu_{1}^{*})\bigg).
\end{equation*}
Further, on $\Omega_{0}$, we have $A u_{j}(r) = (1-\xi_{m_{j}, k_{j}})u_{j}(r)$, so $\frac{\partial A u_{j}(r)}{\partial r}\rvert_{r = \mu_{1}^{*}} = (1-\xi_{m_{j}, k_{j}})u_{j}'(\mu_{1}^{*})$, and
\begin{equation*}
    \nu_{j} = -4\pi \mu_{1}^{*}(1-\xi_{m_{j}, k_{j}})u_{j}'(\mu_{1}^{*})^{2}.
\end{equation*}

\section{Summary and Open Questions}\label{s:7}
We demonstrated how resonances in the linearization give rise to higher-codimension bifurcations and the emergence of mixed-mode solutions, which, when continued toward large amplitudes, resemble well known defect solutions. For this, we studied the Allen-Cahn equation on an annulus and the Swift-Hohenberg equation on an annulus and on a disk. Most of the theoretical analysis is concerned with the study of resonances in the linearization. 

\medskip\textbf{Allen-Cahn equation --- extensions.} One can impose Neumann instead of Dirichlet boundary conditions, in which case one can reproduce results from this work without major changes. One finds solutions to an adapted version of~\eqref{b.c. matrix equation} setting 
%
$(\rho, S) := (\frac{R_{\text{out}}}{R_{\text{in}}}, \omega R_{\text{in}})$ and solving
\begin{equation*}
    W_{m}'(\rho, S) := J_{m}'(S)Y_{m}'(\rho S) - Y_{m}'(S)J_{m}'(\rho S) = 0.
\end{equation*}
Writing for fixed $m$ and $\rho$,  $S_{m, j}(\rho)$ as the $j$-th positive root in $S$ of $W_{m}'(\rho, S) = 0$, we find that a $(m_{1}, k_{1}-1)$--$(m_{2}, k_{2}-1)$ resonance is equivalent to finding a $\rho^{*} \in (1, \infty)$ such that $S_{m_{1}, k_{1}}(\rho^{*}) = S_{m_{2}, k_{2}}(\rho^{*})$.
Again, one finds that no resonances occur on a disk using for instance~\cite[Lemma 2.5]{Helffer2016} and~\cite[Theorem 1.1]{Palmai2011}. 

On the other hand, it would clearly be interesting to more systematically study the limits of solution branches for large domains, depending on the size of the inner radius and the type of resonance, possibly identifying asymptotic angles and associated with  $k$-end solutions in~\cite{Dang1992, Delpino2010}. Lastly, in the Allen-Cahn equation, we were not able to exclude resonances of 3 or more eigenvalues. The results in ~\cite[Corollary 1.2]{Wang2023} indicate that at most three eigenvalues can be simultaneously resonant for an annulus with an algebraic aspect ratio but there does not appear to be a general understanding of higher resonances. 


\medskip\textbf{Swift-Hohenberg equation --- extensions.} One can again impose different boundary conditions: Neumann boundary conditions $\partial_n u=\partial_n\Delta u=0$ allow for easy adaptations, while clamped  $u = \partial_{n}u = 0$ or free  $\Delta u + u=\partial_n(\Delta u+u)=0$ boundary conditions would require significant changes. Again, it would be interesting to understand higher resonances with three or more modes contributing to the kernel, in particular in the case of Type-II resonances. It would clearly be interesting to more systematically link, even numerically, resonance types and emerging global structures at large aspect ratio or large driving force. In addition, we suspect that many of the patterns observed here are in fact linearly stable and local minimizers of the energy. 

\medskip\textbf{Growing domains.} Continuation in the outer radius in the Swift-Hohenberg case also gives predictions for patterns resulting from slow growth, when $R_\mathrm{out}=\eps t$ is slowly increasing in time. In one-dimensional geometry, the effects were explored for boundary conditions enforced by a parameter jump that suppresses patterns in $|x|>R_\mathrm{out}$ in~\cite{PhysRevE.94.022219,aggms,Chen2021}; see~\cite{growing} for a review. The results there indicate that choices of free boundary conditions may lead to more regular growth, avoiding some of the switchbacks that we observed in our numerical continuation, and the preservation of the core structure of defects. 

\medskip\textbf{Different geometries.} Our choice of radial geometry is natural in many situations, in particular in the case of growth, and potentially well adapted to the description of elementary point defects. One can of course study different geometries, linking potential resonances to the emergence of defects in any chosen geometry, or even on manifolds. 
One example is the case of a rectangle, where eigenvalues are explicit and direct calculations show that resonances of 3 and even 4 eigenvalues are possible. Resonances in thin long rectangles may then well lead to dislocation patterns as studied in~\cite{MR2971728}.

\appendix
\section{Appendix}\label{s:8}
\subsection{Proof of Corollary~\ref{Nonexistence of Resonances AC}}\label{s:A.1}
To prove the statement, it suffices to show that for all $m \ge 0$ and $k \ge 1$, and all $\rho > 1$,
\begin{equation}\label{equiv. statement to specific nonexistence}
    S_{m+2, k}(\rho) < S_{m, k+1}(\rho).
\end{equation}
We employ similar tools as in the proof of Theorem~\ref{Existence of Resonances AC}: recall the Bessel modulus function $M_{m}$ and the continuous phase function $\theta_{m}$ where
\begin{equation*}
    J_{m}(x) + iY_{m}(x) = M_{m}(x)e^{i\theta_{m}(x)}, \qquad M_{m}(x) > 0, \qquad \lim_{x \rightarrow 0^{+}}\theta_{m}(x) = -\frac{\pi}{2}.
\end{equation*}
Next, define
\begin{equation*}
    \beta := \frac{1}{\rho}, \qquad L_{\beta, m}(x) := J_{m}(x)Y_{m}(\beta x) - Y_{m}(x)J_{m}(\beta x),
\end{equation*}
which gives us
\begin{equation*}
    L_{\beta, m}(x) = -M_{m}(x)M_{m}(\beta x)\sin(\theta_{m}(x) - \theta_{m}(\beta x)).
\end{equation*}
Further, defining $\Theta_{\beta, m}(x) = \theta_{m}(x) - \theta_{m}(\beta x)$, the $k$-th positive root $l_{\beta, m, k}$ of $L_{\beta, m}$ is given by
\begin{equation*}
    l_{\beta, m, k} = \Theta_{\beta, m}^{-1}(k\pi),
\end{equation*}
or equivalently,
\begin{equation*}
    S_{m, k}(\rho) = \frac{1}{\rho}\Theta^{-1}_{1/\rho, m}(k\pi) = \frac{1}{\rho}l_{1/\rho, m, k}.
\end{equation*}
By~\cite[Lemma 4.1]{Filonov2026}, $\Theta_{\beta, m}'(x) > 0$ for all $x > 0$.
We also define
\begin{equation*}
    D_{m}(x) := \theta_{m+2}(x) - \theta_{m}(x).
\end{equation*}
\begin{lemma}\label{Theorem 2.1, Lemma 1}
    For all real $x > 0$, $-\pi < D_{m}(x) < 0$.
\end{lemma}
\begin{Proof}
    Recall the recurrence relation for Hankel functions
\begin{equation*}
    H_{m+2}(x) = \frac{2(m+1)}{x}H_{m+1}(x) - H_{m}(x),
\end{equation*}
which gives us
\begin{align*}
    \frac{H_{m+2}(x)}{H_{m}(x)} & = \frac{2(m+1)}{x}\frac{H_{m+1}(x)}{H_{m}(x)} - 1
     = \frac{2(m+1)}{x}\frac{J_{m+1}(x) + iY_{m+1}(x)}{J_{m}(x) + iY_{m}(x)} - 1\\
    & = \frac{2(m+1)}{x}\frac{(J_{m+1}(x) + iY_{m+1}(x))(J_{m}(x) - iY_{m}(x))}{J_{m}(x)^{2} + Y_{m}(x)^{2}} - 1.
\end{align*}
This implies that
\begin{align*}
    \text{Im}(\frac{H_{m+2}(x)}{H_{m}(x)}) & = \text{Im}(\frac{2(m+1)}{x}\frac{(J_{m+1}(x) + iY_{m+1}(x))(J_{m}(x) - iY_{m}(x))}{J_{m}(x)^{2} + Y_{m}(x)^{2}} - 1)\\
    & = \frac{2(m+1)}{x}\frac{J_{m}(x)Y_{m+1}(x) - J_{m+1}(x)Y_{m}(x)}{J_{m}(x)^{2} + Y_{m}(x)^{2}}\\
    & = -\frac{4(m+1)}{\pi x^{2}(J_{m}(x)^{2} + Y_{m}(x)^{2})} < 0 \ \text{(by the Wronskian identity)}.
\end{align*}
Since $\frac{H_{m+2}(x)}{H_{m}(x)} = \frac{M_{m+2}(x)}{M_{m}(x)}e^{iD_{m}(x)}$ and $M_{m}(x), M_{m+2}(x) > 0$, we infer that $\sin(D_{m}(x)) < 0$.
Further, since $\lim_{x \rightarrow 0^{+}}\theta_{m}(x) = \lim_{x \rightarrow 0^{+}}\theta_{m+2}(x) = -\frac{\pi}{2}$ by definition, $\lim_{x \rightarrow 0^{+}}D_{m}(x) = 0$.
Combined with the fact that $\sin(D_{m}(x)) < 0$ and that $D_{m}(x)$ is continuous for all real $x > 0$, we conclude that for all real $x > 0$, $-\pi < D_{m}(x) < 0$.
\end{Proof}
By Lemma~\ref{Theorem 2.1, Lemma 1}, we have that $-\pi < D_{m}(x), D_{m}(\beta x) < 0$ for all $x > 0$, which gives us
\begin{equation*}
    \Theta_{\beta, m+2}(x) - \Theta_{\beta, m}(x) = \theta_{m+2}(x) - \theta_{m+2}(\beta x) - (\theta_{m}(x) - \theta_{m}(\beta x)) = D_{m}(x) - D_{m}(\beta x) > -\pi.
\end{equation*}
This implies that
\begin{equation*}
    \Theta_{\beta, m+2}(l_{\beta, m, k+1}) > \Theta_{\beta, m}(l_{\beta, m, k+1}) - \pi = (k+1)\pi - \pi = k\pi.
\end{equation*}
However, by definition, $\Theta_{\beta, m+2}(l_{\beta, m+2, k}) = k\pi$.
Since $\Theta_{\beta, m+2}$ is strictly increasing by~\cite[Lemma 4.1]{Filonov2026}, we have that $l_{\beta, m+2, k} < l_{\beta, m, k+1}$, which gives us for all $\rho > 1$,
\begin{equation*}
    S_{m+2, k}(\rho) = \frac{1}{\rho}l_{1/\rho, m+2, k} < \frac{1}{\rho}l_{1/\rho, m, k+1} = S_{m, k+1}(\rho).
\end{equation*}
This concludes the proof of~\eqref{equiv. statement to specific nonexistence}, and thus Corollary~\ref{Nonexistence of Resonances AC}.\qed
\subsection{Proof of Lemma~\ref{Theorem 2.2, large asymptotics}}\label{s:A.2}
Let us denote $z := \omega R_{\text{out}} = \rho S$ and $x = \frac{r}{R_\text{out}}$.
Substituting $\sigma = \omega r = zx$, we have $\frac{du}{d\sigma} = \frac{du}{dx}\frac{dx}{d\sigma} = \frac{1}{z}u_{x}$ and $\frac{d^{2}u}{d\sigma^{2}} = \frac{dx}{d\sigma}\frac{d}{dx}(\frac{1}{z}u_{x}) = \frac{1}{z^{2}}u_{xx}$, which transforms~\eqref{Transformed Bessel Equation} into
\begin{equation*}
    (zx)^{2}\frac{1}{z^{2}}u_{xx} + (zx) \frac{1}{z}u_{x} + ((zx)^{2} - m^{2})u = 0 \Longrightarrow u_{xx} + \frac{1}{x}u_{x} + (z^{2} - \frac{m^{2}}{x^{2}})u = 0.
\end{equation*}
on $x \in [\frac{R_{\text{in}}}{R_{\text{out}}}, \frac{R_{\text{out}}}{R_{\text{out}}}] = [\frac{1}{\rho}, 1]$, with Dirichlet b.c. $u(\frac{1}{\rho}) = u(1) = 0$.
Denote $z_{m, k}(\rho)^{2} = z^{2}$ be the $k$-th eigenvalue of this equation.
We first note $z_{m, k}(\rho)^{2} \ge j_{m, k}^{2}$ for all $\rho \in (1, \infty)$, due to eigenvalue domain monotonicity since $[\frac{1}{\rho}, 1] \subset [0, 1]$ for any $1 < \rho < \infty$; see~\cite[Thm 3.2.1]{Levitin2023}.
It remains to show that $\limsup_{\rho \rightarrow \infty}z_{m, k}(\rho)^{2} \le j_{m, k}^{2}$.\\
Denote $\delta := \frac{1}{\rho}$. We start by investigating the Rayleigh Quotient
\begin{equation*}
    z_{m, k}(\delta)^{2} = \min_{\substack{V_{k} \subset H_{0}^{1}([\delta, 1])\\\dim(V_{k}) = k}}\max_{u \in V_{k}, u \neq 0}\frac{\int_{\delta}^{1}((u')^{2} + \frac{m^{2}}{x^{2}}u^{2})x\, dx}{\int_{\delta}^{1}u^{2}x\, dx}.
\end{equation*}
Let us define, for $i = 1, ..., k$,
\begin{equation*}
    \psi_{i}(x) = \begin{cases}
        J_{m}(j_{m, i}x) \in H_{0}^{1}([0, 1]), & \text{if $m \ge 1$}\\
        J_{0}(j_{0, i}x) \in H^{1}([0, 1]), & \text{if $m = 0$},
    \end{cases}
\end{equation*}
which vanish at $x = 1$ but don't necessarily vanish at $x = \delta$, and satisfy
\begin{equation*}
    x^{2}\psi_{i}'' + x\psi_{i}' + (j_{m, i}^{2}x^{2} - m^{2})\psi_{i} = 0 \Longrightarrow (x\psi_{i}')' = (\frac{m^{2}}{x} - j_{m, i}^{2}x)\psi_{i}.
\end{equation*}
We also calculate
\begin{equation*}
    \psi_{i}'\psi_{j}'x = (x\psi_{i}'\psi_{j})' - (x\psi_{i}')'\psi_{j} = (x\psi_{i}'\psi_{j})' - (\frac{m^{2}}{x} - j_{m, i}^{2}x)\psi_{i}\psi_{j} \Longrightarrow \psi_{i}'\psi_{j}'x + \frac{m^{2}}{x}\psi_{i}\psi_{j} = (x\psi_{i}'\psi_{j})' + j_{m, i}^{2}x\psi_{i}\psi_{j}.
\end{equation*}
Further, we note that since each $\psi_{i}$ is smooth on $[0, 1]$, for all $i = 1, ..., k$, $\|\psi_{i}\|_{L^{\infty}(0, 1)} \le C_{i}$ and $\|\psi_{i}'\|_{L^{\infty}(0, 1)} \le C_{i}'$ for some constants $C_{i}, C_{i}'$. Thus, for all $i = 1, ..., k$ and some constant $C$,
\begin{equation*}
    \|\psi_{i}\|_{L^{\infty}(0, 1)}, \|\psi_{i}'\|_{L^{\infty}(0, 1)} \le C.
\end{equation*}
Then, we introduce the cutoff function
\begin{equation*}
    \eta_{\delta}(x) = \begin{cases}
        0 & \text{$0 \le x \le \delta$}\\
        \frac{\ln(x/\delta)}{\ln(1/\sqrt{\delta})} & \text{$\delta < x < \sqrt{\delta}$}\\
        1 & \text{$\sqrt{\delta} \le x \le 1$}
    \end{cases}
\end{equation*}
and take
\begin{equation*}
    \phi_{i, \delta} = \psi_{i}(x) \cdot \eta_{\delta}(x), \qquad V_{k} := \text{Span}\{\phi_{1, \delta}, ..., \phi_{k, \delta}\},
\end{equation*}
where we will show the linear independence of $\{\phi_{i, \delta}\}_{i=1}^{k}$ for sufficiently small $\delta$ after Claim 1 below.\\
We can calculate that $\eta_{\delta}'(x) = \frac{1}{x\ln(1/\sqrt{\delta})}$ for $\delta < x < \sqrt{\delta}$ and is zero for $x \in [0, \delta) \cup (\sqrt{\delta}, 1]$.
Write
\begin{equation*}
    Q_{\delta}(f, g) := \int_{\delta}^{1}(f'g' + \frac{m^{2}}{x^{2}}fg)x\, dx, \qquad \langle f, g \rangle_{\delta} := \int_{\delta}^{1}f(x)g(x)x\, dx.
\end{equation*}
To proceed, we establish the following two claims.

\medskip\textbf{Claim 1.} We have that
\begin{equation}\label{Claim 1}
    \langle \phi_{i, \delta}, \phi_{j, \delta}\rangle_{\delta} = \int_{0}^{1}\psi_{i}\psi_{j}x\, dx + O(\delta) = \delta_{ij}\int_{0}^{1}\psi_{i}^{2}x\, dx + O(\delta).
\end{equation}
\begin{Proof}[ of Claim 1.]
We compute that
\begin{align*}
    \bigg|\langle \phi_{i, \delta}, \phi_{j, \delta}\rangle_{\delta} - \int_{0}^{1}\psi_{i}\psi_{j}x\, dx\bigg| & = \bigg|\int_{\delta}^{1}\psi_{i}\psi_{j}\eta_{\delta}(x)^{2}x\, dx - \int_{0}^{1}\psi_{i}\psi_{j}x\, dx\bigg|\\
    & \le \int_{0}^{\delta}|\psi_{i}\psi_{j}|x\, dx + \int_{\delta}^{\sqrt{\delta}}|\psi_{i}\psi_{j}|(1-\eta_{\delta}(x)^{2})x\, dx\\
    & \le \frac{C}{2}\delta^{2} + C\int_{\delta}^{\sqrt{\delta}}x\, dx \ \text{(since $0 \le \eta_{\delta}(x) \le 1$ for all $x \in [\delta, \sqrt{\delta}]$)}\\
    & = \frac{C}{2}\delta^{2} + \frac{C}{2}(\delta - \delta^{2}) = \frac{C}{2}\delta,
\end{align*}
which means that by orthogonality of Bessel functions,
\begin{equation*}
    \langle \phi_{i, \delta}, \phi_{j, \delta}\rangle_{\delta} = \int_{0}^{1}\psi_{i}\psi_{j}x\, dx + O(\delta) = \delta_{ij}\int_{0}^{1}\psi_{i}^{2}x\, dx + O(\delta).
\end{equation*}
\end{Proof}
By Claim 1, the $\{\phi_{i, \delta}\}_{i=1}^{k}$ are linearly independent and thus $\dim(V_{k}) = k$ for all sufficiently small $\delta$, since the $k \times k$ symmetric matrix $M$ with entries $M_{ij} = \langle \phi_{i, \delta}, \phi_{j, \delta}\rangle_{\delta}$ can be written as
\begin{equation*}
    M = \text{diag}\bigg\{\int_{0}^{1}\psi_{1}^{2}x\, dx, ..., \int_{0}^{1}\psi_{k}^{2}x\, dx\bigg\} + O(\delta),
\end{equation*}
which is positive definite for all sufficiently small $\delta$.

\medskip\textbf{Claim 2.}
We have that
\begin{equation}\label{Claim 2}
    Q_{\delta}(\phi_{i, \delta}, \phi_{j, \delta}) = j_{m, i}^{2}\int_{0}^{1}\psi_{i}\psi_{j}x\, dx + O(\sqrt{\delta} + \frac{1}{|\ln(\delta)|}).
\end{equation}
\begin{Proof}[ of Claim 2.]
On $[\sqrt{\delta}, 1]$, we have that
\begin{align*}
    \int_{\sqrt{\delta}}^{1}(\phi_{i, \delta}'\phi_{j, \delta}' + \frac{m^{2}}{x^{2}}\phi_{i, \delta}\phi_{j, \delta})x\, dx & = \int_{\sqrt{\delta}}^{1}(\psi_{i}'\psi_{j}' + \frac{m^{2}}{x^{2}}\psi_{i}\psi_{j})x\, dx\\
    & = \int_{\sqrt{\delta}}^{1}(x\psi_{i}'\psi_{j})' + j_{m, i}^{2}x\psi_{i}\psi_{j}\, dx\\
    & = (x\psi_{i}'\psi_{j})\bigg\rvert_{\sqrt{\delta}}^{1} + j_{m, i}^{2}\int_{\sqrt{\delta}}^{1}\psi_{i}\psi_{j}x\, dx,
\end{align*}
where
\begin{equation*}
    \bigg|(x\psi_{i}'\psi_{j})\bigg\rvert_{\sqrt{\delta}}^{1}\bigg| = \bigg|\sqrt{\delta}\psi_{i}'(\sqrt{\delta})\psi_{j}(\sqrt{\delta})\bigg| \le C^{2}\sqrt{\delta}.
\end{equation*}
On $[\delta, \sqrt{\delta}]$, we have that
\begin{align*}
    \bigg|\int_{\delta}^{\sqrt{\delta}}&(\phi_{i, \delta}'\phi_{j, \delta}' + \frac{m^{2}}{x^{2}}\phi_{i, \delta}\phi_{j, \delta})x\, dx\bigg| \\
    =& \bigg|\int_{\delta}^{\sqrt{\delta}}(\psi_{i}'(x) \cdot \eta_{\delta}(x) + \psi_{i}(x) \cdot \eta_{\delta}'(x))(\psi_{j}'(x) \cdot \eta_{\delta}(x) + \psi_{j}(x) \cdot \eta_{\delta}'(x))x\, dx+ \int_{\delta}^{\sqrt{\delta}}\frac{m^{2}}{x}\psi_{i}(x)\psi_{j}(x)\eta_{\delta}(x)^{2}\, dx\bigg|\\
     \le& \int_{\delta}^{\sqrt{\delta}}\bigg|\bigg(\psi_{i}'\psi_{j}'\eta_{\delta}(x)^{2} + (\psi_{i}'\psi_{j} + \psi_{i}\psi_{j}')\eta_{\delta}(x)\eta_{\delta}'(x) + \psi_{i}\psi_{j}\eta_{\delta}'(x)^{2}\bigg)\bigg|x\, dx+ \int_{\delta}^{\sqrt{\delta}}\frac{m^{2}}{x}|\psi_{i}(x)\psi_{j}(x)|\, dx \\
     \le &\int_{\delta}^{\sqrt{\delta}}\bigg(|\psi_{i}'\psi_{j}'|\eta_{\delta}(x)^{2} + \frac{|\psi_{i}'\psi_{j} + \psi_{i}\psi_{j}'|}{2}(\eta_{\delta}(x)^{2} + \eta_{\delta}'(x)^{2}) + |\psi_{i}\psi_{j}|\eta_{\delta}'(x)^{2}\bigg)x\, dx + \int_{\delta}^{\sqrt{\delta}}\frac{m^{2}}{x}|\psi_{i}(x)\psi_{j}(x)|\, dx\\
     \le& 2C^{2}\int_{\delta}^{\sqrt{\delta}}x\, dx + 2C^{2}\int_{\delta}^{\sqrt{\delta}}\eta_{\delta}'(x)^{2}x\, dx + \int_{\delta}^{\sqrt{\delta}}\frac{m^{2}}{x}|\psi_{i}(x)\psi_{j}(x)|\, dx\\
     = &C^{2}\delta + 2C^{2}\int_{\delta}^{\sqrt{\delta}}\eta_{\delta}'(x)^{2}x\, dx + \int_{\delta}^{\sqrt{\delta}}\frac{m^{2}}{x}|\psi_{i}(x)\psi_{j}(x)|\, dx,
\end{align*}
where we used $0 \le \eta_{\delta}(x) \le 1$ for all $x \in [\delta, \sqrt{\delta}]$ in the first inequality.
For the second term, we have that
\begin{equation*}
    \int_{\delta}^{\sqrt{\delta}}\eta_{\delta}'(x)^{2}x\, dx = \int_{\delta}^{\sqrt{\delta}}(\frac{1}{x\ln(1/\sqrt{\delta})})^{2}x\, dx \le \frac{4}{\ln(\delta)^{2}}\int_{\delta}^{\sqrt{\delta}}\frac{1}{x}\, dx \le \frac{4}{\ln(\delta)^{2}} \cdot (-\frac{1}{2}\ln(\delta)) = -\frac{2}{\ln(\delta)}.
\end{equation*}
For the third term, it vanishes when $m = 0$, and when $m \ge 1$, we have that with $\delta \ll 1$,
\begin{equation*}
    \int_{\delta}^{\sqrt{\delta}}\frac{m^{2}}{x}|\psi_{i}(x)\psi_{j}(x)|\, dx \sim m^{2}\int_{\delta}^{\sqrt{\delta}}\frac{(\frac{1}{2}x)^{2m}}{\Gamma(m+1)^{2}x}\, dx \sim \frac{m^{2}}{2^{2m}\Gamma(m+1)^{2}}\int_{\delta}^{\sqrt{\delta}}x^{2m-1}\, dx = O(\delta^{m}).
\end{equation*}
Therefore, we calculate that
\begin{align*}
    \bigg|Q_{\delta}(\phi_{i, \delta}, \phi_{j, \delta}) - j_{m, i}^{2}\int_{\sqrt{\delta}}^{1}\psi_{i}\psi_{j}x\, dx\bigg| & = \bigg|\int_{\delta}^{1}(\phi_{i, \delta}'\phi_{j, \delta}' + \frac{m^{2}}{x^{2}}\phi_{i, \delta}\phi_{j, \delta})x\, dx - j_{m, i}^{2}\int_{\sqrt{\delta}}^{1}\psi_{i}\psi_{j}x\, dx\bigg|\\
    & = \bigg|\int_{\delta}^{\sqrt{\delta}}(\phi_{i, \delta}'\phi_{j, \delta}' + \frac{m^{2}}{x^{2}}\phi_{i, \delta}\phi_{j, \delta})x\, dx + (x\psi_{i}'\psi_{j})\bigg\rvert_{\sqrt{\delta}}^{1}\bigg|\\
    & \le C^{2}\sqrt{\delta} + C^{2}\delta + \frac{4C^{2}}{|\ln(\delta)|} + O(\delta^{m}),
\end{align*}
which yields
\begin{equation*}
    Q_{\delta}(\phi_{i, \delta}, \phi_{j, \delta}) = j_{m, i}^{2}\int_{\sqrt{\delta}}^{1}\psi_{i}\psi_{j}x\, dx + O(\sqrt{\delta} + \frac{1}{|\ln(\delta)|}).
\end{equation*}
By orthogonality of Bessel functions $\int_{0}^{1}\psi_{i}\psi_{j}x\, dx = \delta_{ij}\int_{0}^{1}\psi_{i}^{2}x\, dx$, 
\begin{align*}
    Q_{\delta}(\phi_{i, \delta}, \phi_{j, \delta}) & = j_{m, i}^{2}\int_{\sqrt{\delta}}^{1}\psi_{i}\psi_{j}x\, dx + O(\sqrt{\delta} + \frac{1}{|\ln(\delta)|})\\
    & = j_{m, i}^{2}\bigg(\int_{0}^{1}\psi_{i}\psi_{j}x\, dx - \int_{0}^{\sqrt{\delta}}\psi_{i}\psi_{j}x\, dx\bigg) + O(\sqrt{\delta} + \frac{1}{|\ln(\delta)|})\\
    & = j_{m, i}^{2}\bigg(\delta_{ij}\int_{0}^{1}\psi_{i}\psi_{j}x\, dx + O(\delta)\bigg) + O(\sqrt{\delta} + \frac{1}{|\ln(\delta)|}) \ \text{(by boundedness of $\psi_{i}, \psi_{j}$)}\\
    & = \delta_{ij}j_{m, i}^{2}\int_{0}^{1}\psi_{i}^{2}x\, dx + O(\sqrt{\delta} + \frac{1}{|\ln(\delta)|}),
\end{align*}
and therefore
\begin{equation*}
    Q_{\delta}(\phi_{i, \delta}, \phi_{j, \delta}) \xrightarrow{\delta \rightarrow 0^{+}}\delta_{ij}j_{m, i}^{2}\int_{0}^{1}\psi_{i}^{2}x\, dx.
\end{equation*}
\end{Proof}
Now, consider any
\begin{equation*}
    u = \sum_{i=1}^{k}a_{i}\phi_{i, \delta} \in V_{k}, \qquad \sum_{i=1}^{k}a_{i}^{2} = 1.
\end{equation*}
We have, by \eqref{Claim 1} and \eqref{Claim 2},
\begin{equation*}
    \langle \phi_{i, \delta}, \phi_{j, \delta}\rangle_{\delta} = \delta_{ij}N_{i} + o(1), \qquad Q_{\delta}(\phi_{i, \delta}, \phi_{j, \delta}) = \delta_{ij}j_{m, i}^{2}N_{i} + o(1), \qquad N_{i} := \int_{0}^{1}\psi_{i}^{2}x\, dx > 0,
\end{equation*}
and therefore the $o(1)$-terms are uniform for $1 \le i, j \le k$. Since $k < \infty$, this gives, uniformly for $\sum_{i=1}^{k}a_{i}^{2} = 1$,
\begin{equation*}
    \frac{Q_{\delta}(u, u)}{\langle u, u\rangle_{\delta}} = \frac{\sum_{i=1}^{k}a_{i}^{2}j_{m, i}^{2}N_{i} + o(1)}{\sum_{i=1}^{k}a_{i}^{2}N_{i} + o(1)}.
\end{equation*}
Since $\sum_{i=1}^{k}a_{i}^{2}N_{i} \ge \min_{1 \le i \le k}N_{i} > 0$, we have that $\frac{Q_{\delta}(u, u)}{\langle u, u\rangle_{\delta}} \le j_{m, k}^{2} + o(1)$ uniformly for $a = (a_{1}, ..., a_{k}) \in \mathbb{S}^{k-1}$. Therefore,
\begin{equation*}
    \max_{u \in V_{k}, u \neq 0}\frac{Q_{\delta}(u, u)}{\langle u, u\rangle_{\delta}} \le j_{m, k}^{2} + o(1),
\end{equation*}
and by the min-max principle,
\begin{equation*}
    \limsup_{\delta \rightarrow 0^{+}}z_{m, k}(\delta)^{2} = \limsup_{\rho \rightarrow \infty}z_{m, k}(\rho)^{2} \le j_{m, k}^{2}.
\end{equation*}
Finally, combining $z_{m, k}(\rho)^{2} \ge j_{m, k}^{2}$ $\forall \rho \in (1, \infty)$ and $\limsup_{\rho \rightarrow \infty}z_{m, k}(\rho)^{2} \le j_{m, k}^{2}$ gives us
\begin{equation}\label{Result of large rho limit}
    \lim_{\rho \rightarrow \infty}z_{m_{l}, k_{l}}(\rho)^{2} = j_{m_{l}, k_{l}}^{2} \Rightarrow \lim_{\rho \rightarrow \infty}\rho S_{m_{l}, k_{l}}(\rho) = j_{m_{l}, k_{l}}.
\end{equation}
Consequently, as $G_{m_{1}, m_{2}}^{k_{1}, k_{2}}(\rho) = S_{m_{2}, k_{2}}(\rho) - S_{m_{1}, k_{1}}(\rho)$, by~\eqref{Result of large rho limit}, if $j_{m_{2}, k_{2}} < j_{m_{1}, k_{1}}$, we have that 
\[
\lim_{\rho \rightarrow \infty}\rho G_{m_{1}, m_{2}}^{k_{1}, k_{2}}(\rho) = j_{m_{2}, k_{2}} - j_{m_{1}, k_{1}} < 0.
\]
By continuity of $G_{m_{1}, m_{2}}^{k_{1}, k_{2}}$ (see Lemma~\ref{Theorem 2.2, continuity}), we conclude that there exists $\rho \in (1, \infty)$ such that $G_{m_{1}, m_{2}}^{k_{1}, k_{2}}(\rho) < 0$.\qed
\subsection{Proof of Lemma~\ref{Theorem 2.2, small asymptotics}}\label{s:A.3}
By rescaling $r \mapsto \frac{r}{R_{\text{in}}}$, we obtain from~\eqref{Untransformed Radial Equation}, replacing $\lambda_{m, k}$ with $\lambda_{m, k-1}$, that
\begin{equation*}
    w_{rr} + \frac{1}{r}w_{r} - \frac{m^{2}}{r^{2}}w = -S_{m, k}^{2}w, \qquad w(1) = w(\rho) = 0.
\end{equation*}
With the change of variables $v(r) = r^{\frac{1}{2}}w(r)$, we calculate that $w_{r} = -\frac{1}{2}r^{-\frac{3}{2}}v + r^{-\frac{1}{2}}v_{r}$ and $w_{rr} = \frac{3}{4}r^{-\frac{5}{2}}v - r^{-\frac{3}{2}}v_{r} + r^{-\frac{1}{2}}v_{rr}$, which gives us
\begin{equation*}
    v_{rr} - \frac{m^{2} - \frac{1}{4}}{r^{2}}v = -S_{m, k}^{2}v, \qquad v(1) = v(\rho) = 0.
\end{equation*}
Defining
\begin{equation*}
    Q_{m}[v] := E[v] + \int_{1}^{\rho}q_{m}(r)|v|^{2}\, dr, \qquad q_{m}(r) := \frac{m^{2} - \frac{1}{4}}{r^{2}}, \qquad C_{m} := \bigg|m^{2} - \frac{1}{4}\bigg|, \qquad E[v] = \int_{1}^{\rho}|v'|^{2}\, dr,
\end{equation*}
we have that
\begin{equation*}
    -C_{m}\int_{1}^{\rho}|v|^{2}\, dr \le \int_{1}^{\rho}q_{m}(r)|v|^{2}\, dr \le C_{m}\int_{1}^{\rho}|v|^{2}\, dr,
\end{equation*}
which gives us
\begin{equation*}
    E[v] - C_{m}\|v\|^{2} \le Q_{m}[v] \le E[v] + C_{m}\|v\|^{2}.
\end{equation*}
Since the Dirichlet eigenvalues of $-\frac{d^{2}}{dr^{2}}$ on $[1, \rho]$ are $\frac{k^{2}\pi^{2}}{(\rho - 1)^{2}}$, $k \in \mathbb{N}$, by the min-max principle, we obtain that
\begin{equation*}
    \frac{k^{2}\pi^{2}}{(\rho - 1)^{2}} - C_{m} \le S_{m, k}(\rho)^{2} \le \frac{k^{2}\pi^{2}}{(\rho - 1)^{2}} + C_{m},
\end{equation*}
so we can write
\begin{equation*}
    S_{m, k}(\rho)^{2} = \frac{k^{2}\pi^{2}}{(\rho - 1)^{2}} + \delta_{m, k}(\rho), \quad \delta_{m, k}(\rho) = O(1), \qquad \text{as $\rho \rightarrow 1^{+}$},
\end{equation*}
and we conclude
\begin{equation*}
    S_{m, k}(\rho) = \frac{k\pi}{\rho - 1}\sqrt{1 + O((\rho - 1)^{2})} = \frac{k\pi}{\rho - 1} + O(\rho - 1), \qquad \text{as $\rho \rightarrow 1^{+}$}.\qquad \qquad\qed
\end{equation*}
\subsection{Details on discretization of the Swift-Hohenberg equation}\label{s:A.5}
For each angular mode $m$, the radial dependence is represented in the regular Dirichlet space
\begin{equation*}
    \mathcal{S}_{m}^{K_{m}} = \text{Span}\{J_{|m|}(j_{|m|,k}\sigma): 1 \le k \le K_{m}\} \subset L^{2}((0, 1), \sigma\, d\sigma).
\end{equation*}
These basis functions are smooth at $\sigma = 0$, satisfy the Dirichlet b.c. at $\sigma = 1$, and are eigenfunctions of the modal radial Laplacian:
\begin{equation*}
    \Delta_{\sigma, m}J_{|m|}(j_{|m|, k}\sigma) := (\partial_{\sigma\sigma} + \frac{1}{\sigma}\partial_{\sigma} - \frac{m^{2}}{\sigma^{2}})J_{|m|}(j_{|m|, k}\sigma) = -j_{|m|,k}^{2}J_{|m|}(j_{|m|,k}\sigma).
\end{equation*}
Let us denote, for a radial function $f_{m}(\sigma)$, the projection $P_{m}$ onto $\mathcal{S}_{m}^{K_{m}}$:
\begin{equation*}
    P_{m}f_{m}(\sigma) := \sum_{k=1}^{K_{m}}\frac{\langle f_{m}, J_{|m|}(j_{|m|, k}\cdot) \rangle_{L_{\sigma}^{2}}}{\|J_{|m|}(j_{|m|, k}\cdot)\|_{L_{\sigma}^{2}}^{2}}J_{|m|}(j_{|m|, k}\sigma).
\end{equation*}
Then, for
\begin{equation*}
    f(\sigma, \phi) = \sum_{m \in \mathcal{M}_{N_{\phi}}}f_{m}(\sigma)e^{im\phi}, \qquad \mathcal{M}_{N_{\phi}} = \{-\frac{N_{\phi}}{2}, -\frac{N_{\phi}}{2} + 1, ..., -1, 0 , 1, ..., \frac{N_{\phi}}{2} - 1\},
\end{equation*}
we can write the full projection $P$ as
\begin{equation*}
    Pf = \sum_{m \in \mathcal{M}_{N_{\phi}}}(P_{m}f_{m})(\sigma)e^{im\phi}.
\end{equation*}
In the numerical implementation, we use a discrete least-squares projection onto the sampled basis
\begin{equation*}
    P_{m} = B_{m}B_{m}^{\dagger}, \qquad (B_{m})_{ik} = J_{|m|}(j_{|m|, k}\sigma_{i}), \quad 1 \le i \le N_{r}-1, \ 1 \le k \le K_{m},
\end{equation*}
and $B_{m}^{\dagger}$ is the Moore-Penrose pseudoinverse of $B_{m}$.
Our discrete residual is formulated as
\begin{equation*}
    PF(PU)+(I-P)U=0,
\end{equation*}
so that the PDE is solved on the resolved Fourier–Bessel space while the unresolved complement is constrained to vanish.
{
For every step of continuation, after the Newton step has converged, we evaluate the discarded residual
\begin{equation*}
    F_{\text{leak}} := (I - P)F(PU), \qquad \ell_{\text{rad}} := \max_{\substack{1 \le i \le N_{r} - 1\\0 \le q \le N_{\phi}-1}}|F_{\text{leak}}(\sigma_{i}, \phi_{q})|
\end{equation*}
with $\phi_{q} = \frac{2\pi q}{N_{\phi}}$, $q = 0, 1, ..., N_{\phi} - 1$, so $\ell_{\text{rad}}$ measures the residual component not enforced by the projected equation. If $\ell_{\text{rad}}$ exceeds a threshold, we identify the contributing angular modes using the discrete Fourier coefficients
\begin{equation*}
    \widehat{F}_{\text{leak}}^{m}(\sigma_{i}) := \frac{1}{N_{\phi}}\sum_{q=0}^{N_{\phi} - 1}F_{\text{leak}}(\sigma_{i}, \phi_{q})e^{-im\phi_{q}}.
\end{equation*}
For each angular order $0 \le n \le N_{\phi}/2$, we define
\begin{equation*}
    \ell_{n} := \max_{\substack{m \in \mathcal{M}_{N_{\phi}}\\|m| = n}}\max_{1 \le i \le N_{r}-1}\bigg|\widehat{F}_{\text{leak}}^{m}(\sigma_{i})\bigg|.
\end{equation*}
We increase the radial basis sizes for up to two angular orders with the largest leakage exceeding the mode-selection threshold, subject to the prescribed rank and conditioning limits, and repeat the continuation step. Again, the radial and angular grids remain fixed during enrichment.}\\
{The outer boundary conditions $U = 0$ and $\Delta U = 0$ are built into the retained Fourier-Bessel spaces. Each radial basis function vanishes at $\sigma = 1$ and is an eigenfunction of the disk Laplacian, so its Laplacian vanishes there as well. We evaluate the fourth-order term by applying the modal Laplacian twice, using its known eigenvalues on the retained basis. In the implementation, the outer boundary entries of $U$ and of the intermediate field $\Delta U$ are explicitly assigned zero, consistently with these basis identities. These assignments enforce the exact boundary values in the discrete representation.}

{\fontsize{9}{9}\selectfont
\bibliographystyle{abbrv}

\bibliography{references}}

@misc{Hill2026,
    title={On the interlacing property for zeros of Bessel functions}, 
    author={Dan J. Hill},
    year={2026},
    eprint={2509.24612},
    archivePrefix={arXiv},
    primaryClass={math.CA},
    url={https://arxiv.org/abs/2509.24612}, 
}

@article{Palmai2011,
   title={Interlacing of positive real zeros of Bessel functions},
   volume={375},
   ISSN={0022-247X},
   url={http://dx.doi.org/10.1016/j.jmaa.2010.09.024},
   DOI={10.1016/j.jmaa.2010.09.024},
   number={1},
   journal={Journal of Mathematical Analysis and Applications},
   publisher={Elsevier BV},
   author={Pálmai, Tamás and Apagyi, Barnabás},
   year={2011},
   month=Mar, pages={320–322} 
}

@article{Metcalf1966,
    ISSN = {00029890, 19300972},
    URL = {http://www.jstor.org/stable/2313986},
    author = {F. T. Metcalf and Miloš Zlámal},
    journal = {The American Mathematical Monthly},
    number = {7},
    pages = {746--749},
    publisher = {[Taylor \& Francis, Ltd., Mathematical Association of America]},
    title = {On the Zeros of Solutions to Bessel's Equation},
    urldate = {2026-09-05},
    volume = {73},
    year = {1966}
}

@article{Lorch1964,
    ISSN = {00029939, 10886826},
    URL = {http://www.jstor.org/stable/2034357},
    author = {Lee Lorch and Peter Szego},
    journal = {Proceedings of the American Mathematical Society},
    number = {1},
    pages = {91--96},
    publisher = {American Mathematical Society},
    title = {Monotonicity of the Differences of Zeros of Bessel Functions as a Function of Order},
    urldate = {2026-09-05},
    volume = {15},
    year = {1964}
}

@article{Elbert1983,
    author = {Arpad Elbert and Luigi Gatteschi and Andrea Laforgia},
    title = {On the concavity of zeros of bessel functions † },
    journal = {Applicable Analysis},
    volume = {16},
    number = {4},
    pages = {261--278},
    year = {1983},
    publisher = {Taylor \& Francis},
    doi = {10.1080/00036818308839474},
    URL = {https://doi.org/10.1080/00036818308839474},
    eprint = {https://doi.org/10.1080/00036818308839474}
}

@article{Filonov2026,
    author = {Filonov, Nikolay and Levitin, Michael and Polterovich, Iosif and Sher, David A.},
    title = {Pólya's conjecture for Dirichlet eigenvalues of annuli},
    journal = {Journal of the London Mathematical Society},
    volume = {113},
    number = {2},
    pages = {e70425},
    doi = {https://doi.org/10.1112/jlms.70425},
    url = {https://londmathsoc.onlinelibrary.wiley.com/doi/abs/10.1112/jlms.70425},
    eprint = {https://londmathsoc.onlinelibrary.wiley.com/doi/pdf/10.1112/jlms.70425},
    year = {2026}
}

@book{Watson1944,
    author = {Watson, G. N.},
    title = {A Treatise on the Theory of {B}essel Functions},
    edition = {2nd},
    publisher = {Cambridge University Press},
    address = {Cambridge, England},
    year = {1944},
    pages = {vi+804},
    note = {Reprinted in 1995.},
    mrclass = {33.0X},
    mrnumber = {MR0010746 (6,64a)},
    mrreviewer = {G. Szeg\H{o}},
    zblno = {0063.08184}
}

@inbook{Courant1989,
    author = {Richard Courant and David Hilbert},
    publisher = {John Wiley \& Sons, Ltd},
    isbn = {9783527617210},
    title = {Special Functions Defined by Eigenvalue Problems},
    booktitle = {Methods of Mathematical Physics},
    chapter = {7},
    pages = {466-549},
    doi = {https://doi.org/10.1002/9783527617210.ch7},
    url = {https://onlinelibrary.wiley.com/doi/abs/10.1002/9783527617210.ch7},
    eprint = {https://onlinelibrary.wiley.com/doi/pdf/10.1002/9783527617210.ch7},
    year = {1989}
}

@book{Levitin2023,
    author    = {Michael Levitin and Dan Mangoubi and Iosif Polterovich},
    title     = {Topics in Spectral Geometry},
    series    = {Graduate Studies in Mathematics},
    volume    = {237},
    publisher = {American Mathematical Society},
    address   = {Providence, RI},
    year      = {2023},
    isbn      = {978-1-4704-7525-3}
}

@article{Grinfeld2010,
  author  = {Grinfeld, Pavel},
  title   = {Hadamard's Formula Inside and Out},
  journal = {Journal of Optimization Theory and Applications},
  volume  = {146},
  number  = {3},
  pages   = {654--690},
  year    = {2010},
  doi     = {10.1007/s10957-010-9681-6},
  url     = {https://doi.org/10.1007/s10957-010-9681-6}
}

@book{Swanson1968,
  author    = {Swanson, Charles A.},
  title     = {Comparison and Oscillation Theory of Linear Differential Equations},
  series    = {Mathematics in Science and Engineering},
  volume    = {48},
  publisher = {Academic Press},
  address   = {New York},
  year      = {1968},
  isbn = {978-0-12-678950-8}
}

@article{Dangelmayr1986,
  author = {Gerhard Dangelmayr},
  title = {Steady-state mode interactions in the presence of $O(2)$-symmetry},
  journal = {Dynamics and Stability of Systems},
  volume = {1},
  number = {2},
  pages = {159--185},
  year = {1986},
  doi = {10.1080/02681118608806011}
}

@article{Ercolani2012,
    author = {Ercolani, N. and Indik, R. and Newell, A. and Passot, T.},
    year = {2012},
    month = {04},
    pages = {223-274},
    title = {The Geometry of the Phase Diffusion Equation},
    volume = {10},
    journal = {Journal of Nonlinear Science},
    doi = {10.1007/s003329910010}
}

@article{Xu2021,
  title = {Solution landscapes of the diblock copolymer-homopolymer model under two-dimensional confinement},
  author = {Xu, Zhen and Han, Yucen and Yin, Jianyuan and Yu, Bing and Nishiura, Yasumasa and Zhang, Lei},
  journal = {Phys. Rev. E},
  volume = {104},
  issue = {1},
  pages = {014505},
  numpages = {10},
  year = {2021},
  month = {Jul},
  publisher = {American Physical Society},
  doi = {10.1103/PhysRevE.104.014505},
  url = {https://link.aps.org/doi/10.1103/PhysRevE.104.014505}
}

@article{LloydScheel2017,
    title = {Continuation and Bifurcation of Grain Boundaries in the Swift-Hohenberg Equation},
    address = {},
    author = {Lloyd, David and Scheel, A},
    doi = {10.1137/16M1073212},
    isbn = {},
    issn = {1536-0040},
    journal = {SIAM Journal on Applied Dynamical Systems},
    language = {},
    number = {1},
    pages = {252 - 293},
    publisher = {Society for Industrial and Applied Mathematics (SIAM)},
    volume = {16},
    year = {2017},
    url = {http://epubs.siam.org/journal/sjaday},
    note = {is peer reviewed},
}

@article{HaragusScheel2012,
  author  = {Haragus, Mariana and Scheel, Arnd},
  title   = {Dislocations in an Anisotropic Swift--Hohenberg Equation},
  journal = {Communications in Mathematical Physics},
  volume  = {315},
  number  = {2},
  pages   = {311--335},
  year    = {2012},
  doi     = {10.1007/s00220-012-1569-x}
}

@article {MR2971728,
    AUTHOR = {Haragus, Mariana and Scheel, Arnd},
     TITLE = {Dislocations in an anisotropic {S}wift-{H}ohenberg equation},
   JOURNAL = {Comm. Math. Phys.},
  FJOURNAL = {Communications in Mathematical Physics},
    VOLUME = {315},
      YEAR = {2012},
    NUMBER = {2},
     PAGES = {311--335},
      ISSN = {0010-3616,1432-0916},
   MRCLASS = {35K25 (35C07 35K59 76Dxx)},
  MRNUMBER = {2971728},
       DOI = {10.1007/s00220-012-1569-x},
       URL = {https://doi-org.ezp2.lib.umn.edu/10.1007/s00220-012-1569-x},
}

@article{Chen2021,
    author = {Chen, Kelly and Deiman, Zachary and Goh, Ryan and Jankovic, Sally and Scheel, Arnd},
    title = {Strain and Defects in Oblique Stripe Growth},
    journal = {Multiscale Modeling \& Simulation},
    volume = {19},
    number = {3},
    pages = {1236-1260},
    year = {2021},
    doi = {10.1137/21M1397210},
    URL = {https://doi.org/10.1137/21M1397210},
    eprint = {https://doi.org/10.1137/21M1397210}
}

@article{GohScheel2018,
  author  = {Goh, Ryan and Scheel, Arnd},
  title   = {Pattern-Forming Fronts in a {Swift--Hohenberg} Equation with Directional Quenching---Parallel and Oblique Stripes},
  journal = {Journal of the London Mathematical Society},
  volume  = {98},
  number  = {1},
  pages   = {104--128},
  year    = {2018},
  doi     = {10.1112/jlms.12122}
}

@article {growing,
    AUTHOR = {Goh, Ryan and Scheel, Arnd},
     TITLE = {Growing patterns},
   JOURNAL = {Nonlinearity},
  FJOURNAL = {Nonlinearity},
    VOLUME = {36},
      YEAR = {2023},
    NUMBER = {10},
     PAGES = {R1--R51},
      ISSN = {0951-7715,1361-6544},
   MRCLASS = {35B36 (35A18 35B32 92C15)},
  MRNUMBER = {4646017},
MRREVIEWER = {Irina\ Victorovna\ Konopleva},
       DOI = {10.1088/1361-6544/acf265},
       URL = {https://doi-org.ezp2.lib.umn.edu/10.1088/1361-6544/acf265},
}

@article{Nasuno1989,
  title = {Motion and interaction of dislocations in electrohydrodynamic convection of nematic liquid crystals},
  author = {Nasuno, Satoru and Takeuchi, Sho and Sawada, Yasuji},
  journal = {Phys. Rev. A},
  volume = {40},
  issue = {6},
  pages = {3457(R)--3460(R)},
  numpages = {0},
  year = {1989},
  month = {Sep},
  publisher = {American Physical Society},
  doi = {10.1103/PhysRevA.40.3457},
  url = {https://link.aps.org/doi/10.1103/PhysRevA.40.3457}
}

@article{Doostmohammadi2018,
  author  = {Doostmohammadi, Amin and Ign{\'e}s-Mullol, Jordi and Yeomans, Julia M. and Sagu{\'e}s, Francesc},
  title   = {Active Nematics},
  journal = {Nature Communications},
  volume  = {9},
  pages   = {3246},
  year    = {2018},
  doi     = {10.1038/s41467-018-05666-8}
}

@article{Saw2018,
  author  = {Saw, Thuan Beng and Xi, Wang and Ladoux, Benoit and Lim, Chwee Teck},
  title   = {Biological Tissues as Active Nematic Liquid Crystals},
  journal = {Advanced Materials},
  volume  = {30},
  number  = {47},
  pages   = {1802579},
  year    = {2018},
  doi     = {10.1002/adma.201802579}
}

@article{Sanchez2012,
  author  = {Sanchez, Tim and Chen, Daniel T. N. and DeCamp, Stephen J. and Heymann, Michael and Dogic, Zvonimir},
  title   = {Spontaneous Motion in Hierarchically Assembled Active Matter},
  journal = {Nature},
  volume  = {491},
  number  = {7424},
  pages   = {431--434},
  year    = {2012},
  doi     = {10.1038/nature11591}
}

@article{Kemkemer2000,
    author = {Kemkemer, Ralf and Kling, D. and Kaufmann, Dieter and Gruler, Hans},
    year = {2000},
    month = {02},
    pages = {215},
    title = {Elastic properties of nematoid arrangements formed by amoeboid cells},
    volume = {1},
    journal = {The European Physical Journal E},
doi = {10.1007/s101890050024}
}

@article{Duclos2017,
  author  = {Duclos, Guillaume and Erlenk{\"a}mper, Christoph and Joanny, Jean-Fran{\c{c}}ois and Silberzan, Pascal},
  title   = {Topological Defects in Confined Populations of Spindle-Shaped Cells},
  journal = {Nature Physics},
  volume  = {13},
  number  = {1},
  pages   = {58--62},
  year    = {2017},
  doi     = {10.1038/nphys3876}
}

@article{Romanov2009,
  author  = {Romanov, Alexey E. and Kolesnikova, Anna L.},
  title   = {Application of Disclination Concept to Solid Structures},
  journal = {Progress in Materials Science},
  volume  = {54},
  number  = {6},
  pages   = {740--769},
  year    = {2009},
  doi     = {10.1016/j.pmatsci.2009.03.002}
}

@article{Bodenschatz1988,
    title = {Structure and dynamics of dislocations in an anisotropic pattern-forming systems},
    journal = {Physica D: Nonlinear Phenomena},
    volume = {32},
    number = {1},
    pages = {135-145},
    year = {1988},
    issn = {0167-2789},
    doi = {https://doi.org/10.1016/0167-2789(88)90090-5},
    url = {https://www.sciencedirect.com/science/article/pii/0167278988900905},
    author = {E. Bodenschatz and W. Pesch and L. Kramer}
}

@article{Meyer1978,
  author  = {Meyer, R. B. and Stebler, B. and Lagerwall, S. T.},
  title   = {Observation of Edge Dislocations in Smectic Liquid Crystals},
  journal = {Physical Review Letters},
  volume  = {41},
  number  = {20},
  pages   = {1393--1397},
  year    = {1978},
  doi     = {10.1103/PhysRevLett.41.1393}
}

@article{OzaHeidenreichDunkel2016,
  author  = {Oza, Anand U. and Heidenreich, Sebastian and Dunkel, J{\"o}rn},
  title   = {Generalized {Swift--Hohenberg} Models for Dense Active Suspensions},
  journal = {The European Physical Journal E},
  volume  = {39},
  number  = {10},
  pages   = {97},
  year    = {2016},
  doi     = {10.1140/epje/i2016-16097-2}
}

@article{OzaDunkel2016,
    author = {Oza, Anand and Dunkel, Jörn},
    year = {2016},
    month = {09},
    pages = {},
    title = {Nematic ordering of topological defects in active liquid crystals},
    volume = {18},
    journal = {New Journal of Physics},
    doi = {10.1088/1367-2630/18/9/093006}
}

@article{Groschel2020,
  author  = {Gr{\"o}schel, Tina I. and Wong, Chin Ken and Haataja, Johannes S. and Dias, Marcelo A. and Gr{\"o}schel, Andre H.},
  title   = {Direct Observation of Topological Defects in Striped Block Copolymer Discs and Polymersomes},
  journal = {ACS Nano},
  volume  = {14},
  number  = {4},
  pages   = {4829--4838},
  year    = {2020},
  doi     = {10.1021/acsnano.0c00718}
}

@article{Ercolani2018,
  author  = {Ercolani, Nicholas M. and Kamburov, Nikola and Lega, Joceline},
  title   = {The Phase Structure of Grain Boundaries},
  journal = {Philosophical Transactions of the Royal Society A: Mathematical, Physical and Engineering Sciences},
  volume  = {376},
  number  = {2117},
  pages   = {20170193},
  year    = {2018},
  doi     = {10.1098/rsta.2017.0193}
}

@article{Buzano1983,
  author  = {Buzano, E. and Golubitsky, Martin},
  title   = {Bifurcation on the Hexagonal Lattice and the Planar {B{\'e}nard} Problem},
  journal = {Philosophical Transactions of the Royal Society of London. Series A, Mathematical and Physical Sciences},
  volume  = {308},
  number  = {1505},
  pages   = {617--667},
  year    = {1983},
  doi     = {10.1098/rsta.1983.0018}
}

@article{Dionne1992,
    author = {Dionne, Benoit and Golubitsky, Martin},
    year = {1992},
    month = {06},
    pages = {36-62},
    title = {Planforms in two and three dimensions},
    volume = {43},
    journal = {Zeitschrift für angewandte Mathematik und Physik ZAMP},
    doi = {10.1007/BF00944740}
}

@article{Dionne1997,
  author  = {Dionne, Benoit and Silber, Mary and Skeldon, Anne C.},
  title   = {Stability Results for Steady, Spatially-Periodic Planforms},
  journal = {Nonlinearity},
  volume  = {10},
  number  = {2},
  pages   = {321--353},
  year    = {1997},
  doi     = {10.1088/0951-7715/10/2/002}
}

@article{PhysRevE.94.022219,
  title = {Universal wave-number selection laws in apical growth},
  author = {Goh, Ryan and Beekie, Rajendra and Matthias, Daniel and Nunley, Joshua and Scheel, Arnd},
  journal = {Phys. Rev. E},
  volume = {94},
  issue = {2},
  pages = {022219},
  numpages = {5},
  year = {2016},
  month = {Aug},
  publisher = {American Physical Society},
  doi = {10.1103/PhysRevE.94.022219},
  url = {https://link.aps.org/doi/10.1103/PhysRevE.94.022219}
}

@book{Golubitsky1988,
  author    = {Golubitsky, Martin and Stewart, Ian and Schaeffer, David G.},
  title     = {Singularities and Groups in Bifurcation Theory II},
  series    = {Applied Mathematical Sciences},
  number    = {69},
  publisher = {Springer-Verlag},
  address   = {New York},
  year      = {1988},
  doi       = {10.1007/978-1-4612-4574-2}
}

@article{Newell1996,
    title = {Defects are weak and self-dual solutions of the Cross-Newell phase diffusion equation for natural patterns},
    journal = {Physica D: Nonlinear Phenomena},
    volume = {97},
    number = {1},
    pages = {185-205},
    year = {1996},
    issn = {0167-2789},
    doi = {https://doi.org/10.1016/0167-2789(96)00073-5},
    url = {https://www.sciencedirect.com/science/article/pii/0167278996000735},
    author = {A.C. Newell and T. Passot and C. Bowman and N. Ercolani and R. Indik}
}

@book{Pismen2023,
  author    = {Pismen, Len},
  title     = {Patterns and Interfaces in Dissipative Dynamics},
  subtitle  = {Revised and Extended, Now also Covering Patterns of Active Matter},
  series    = {Springer Series in Synergetics},
  edition   = {2},
  publisher = {Springer},
  address   = {Cham},
  year      = {2023},
  doi       = {10.1007/978-3-031-29579-9},
  isbn      = {978-3-031-29579-9}
}

@article{HaragasScheel2012,
    title={Grain boundaries in the {S}wift–{H}ohenberg equation},
    volume={23},
    DOI={10.1017/S0956792512000241},
    number={6},
    journal={European Journal of Applied Mathematics},
    author={Haragus, Mariana and Scheel, Arnd},
    year={2012},
    pages={737–759}
}

@article{ScheelWu2014,
  author  = {Scheel, Arnd and Wu, Qiliang},
  title   = {Small-Amplitude Grain Boundaries of Arbitrary Angle in the {Swift--Hohenberg} Equation},
  journal = {ZAMM -- Journal of Applied Mathematics and Mechanics},
  volume  = {94},
  number  = {3},
  pages   = {203--232},
  year    = {2014},
  doi     = {10.1002/zamm.201200172}
}

@article {Scheel2003,
    AUTHOR = {Scheel, Arnd},
     TITLE = {Radially symmetric patterns of reaction-diffusion systems},
   JOURNAL = {Mem. Amer. Math. Soc.},
  FJOURNAL = {Memoirs of the American Mathematical Society},
    VOLUME = {165},
      YEAR = {2003},
    NUMBER = {786},
     PAGES = {viii+86},
      ISSN = {0065-9266,1947-6221},
   MRCLASS = {35K57 (34C20 35B32 37G05 37L10)},
  MRNUMBER = {1997690},
MRREVIEWER = {Stephen\ A.\ Gourley},
       DOI = {10.1090/memo/0786},
       URL = {https://doi.org/10.1090/memo/0786},
}

@book {Hoyle2006,
    AUTHOR = {Hoyle, Rebecca B.},
     TITLE = {Pattern formation},
      NOTE = {An introduction to methods},
 PUBLISHER = {Cambridge University Press, Cambridge},
      YEAR = {2006},
     PAGES = {x+422},
      ISBN = {978-0-521-81750-9; 0-521-81750-1},
   MRCLASS = {92C15 (34C23 34C60 35A30 37N25)},
  MRNUMBER = {2229391},
MRREVIEWER = {Torbj\"{o}rn\ Lundh},
       DOI = {10.1017/CBO9780511616051},
       URL = {https://doi.org/10.1017/CBO9780511616051},
}

@article{SandstedeScheel2023,
  author    = {Sandstede, Bj{\"o}rn and Scheel, Arnd},
  title     = {Spiral Waves: Linear and Nonlinear Theory},
  journal   = {Memoirs of the American Mathematical Society},
  volume    = {285},
  number    = {1413},
  pages     = {1--138},
  year      = {2023},
  publisher = {American Mathematical Society},
  doi       = {10.1090/memo/1413},
  issn      = {0065-9266}
}

@article{HaragusIooss2021,
  author  = {Haragus, Mariana and Iooss, G{\'e}rard},
  title   = {Bifurcation of Symmetric Domain Walls for the {B{\'e}nard--Rayleigh} Convection Problem},
  journal = {Archive for Rational Mechanics and Analysis},
  volume  = {239},
  number  = {2},
  pages   = {733--781},
  year    = {2021},
  doi     = {10.1007/s00205-020-01584-6}
}

@article{Delpino2010,
    title = {Multiple-end solutions to the Allen–Cahn equation in R2},
    journal = {Journal of Functional Analysis},
    volume = {258},
    number = {2},
    pages = {458-503},
    year = {2010},
    issn = {0022-1236},
    doi = {https://doi.org/10.1016/j.jfa.2009.04.020},
    url = {https://www.sciencedirect.com/science/article/pii/S0022123609001785},
    author = {Manuel {del Pino} and Michał Kowalczyk and Frank Pacard and Juncheng Wei}
}

@article{Pacard2003,
  author  = {Pacard, Frank and Ritor{\'e}, Manuel},
  title   = {From Constant Mean Curvature Hypersurfaces to the Gradient Theory of Phase Transitions},
  journal = {Journal of Differential Geometry},
  volume  = {64},
  number  = {3},
  pages   = {359--423},
  year    = {2003},
  doi     = {10.4310/jdg/1090426999}
}

@article{delPino2013,
  author  = {del Pino, Manuel and Kowalczyk, Micha{\l} and Wei, Juncheng},
  title   = {Entire Solutions of the {Allen--Cahn} Equation and Complete Embedded Minimal Surfaces of Finite Total Curvature in $\mathbb{R}^3$},
  journal = {Journal of Differential Geometry},
  volume  = {93},
  number  = {1},
  pages   = {67--131},
  year    = {2013},
  doi     = {10.4310/jdg/1357141507}
}

@article{Dang1992,
  author  = {Dang, Ha and Fife, Paul C. and Peletier, L. A.},
  title   = {Saddle Solutions of the Bistable Diffusion Equation},
  journal = {Zeitschrift f{\"u}r Angewandte Mathematik und Physik},
  volume  = {43},
  number  = {6},
  pages   = {984--998},
  year    = {1992},
  doi     = {10.1007/BF00916424}
}

@article{Schatzman1995,
  author  = {Schatzman, Michelle},
  title   = {On the Stability of the Saddle Solution of {Allen--Cahn}'s Equation},
  journal = {Proceedings of the Royal Society of Edinburgh Section A: Mathematics},
  volume  = {125},
  number  = {6},
  pages   = {1241--1275},
  year    = {1995},
  doi     = {10.1017/S0308210500030493}
}

@article{Helffer2016,
  author  = {Helffer, Bernard and Persson Sundqvist, Mikael},
  title   = {On Nodal Domains in Euclidean Balls},
  journal = {Proceedings of the American Mathematical Society},
  volume  = {144},
  number  = {11},
  pages   = {4777--4791},
  year    = {2016},
  doi     = {10.1090/proc/13098}
}

@book{Abramowitz1964,
  editor    = {Abramowitz, Milton and Stegun, Irene A.},
  title     = {Handbook of Mathematical Functions with Formulas, Graphs, and Mathematical Tables},
  series    = {National Bureau of Standards Applied Mathematics Series},
  number    = {55},
  publisher = {U.S. Government Printing Office},
  address   = {Washington, DC},
  year      = {1964}
}

@article{Abatangelo2021,
  author  = {Abatangelo, Laura and Bonnaillie-No{\"e}l, Virginie and L{\'e}na, Corentin and Musolino, Paolo},
  title   = {Asymptotic Behavior of {$u$}-Capacities and Singular Perturbations for the {Dirichlet--Laplacian}},
  journal = {ESAIM: Control, Optimisation and Calculus of Variations},
  volume  = {27},
  pages   = {S25},
  year    = {2021},
  doi     = {10.1051/cocv/2020078}
}

@misc{NIST:DLMF,
  key          = "{\relax DLMF}",
  title        = "{\it NIST Digital Library of Mathematical Functions}",
  howpublished = "\url{https://dlmf.nist.gov/}, Release 1.2.8 of 2026-09-15",
  url          = {https://dlmf.nist.gov/},
  note         = {F.~W.~J. Olver, A.~B. {Olde Daalhuis}, D.~W. Lozier,
                  B.~I. Schneider, R.~F. Boisvert, C.~W. Clark,
                  B.~R. Miller, B.~V. Saunders, H.~S. Cohl,
                  and M.~A. McClain, eds.}
}

@misc{WeissteinNicholsonsFormula,
  author       = {Weisstein, Eric W.},
  title        = {Nicholson's Formula},
  howpublished = {MathWorld---A Wolfram Resource},
  url          = {https://mathworld.wolfram.com/NicholsonsFormula.html},
  note         = {Wolfram Research}
}

@article{Wang2023,
    author  = {Wang, Weiwei},
    title   = {A uniform bound on the multiplicity of {Dirichlet}
               eigenvalues in planar annuli},
    journal = {Journal of Mathematical Analysis and Applications},
    volume  = {518},
    number  = {1},
    pages   = {126616},
    year    = {2023},
    doi     = {10.1016/j.jmaa.2022.126616}
}

@article{Kong1996,
  author  = {Kong, Qingkai and Zettl, Anton},
  title   = {Dependence of Eigenvalues of {Sturm--Liouville} Problems on the Boundary},
  journal = {Journal of Differential Equations},
  volume  = {126},
  number  = {2},
  pages   = {389--407},
  year    = {1996},
  doi     = {10.1006/jdeq.1996.0056}
}

@article {morrisseyscheel,
    AUTHOR = {Morrissey, David and Scheel, Arnd},
     TITLE = {Characterizing the effect of boundary conditions on striped
              phases},
   JOURNAL = {SIAM J. Appl. Dyn. Syst.},
  FJOURNAL = {SIAM Journal on Applied Dynamical Systems},
    VOLUME = {14},
      YEAR = {2015},
    NUMBER = {3},
     PAGES = {1387--1417},
      ISSN = {1536-0040},
   MRCLASS = {35Q56 (34C37 37L10)},
  MRNUMBER = {3376770},
       DOI = {10.1137/15M1012554},
       URL = {https://doi-org.ezp2.lib.umn.edu/10.1137/15M1012554},
}

@article {aggms,
    AUTHOR = {Avery, M. and Goh, R. and Goodloe, O. and Milewski, A. and
              Scheel, A.},
     TITLE = {Growing stripes, with and without wrinkles},
   JOURNAL = {SIAM J. Appl. Dyn. Syst.},
  FJOURNAL = {SIAM Journal on Applied Dynamical Systems},
    VOLUME = {18},
      YEAR = {2019},
    NUMBER = {2},
     PAGES = {1078--1117},
      ISSN = {1536-0040},
   MRCLASS = {35K35 (35B32 35B36 35K58 37C29)},
  MRNUMBER = {3958766},
       DOI = {10.1137/18M1221989},
       URL = {https://doi-org.ezp2.lib.umn.edu/10.1137/18M1221989},
}
\end{document}